\documentclass[sigconf]{acmart}
\AtBeginDocument{%
  }

\copyrightyear{2027}
\acmYear{2027}
\setcopyright{cc}
\setcctype{by}
\acmConference[CHI '27]{Proceedings of the 2027 CHI Conference on Human Factors in Computing Systems}{May 10--14, 2027}{Pittsburgh, PA, USA}
\acmBooktitle{Proceedings of the 2027 CHI Conference on Human Factors in Computing Systems (CHI '27), May 10--14, 2027, Pittsburgh, PA, USA}
\acmDOI{10.1145/3856830.3875688}
\acmISBN{979-8-4007-3071-9/2027/05}

\usepackage{xspace}
\newcommand{\toolname}{\textsc{Parallax}}
\newcommand{\fourstepframework}{\textsc{Grounding Loop}\xspace}
\newcommand{\caseliteraturesynthesis}{\textit{Literature Synthesis}\xspace}
\newcommand{\casenetworkanalysis}{\textit{Network Analysis}\xspace}

\usepackage{tabularx}
\usepackage{array}
\usepackage{xcolor}
\usepackage{colortbl}
\usepackage{soul}

\usepackage{adjustbox}
\usepackage[most]{tcolorbox}

\tcbset{validation example/.style={
  breakable, colback=gray!3, colframe=black!35,
  colbacktitle=gray!10, coltitle=black,
  boxrule=0.5pt, arc=2pt,
  left=6pt, right=6pt, top=5pt, bottom=5pt,
  fonttitle=\small\bfseries, fontupper=\small
}}

\definecolor{findinghl}{HTML}{D6E8FF}
\definecolor{drhl}{HTML}{DFF0D8}

\definecolor{humanbg}{HTML}{EAF2FB}
\definecolor{humanfg}{HTML}{1565C0}

\definecolor{agentbg}{HTML}{F0ECF8}
\definecolor{agentfg}{HTML}{7B1FA2}

\definecolor{commongroundbg}{HTML}{FFF1DD}
\definecolor{commongroundfg}{HTML}{E67E22}

\definecolor{workspacebg}{HTML}{E7F4F2}
\definecolor{workspacefg}{HTML}{00897B}

\definecolor{artifactbg}{HTML}{EDF5E8}
\definecolor{artifactfg}{HTML}{43A047}

\definecolor{frameworkheader}{HTML}{F3F4F6}
\definecolor{frameworkrule}{HTML}{D6D9DE}

\newcommand{\finding}[2]{%
  \subsubsection{\texorpdfstring{%
    \normalfont{\textbf{[#1]}~\textbf{#2}}%
  }{#1 #2}}%
}

\newcommand{\designreq}[2]{%
    \par\noindent
    \hangindent=2.8em
    \hangafter=1
    {\textbf{#1}}%
    \hspace{0.64em}%
    {\textbf{#2}}%
    \hspace{0.35em}%
}

\newcommand{\findref}[1]{{\textbf{[#1]}}}

\definecolor{wyf}{RGB}{214, 160, 29} 
\definecolor{wyfnew}{RGB}{36, 116, 181}

\newcommand{\ie}{i.e.}
\newcommand{\eg}{e.g.}

\usepackage{float}

\usepackage{tikz}
\usetikzlibrary{positioning}
\usetikzlibrary{arrows.meta, positioning, calc, shapes.geometric, backgrounds, shadows}

\usepackage{algorithm}
\usepackage{algpseudocode}

\definecolor{r3raw}{HTML}{3B73B9}
\definecolor{r3episode}{HTML}{327FAE}
\definecolor{r3semantic}{HTML}{258B9D}
\definecolor{r3relation}{HTML}{159184}
\definecolor{r3light}{HTML}{F5F9FA}
\definecolor{r3gray}{HTML}{64727D}
\definecolor{r3rule}{HTML}{D8E0E5}

\definecolor{tasktagfg}{HTML}{7B4FC9}
\definecolor{tasktagbg}{HTML}{F2ECFB}

\definecolor{readtagfg}{HTML}{168A9C}
\definecolor{readtagbg}{HTML}{EAF7F8}

\definecolor{groundtagfg}{HTML}{D47A1F}
\definecolor{groundtagbg}{HTML}{FFF1E3}

\newcommand{\tasktag}[1]{%
\tikz[baseline=(tag.base)]{
\node[
    rounded corners=2pt,
    fill=tasktagbg,
    text=tasktagfg,
    inner xsep=3pt,
    inner ysep=1pt,
    font=\scriptsize\bfseries\sffamily
] (tag) {#1};
}}

\newcommand{\readtag}[1]{%
\tikz[baseline=(tag.base)]{
\node[
    rounded corners=2pt,
    fill=readtagbg,
    text=readtagfg,
    inner xsep=3pt,
    inner ysep=1pt,
    font=\scriptsize\bfseries\sffamily
] (tag) {#1};
}}

\newcommand{\groundtag}[1]{%
\tikz[baseline=(tag.base)]{
\node[
    rounded corners=2pt,
    fill=groundtagbg,
    text=groundtagfg,
    inner xsep=3pt,
    inner ysep=1pt,
    font=\scriptsize\bfseries\sffamily
] (tag) {#1};
}}

\usepackage{etoolbox}
\usepackage{marginnote}
\usepackage[normalem]{ulem}
\newif\ifshowrevisions
\showrevisionsfalse
\definecolor{CHIRevisionCoral}{RGB}{237,85,106}
\definecolor{CHIReviewerNote}{HTML}{8A3F55}
\DeclareRobustCommand{\revadd}[1]{\ifshowrevisions{\color{CHIRevisionCoral}#1}\else#1\fi}
\DeclareRobustCommand{\sidecomment}[1]{\ifshowrevisions\marginnote{\raggedright\sffamily\scriptsize\bfseries\color{CHIReviewerNote}#1}\fi}
\DeclareRobustCommand{\revised}[2]{\ifstrempty{#1}{}{\sidecomment{#1}}\revadd{#2}}

\definecolor{CHIRevisionByYifang}{RGB}{237,85,106}  % 776C9D
\ifshowrevisions\else\colorlet{CHIRevisionByYifang}{black}\fi
\DeclareRobustCommand{\revaddbyyifang}[1]{%
    \ifshowrevisions
        {\color{CHIRevisionByYifang}#1}%
    \else
        #1%
    \fi
}
\DeclareRobustCommand{\revisedbyyifang}[2]{%
    \ifstrempty{#1}{}{\sidecomment{#1}}%
    \revaddbyyifang{#2}%
}

\begin{document}

%%
%% The "title" command has an optional parameter,
%% allowing the author to define a "short title" to be used in page headers.

\title[Addressing Grounding Asymmetry in Human–Agent Collaboration Across Conversation and Applications]{\toolname: Addressing Grounding Asymmetry in Human–Agent Collaboration Across Conversation and Applications}

%%
%% The "author" command and its associated commands are used to define
%% the authors and their affiliations.
%% Of note is the shared affiliation of the first two authors, and the
%% "authornote" and "authornotemark" commands
%% used to denote shared contribution to the research.

\author{Haoze Guo}
\email{tonyguo0607@gmail.com}
\orcid{0009-0009-5987-1832}
\affiliation{%
  \institution{Florida State University}
  \department{Department of Computer Science}
  \city{Tallahassee}
  \state{Florida}
  \country{USA}
}

\author{Haotian Li}
\email{haotian.li@microsoft.com}
\orcid{0000-0001-9547-3449}
\affiliation{%
  \institution{Microsoft Research Asia}
  \city{Beijing}
  \country{China}
}

\author{Chengran Xu}
\email{cxu429@wisc.edu}
\orcid{0009-0007-2363-1066}
\affiliation{%
  \institution{University of Wisconsin–Madison}
  \city{Madison}
  \state{WI}
  \country{USA}
}

\author{Yifang Wang}
\authornote{Yifang Wang is the corresponding author.}
\email{yifang.wang@fsu.edu}
\orcid{0000-0001-6267-9440}
\affiliation{%
  \institution{Florida State University}
  \department{Department of Computer Science}
  \city{Tallahassee}
  \state{Florida}
  \country{USA}
}

%%
%% By default, the full list of authors will be used in the page
%% headers. Often, this list is too long, and will overlap
%% other information printed in the page headers. This command allows
%% the author to define a more concise list
%% of authors' names for this purpose.
\renewcommand{\shortauthors}{Guo et al.}

%%
%% The abstract is a short summary of the work to be presented in the
%% article.
\begin{abstract}
Humans increasingly collaborate with LLM-based agents through conversational interfaces, yet complex work also unfolds in existing specialized applications where task state, artifacts, and human judgments evolve outside the conversation. 
This creates \textit{grounding asymmetry}: the human's understanding advances through situated work while the agent remains grounded in a lagging conversational record. 
Using scientific discovery as an illustrative domain, we investigate this problem through a formative study with five researchers. 
Informed by the findings, we propose the \fourstepframework{}, a conceptual framework comprising \textit{Route}, \textit{Work}, \textit{Read Back}, and \textit{Ground}. 
We operationalize the framework in \toolname{}, a general technical pipeline that supports dynamic routing, multi-layer read-back, and selective, explainable grounding. We instantiate the pipeline in two scientific discovery tasks: \caseliteraturesynthesis{} and \casenetworkanalysis{}. 
An exploratory evaluation with twelve researchers examines its perceived usefulness, usability, and limitations, yielding design implications for human–agent collaboration across conversational interfaces and specialized applications.
% We conduct an exploratory evaluation with twelve researchers and examined its usefulness, usability, and limitations, yielding implications for human–agent collaboration across conversational interfaces and specialized applications.
% and evaluate it with twelve researchers against conventional conversational workflows. 
% Results show improved usability and perceived usefulness, reduced workload, and strong support for selective, traceable, and revisable grounding.
\end{abstract}

%%
%% The code below is generated by the tool at http://dl.acm.org/ccs.cfm.
%% Please copy and paste the code instead of the example below.
%%



\begin{teaserfigure}
\centering
  \includegraphics[width=\textwidth]{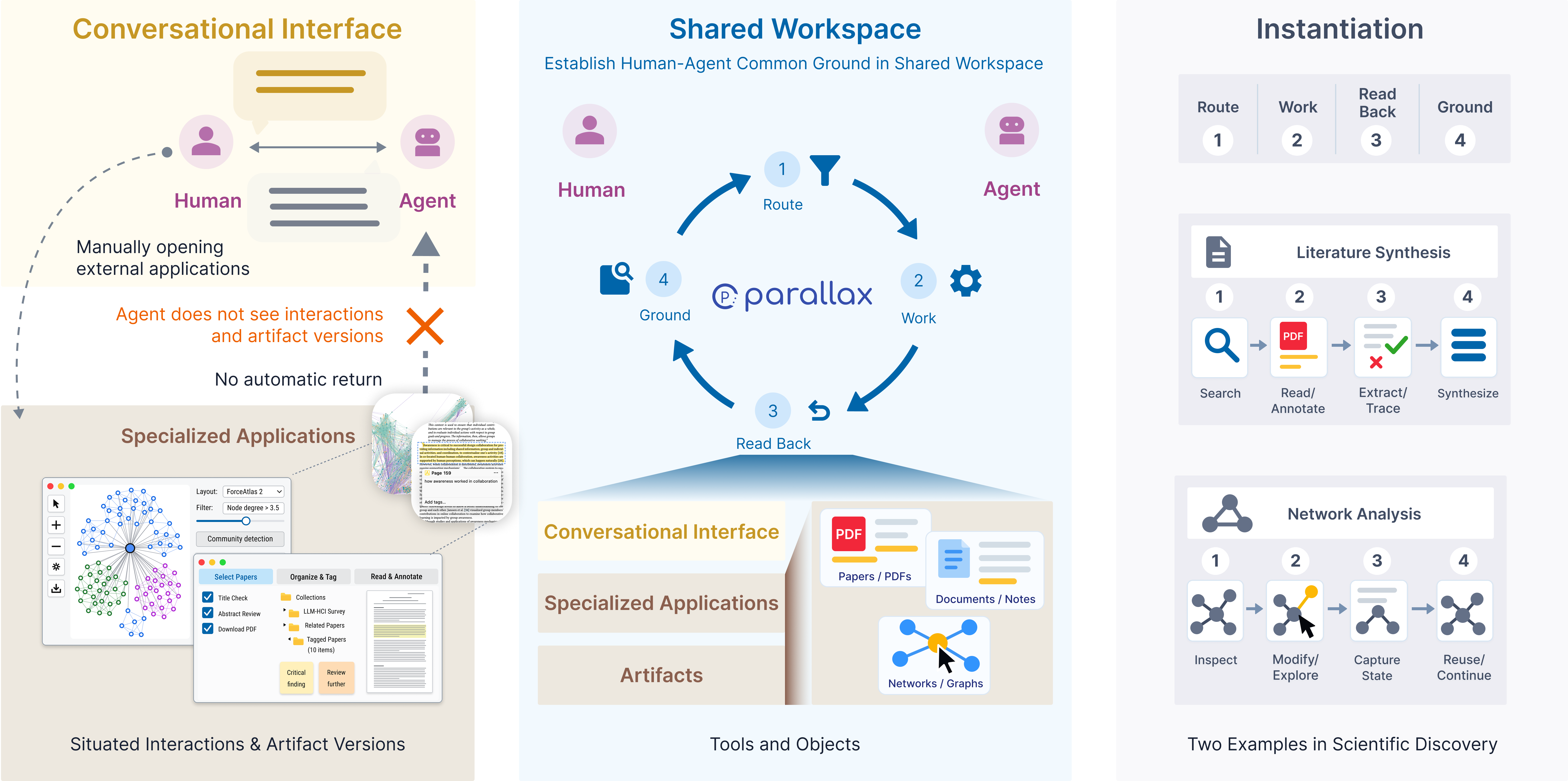}
    \caption{Overview of \toolname{}. Conventional conversational workflows can leave the \textit{Agent} grounded in an outdated conversational state after the \textit{Human} performs situated Work elsewhere (Left). \toolname{} introduces the \fourstepframework---\textit{Route}, \textit{Work}, \textit{Read Back}, and \textit{Ground}---that establishes the \textit{Common Ground} for Human--Agent collaboration (Center). We implement this framework in \toolname~and instantiate it in \caseliteraturesynthesis and \casenetworkanalysis (Right).}
  \label{fig:teaser}
\end{teaserfigure}

% \received{20 February 2007}
% \received[revised]{12 March 2009}
% \received[accepted]{5 June 2009}

%%
%% This command processes the author and affiliation and title
%% information and builds the first part of the formatted document.
\makeatletter
\let\originalfnsymbol\@fnsymbol
\renewcommand{\@fnsymbol}[1]{%
  \originalfnsymbol{\numexpr#1+1\relax}}
\makeatother

\maketitle

\makeatletter
\let\@fnsymbol\originalfnsymbol
\makeatother

\section{Introduction}

% P1.1 Background — CLI agents and human–AI teaming
LLM-based agents are increasingly positioned as collaborators rather than answer engines: they decompose goals, write and run code, call tools, and sustain multi-step workflows over hours or days~\cite{wu2022ai, yao2023react, arawjo2024chainforge}.
Conversational interfaces, from chat to CLI agents such as Claude Code~\cite{claudecode} and Codex~\cite{codex}, have become the central communication layer for this human--AI (HAI) teamwork, letting users express goals, constraints, and corrections in natural language, from everyday tasks to expert work~\cite{licklider1960man, heer2019agency, engelbart2023augmenting}. 

% P1.2 why they need external tools/apps (do not introduce workspace here)
%     introduce concept: shared workspace
Yet complex work rarely happens in conversation alone. 
It also unfolds in existing local and web applications that provide mature, field-tested affordances accumulated through years or decades of engineering and use. 
These tools strengthen the HAI team by expanding both what it can do and what the \textit{Human} can express: they enable visual inspection, direct manipulation, and domain-specific action that today's agents cannot yet reproduce on demand and in real time, while giving humans ways to convey preferences and constraints that are difficult to articulate in language~\cite{shneiderman1983direct, hutchins1985direct, shen2026interaction}.
The conversational interface and these specialized applications constitute a \textit{Shared Workspace} in which the state of a complex task or project accumulates.
% These applications are therefore not merely tools an agent can call; they constitute the \textit{shared workspace} in which the state of a complex task or project accumulates. 
This state is distributed across working documents, application states, evolving artifacts, and intermediate decisions, rather than being contained in the conversational history alone~\cite{hutchins1995cognition, hollan2000distributed}.
% This state resides across curated literature, analysis outputs, evolving artifacts, and intermediate decisions rather than in the conversational history alone~\cite{hutchins1995cognition, hollan2000distributed}.
Conversational interfaces, then, serve not to replace these applications \revised{R1.5}{but to provide} a layer for agents and humans to coordinate work across them: much like Tony Stark relies on his suit~\cite{ironman2008}, the agent relies on existing applications to turn general intelligence into situated, domain-specific capability.
% When an AI agent, accessed through such a conversational interface, joins this ecology, it must therefore participate in a grounding environment whose state extends well beyond the chat interface.

% Existing work and the gap: common ground breaks at tool boundaries. 
% introduce concept: grounding asymmetry
However, current approaches make this connection largely one-way: agents can act automatically through applications (\eg, computer-use agents~\cite{claudeconnectors, deng2023mind2web, zhou2024webarena, xie2024osworld, zhang2025appagent}) or generate artifacts for humans to manipulate (\eg, generative user interfaces~\cite{cao2025generative, shen2025interactionaugmented, chen2026generative, shen2026interaction}), but these agents either operate fully autonomously with little \textit{Human} feedback or fail to bring information about subsequent \textit{Human} actions back into the conversation. 
Materials collected, procedural knowledge generated, and artifacts produced and revised can therefore disappear from the \textit{Agent}'s view.
We call this mismatch \textit{grounding asymmetry}: the \textit{Human}'s understanding and task state \revised{R1.5}{evolve} through situated interactions in specialized applications, while the \textit{Agent} remains grounded in a lagging conversational record.
\textit{Common Ground}, the mutual knowledge on which HAI activity depends, can break down at the boundary between the conversational interface and specialized applications~\cite{clark1991grounding,clark1996usinglanguage}, leading to teamwork failures: the \textit{Agent} may repeat rejected suggestions, reason from obsolete artifacts, or propose next steps that conflict with decisions the \textit{Human} has already made. 
Humans must then manually reconstruct this missing state before collaboration can continue, creating additional articulation work.
% Researchers must then reconstruct this missing state manually before collaboration can continue--additional articulation work that our formative study observes across both general research workflows and domain-specific scientific analysis.

% Our contibution & test domain - scientific discovery
In this work, we use scientific discovery as a representative scenario to explore grounding asymmetry in human-agent teamwork\revised{}{, as the problem is particularly salient there: complex tasks are iterative, tool-intensive, and heavily reliant on \textit{Human} judgment.}
% 
% This problem is particularly salient in scientific discovery, where consequential work spans multiple tools, artifacts, and stages of inquiry.
% This problem is particularly salient in scientific discovery, where consequential work is distributed across a heterogeneous ecology of general-purpose and field-specific applications.
% This coupling is especially consequential in scientific discovery.
Agents already assist with literature searches, ideation, and data analysis~\cite{boiko2023autonomous, shao2025sciscigpt, pu2025ideasynth, feng2026cocoa}, yet the substance of scientific work remains embedded across a heterogeneous ecology of general-purpose and field-specific applications---for example, Zotero~\cite{murimboh2012zotero} and Google Scholar~\cite{google-scholar} for literature management, Gephi~\cite{bastian2009gephi} for network analysis, and Benchling~\cite{benchling} for life-science research---where researchers exercise their expert judgment.

We first investigate this problem through a formative study with five researchers from multiple fields, examining expert workflows spanning different scientific discovery activities to understand the transition structure of human–agent workflows and the content and use of the \textit{Common Ground} that must be carried back into the conversation. 
% \textit{(1) the transition structure of the team's workflow}
% when and why do the HAI team move between conversational interfaces and the shared workspace during complex research work? 
% and \textit{(2) the content and use of the common ground that must come back}:
% what information are meaningful and should be returned to the conversational interface, at what semantic level should they enter shared grounding information? Moreover, how can agent retrieve relevant read-back information in subsequent tasks, in order to keep human–AI teaming continuity? 
% 
Based on the resulting findings and design requirements, we first propose the \fourstepframework, a four-step conceptual framework comprising \textit{Route}, \textit{Work}, \textit{Read Back}, and \textit{Ground}, which supports information sharing between the conversational interface and specialized applications to establish and maintain \textit{Common Ground} between the \textit{Human} and the \textit{Agent}.
% in which a conversational coordination layer operates over the shared workspace \wyf{(Fig.~\ref{teaser})}. 
% \textit{Route} handles the outbound transition from the conversational interface to the shared workspace when the team recognizes that the information available in the current conversational context is no longer sufficient to advance the task.
% \textit{Work} captures task-relevant information from situated activities that take place in the shared workspace.
% \textit{Read Back}, the core step, closes the loop by creating a continuous return path through which situated activities and results in the shared workspace become available to the conversational interface for humans and agents to inspect, correct, and build on.
% Finally, \textit{Ground} integrates information from the conversation with the read-back context to update the team's common ground and support continued human–agent collaboration.
% 
Second, we implement this framework through a general technical pipeline, \toolname, which supports dynamic routing, work in specialized applications, multi-layer read-back, and selective grounding.
Using task-specific plugins and interaction designs, we instantiate the pipeline in two illustrative scientific discovery tasks: \caseliteraturesynthesis, a general research activity shared across fields, and \casenetworkanalysis, a domain-specific, data-intensive task that nonetheless recurs in many disciplines.
% literature synthesis, representing a general research activity across fields, and network data analysis, representing a common analytical task across diverse disciplines, with task-specific plugins and interaction designs.
% 
% evaluation
% We use the two instantiations as design probes with twelve researchers to examine how the same grounding loop plays out, using conventional conversational-AI workflows as points of reference.
% We examine how the proposed framework and technical pipeline support human–agent grounding across conversational interfaces and specialized applications within the shared workspace, and how participants experience their usefulness, usability, and limitations in situated scientific tasks. 
% We further draw on participants' comparative reflections and qualitative interviews to probe the conceptual framework and technical design, and to identify opportunities for future human–agent systems. 
We \revised{}{then} use the two instantiations as design probes with twelve researchers\revised{}{, comparing them with a conventional conversational workflow to examine perceived usefulness, usability, and limitations}.
% We then use these two instantiations with a baseline tool to probe the proposed framework and technical pipeline with twelve scientists. 
% Our evaluation focuses primarily on participants’ workflow experiences, observed breakdowns, and qualitative feedback to understand how the framework supports human–agent teamwork across conversational interfaces and the shared workspace, and to derive implications for future system design.
Our contributions are:
\begin{itemize}
    \item A formative study with five researchers from different scientific fields on when and why work moves between conversation and applications and what information must return to the \textit{Agent} to sustain collaboration.
    \item A conceptual framework called the \fourstepframework{} (\textit{Route}-\textit{Work}-\textit{Read Back}-\textit{Ground}) for human–agent collaboration across conversational interfaces and specialized applications, operationalized by the general pipeline \toolname{}, with multi-layer read-back and selective grounding mechanisms, and instantiated in \caseliteraturesynthesis and \casenetworkanalysis. 
    % organized around a \textit{Route}-\textit{Work}-\textit{Read Back}-\textit{Ground} loop that maintains task continuity and the HAI team's common ground. 
    % 
    % A general technical pipeline (\toolname{}) that operationalizes this framework through multi-layer read-back and grounding mechanisms and instantiated in two scientific discovery tasks: literature synthesis and network data analysis.
    
    % \item An evaluation with twelve researchers, examining perceived usefulness, usability, and limitations of the framework and \toolname{} and deriving implications for human--agent collaboration across conversational interfaces and specialized applications in scientific discovery and beyond.
    \item An \revaddbyyifang{exploratory} evaluation with twelve researchers \revisedbyyifang{AC.4, AC.11, R1.2, R2.4}{across \caseliteraturesynthesis{} ($n=8$) and \casenetworkanalysis{} ($n=4$)}, examining \revadd{the} perceived usefulness \revadd{and} usability of \toolname{}. 
    \revisedbyyifang{}{We further summarize design implications for these two workflows from the empirical findings. Drawing on the \fourstepframework framework, we also outline directions for future research on human--agent collaboration in other discovery tasks and in settings beyond scientific discovery.}
    % deriving implications from our two example workflows and empirical findings about human--agent collaboration across conversational interfaces and specialized applications, as well as implications for other scientific discovery tasks and beyond.
    % \revadd{showing how common ground depended not only on identifying the same passage or graph attribute, but also on coordinating its use in the next claim or action.}

    % examining the usability and effectiveness of the framework and \toolname{} to support continuity and coordination in human--agent teamwork, and inspiring design implications for future human--agent systems that span conversational interfaces and shared workspaces in scientific discovery and beyond.
\end{itemize}

\section{Related Work}
\label{sec:related-work}

Our work builds on three relevant areas: grounding in human--AI communication, human--agent collaboration across existing workspaces, and HAI for scientific discovery.

\subsection{Enhancing Grounding in Human--AI Communication}
\label{subsec:related-human-genai-communication}

\revised{}{Effective collaboration depends on \textit{Common Ground}: the knowledge, assumptions, evidence, and task state that collaborators understand to be shared~\cite{clark1991grounding,clark1996usinglanguage}.} Grounding is the interactive process through which collaborators establish and repair this mutual understanding until it is sufficient for the current purpose~\cite{clark1991grounding}. What can become \textit{Common Ground} depends partly on what a communication medium makes visible and persistent; workspace-awareness and analytic-provenance research similarly shows that prior actions and intermediate states help collaborators interpret how shared work develops~\cite{dourish1992awareness,gutwin2002workspace,gotz2009characterizing,ragan2016provenance}. \revised{}{In human--AI communication, users may struggle to express tacit or fine-grained task state through language alone, while LLMs can presume \textit{Common Ground} instead of establishing it~\cite{zamfirescupereira2023johnny,shaikh2024groundinggaps,shaikh2025rifts}.}

One line of work therefore broadens the channels through which users communicate intent. Interaction-augmented instructions combine natural language with graphical or direct-manipulation input~\cite{shen2025interactionaugmented}\revised{}{, and DirectGPT makes object manipulation part of} language-based interaction~\cite{masson2024directgpt}. \revised{}{Related systems make prompts, model outputs, transformations, and evolving task structures inspectable and editable through graphical, spatial, or generated interfaces~\cite{wang2023dataformulator,wang2024dataformulator2,wu2022ai,wu2022promptchainer,arawjo2024chainforge,suh2023sensecape,jiang2023graphologue,gero2024sensemaking,cao2025generative}.} These approaches \revised{}{let users convey more than} text, but largely within \revised{}{AI-mediated surfaces}.

A complementary direction acquires grounding information from the AI side. Human--LLM grounding research studies clarification and follow-up for resolving underspecified requests~\cite{shaikh2024groundinggaps,shaikh2025rifts}, while proactive systems identify missing information and ask targeted questions before proceeding~\cite{huang2025proactive}. Other work infers context from observed activity\revised{}{: General User Models (GUMs) derive} confidence-weighted propositions about user knowledge and preferences from multimodal computer-use observations and use them to contextualize assistants across applications~\cite{shaikh2025gum}. Such work \revised{}{shows} that grounding can draw on both explicit elicitation and observed behavior, but \revised{}{it typically aims to clarify a request or model the user broadly, not to maintain} the evolving evidence and decisions of a particular joint task. \revisedbyyifang{R2.2}{ThinkFlow~\cite{chen2026thinkflow} captures a reasoning workflow from conversation for reuse in similar tasks, while interaction-augmented instructions~\cite{shen2025interactionaugmented} use GUI interactions such as brushing to specify more precisely what a prompt refers to. 
\toolname{} addresses a different case. 
When a researcher highlights a passage or adjusts a graph layout in another application, for example, they are doing their own work, not instructing the \textit{Agent}. 
\toolname{} lets the \textit{Agent} use this work later while keeping the researcher's explicit decisions distinct from the \textit{Agent}'s inferences.
% \toolname{} addresses a complementary problem: when work in another application was not itself an instruction, how can the agent use it in a later exchange while distinguishing what the user explicitly decided from what the agent inferred?
}

\subsection{Human--Agent Collaboration Across Existing Workspaces}
\label{subsec:related-human-ai-collaboration}

Human--Agent collaborators must coordinate who acts, \revised{}{which changes they communicate}, and how they \revised{}{track} task progress. \revised{}{Mixed-initiative interaction, automation-as-team-player research, and Coactive Design stress appropriate shifts in control with observability, predictability, and directability in joint work~\cite{horvitz1999mixed,klein2004teamplayer,johnson2014coactive}.}

Recent agent research increasingly treats existing software as an environment for agent action, spanning web and computer-use benchmarks (\eg, WebArena and OSWorld) and systems for desktop or multi-application execution~\cite{deng2023mind2web,zhou2024webarena,koh2024visualwebarena,xie2024osworld,zhang2025ufo,lu2024omniparser,qin2025uitars,xu2024agentcompany}. This work substantially advances the path \textit{Human} \textit{instruction $\rightarrow$} \textit{Agent} \textit{plan $\rightarrow$} \textit{Agent} \textit{action in an application}. Yet the \textit{Human} remains the primary actor in many tasks requiring perceptual judgment, evidence verification, interpretation, or domain-specific manipulation.

Prior sensemaking and analytic-provenance systems (\eg, Threddy and ProvenanceLens) show that \textit{Human} interaction can encode attention, evolving judgment, transformations, findings, and visual state~\cite{kuznetsov2022fuse,liu2022crystalline,kang2022threddy,gotz2009characterizing,ragan2016provenance,narechania2025provenancelens}. However, these histories primarily support \textit{Human} recall, sensemaking, or reproducibility. We instead study the complementary path \textit{Human} \textit{work in an application $\rightarrow$ task-semantic interpretation $\rightarrow$ grounded} \textit{Agent} \textit{continuation}, treating situated \textit{Human} activity as coordination-relevant evidence that can return to the \textit{Agent}.

\subsection{Human--AI Collaboration for Scientific Discovery}
\label{subsec:related-ai-scientific-discovery}

AI increasingly supports literature analysis, hypothesis generation, experiment planning, molecular design, data interpretation, and scholarly communication~\cite{wang2023scientificdiscovery}. One direction \revised{}{automates more} of the scientific process \revised{}{with} agents: ChemCrow and CRISPR-GPT coordinate language models with domain-specific tools~\cite{bran2024chemcrow,huang2024crisprgpt}, \revised{}{and} The AI Scientist \revised{}{runs} an end-to-end loop spanning idea generation, experimentation, analysis, manuscript generation, and review~\cite{lu2024aiscientist}. These agents \revised{}{show promise for executable,} machine-verifiable tasks, although many research activities still depend on \textit{Human} interpretation and validation.

A complementary line of research on human--AI interaction keeps researchers \revised{}{in charge of} consequential judgments. Interactive AI systems support research ideation and hypothesis development~\cite{pu2025ideasynth,garikaparthi2025iris}, literature exploration and in-situ reading~\cite{palani2023relatedly,kang2022threddy}, and empirical analysis and research production~\cite{shao2025sciscigpt,dang2025corpusstudio}\revised{}{; in each, AI speeds up} particular activities while researchers \revised{}{interpret evidence, refine} directions, and \revised{}{decide what to do} next.

Most \revised{}{of these} systems, however, \revised{}{target a single} stage or task, while scientific work spans heterogeneous work surfaces in which different forms of task state accumulate: search trajectories, literature judgments, annotations, analytical state, visualization decisions, and evolving arguments. When researchers move among these environments, the evidence needed for continued Human--Agent coordination does not automatically move with them. \toolname{} \revised{}{treats} the conversational \textit{Agent} as a coordination layer across existing research tools\revised{}{: it reads} back task-relevant interaction and Artifact state from situated Work and selectively \revised{}{incorporates it into later} Human--Agent collaboration.

\section{Formative Study}
\label{sec:formative}

\revised{}{Building on prior work, we} conducted a formative study with five researchers from multiple research fields to understand the obstacles to collaborating with AI agents across conversational interfaces and \revised{}{a} \textit{Shared Workspace} \revised{}{of} diverse research applications. \revised{}{Through semi-structured} interviews and retrospective workflow walkthroughs, \revised{}{we reconstructed} participants' recent agent-assisted research tasks\revised{}{, which informed} three formative questions:

\begin{itemize}
    \item \textbf{FQ1}: How do researchers distribute work using different tools in scientific discovery tasks?
    \item \textbf{FQ2}: When and why does human--agent grounding become insufficient in the conversational interface, and what information is needed to repair it?
    \item \textbf{FQ3}: What challenges arise when grounding information is incorporated into subsequent human--agent collaboration?
\end{itemize}

\subsection{Participants, Procedure, and Data Analysis}
\label{subsec:formative-method}

\paragraph{Participants.}
We interviewed five researchers from computational social science, network science, data science, visualization, and human--computer interaction who regularly used conversational agents in scientific work. Participants had 3--7 years of research experience and used a range of research and AI tools across literature review, analysis, visualization, coding, and writing. \revised{}{Appendix Table~\ref{tab:formative-participants} details participant characteristics.}

\paragraph{Procedure.}
Each remote session lasted approximately 45--60 minutes. Participants reconstructed a recent agent-assisted research workflow and described the tools they used, why they moved between work surfaces, what information or judgments emerged during situated work, and where grounding became difficult when collaboration resumed. Additional procedural \revised{}{and analysis} details are provided in Appendix~\ref{app:formative-study-details}.

\paragraph{Data Analysis.}
We analyzed interview notes, workflow descriptions, recordings made with participants' consent, and optional examples using a hybrid deductive--inductive coding approach. We compared cases iteratively and organized recurring patterns into three findings concerning tool coordination, grounding gaps, and the subsequent use of grounding information. Interviews conducted partly or fully in Chinese were translated into English for reporting. 
% Additional analysis details are provided in Appendix~\ref{app:formative-study-details}.

\subsection{Findings}
\label{subsec:formative-findings}

We summarize the key findings from the formative study as follows.

\finding{F1}{Researchers distributed work between conversational interfaces and specialized applications according to their complementary strengths}
\label{subsubsec:f1}

Participants increasingly used conversational interfaces as a central layer for working with agents on research tasks, often alongside local project materials and specialized research tools (E1--E5). They valued agents for rapid ideation, search, data analysis, and insight summarization, but none relied on conversation alone for complex research activities. Instead, they proactively moved into specialized applications for two main reasons. First, agent-generated results required \textit{Human} verification for scientific rigor. During literature review, participants returned to original papers and search interfaces to verify relevance, coverage, and factual accuracy (E2, E3, E5). As E2 explained, \textit{``There may still be hallucinations, so I will check it myself''}.

Second, specialized applications provided mature capabilities unavailable or less effective in conversational interfaces, including close reading and annotation, scholarly writing, and interactive network analysis. E3, for example, emphasized Gephi's direct-manipulation affordances: \textit{``The advantage of Gephi is that it is more interactive; I can work with layouts and community features directly''}. \revised{}{These applications let researchers inspect, manipulate, and refine \textit{Artifacts} in ways hard to reproduce through language alone.}

Researchers also expected routing between these environments to be \textit{mixed-initiative}. \revised{}{E2 preferred letting an agent conduct early search but expected to take control once they had inspected results and formed their own judgments.} Conversely, E3 wanted the agent to recognize when another application could better support the task: \textit{``I would want the agent itself to decide whether it needs to open external tools''}. \revised{}{Transitions thus} reflected coordination decisions about when conversational support was sufficient and when situated capability or \textit{Human} judgment was needed.

\finding{F2}{Effective grounding required both interaction trajectories and resulting artifacts}
\label{subsubsec:f2}

Grounding gaps emerged when consequential work in the \textit{Shared Workspace} was not visible to the \textit{Agent}. \revised{}{Researchers stayed aware} of both the conversation and their \revised{}{work elsewhere, while} the \textit{Agent} could remain grounded in an earlier conversational state. This \textit{grounding asymmetry} made \revised{}{later} collaboration less aligned with the researcher's actual progress.

Participants often had to transfer artifacts manually or explain changes, which could be cumbersome when relevant information was spread across tools (E2--E4). E2 said of Zotero~\cite{murimboh2012zotero}: \textit{``For Zotero, I have highlights and comments, and it takes a lot of effort to explain them again''}. \revised{}{The same held for} collaborative writing in Overleaf~\cite{qin2018overleaf}: \textit{``When I revise a paragraph in Overleaf, or a collaborator changes it, [the agent] cannot catch those changes, so I have to spend a long time explaining them again''}.

More importantly, manually transferring the latest artifact alone could still omit information needed for subsequent collaboration. E5, for example, wanted the agent to preserve the path through literature exploration: \textit{``I hope it can know that I first read Paper A, then moved to B, C, and D. There is a lot of back and forth in my reading''}. Such trajectories mattered because paper relationships and priorities changed as understanding developed.

At the same time, interactions became meaningful only in relation to the \textit{Artifacts} they affected. During literature review, knowing that a researcher highlighted or annotated something was insufficient without knowing the corresponding paper, passage, and interpretation (E2--E5). \revised{}{In network analysis,} E3 noted that subsequent assistance required the selected nodes, node features, current layout, and community characteristics. Effective grounding therefore \revised{}{had to link} what researchers did \revised{}{to} the \textit{Artifact} state \revised{}{that gave} those actions task meaning.

\finding{F3}{Current grounding practices created challenges of relevance, trust, and \textit{Human} control}
\label{subsubsec:f3}

Participants described three challenges in using captured grounding information for subsequent human--agent collaboration. First, not all captured activity remained relevant to the current task. In network analysis, for example, a later question might focus on a particular selected node or community, making unrelated exploration less useful. E3 warned against retaining unsuccessful exploration as active grounding: \textit{``Failed layout methods do not need to be recorded; they could mislead the agent''}. E2 similarly described casual scrolling during paper reading as noise that should not be over-interpreted, while E5 noted that not every reading note remained useful as priorities evolved.

Second, participants raised concerns about the \textit{trustworthiness} of agent-generated results when they could not trace how grounding information had been used. This made it harder to assess the scientific rigor of generated outputs. In literature review, E4 wanted explicit links between a synthesis and its grounding evidence: \textit{``I want the agent to tell me where the summarized points came from''}. E4 further envisioned annotations supporting later paper writing or an accompanying Markdown record, illustrating a desire to connect generated outputs back to their evidence.

Lastly, participants were concerned that grounding could become increasingly automated without sufficient \textit{Human} involvement. Incorrect capture or ambiguous interpretation could silently influence subsequent assistance, motivating boundaries on what information could be incorporated and when confirmation was required. E1 preferred that the system access \textit{``only the contents related to the project,''} with permissions \revised{}{set by the user}. These concerns suggest that shared grounding must remain selective, traceable, and revisable rather than \revised{}{accumulate all} observed activity.

\subsection{Design Requirements}
\label{subsec:formative-design-requirements}

\revised{}{From these findings, we derived three design requirements for common grounding across the conversational interface and \textit{Shared Workspace} in scientific work.}

\designreq{DR1:}{Support appropriate shifts between conversational interfaces and specialized applications in the \textit{Shared Workspace}.}
Researchers relied on conversational interfaces and specialized applications for different purposes (\findref{F1}). Beyond researcher-initiated transitions, agents should infer from conversational context when conversation is sufficient and when the task would benefit from other tools' capabilities, such as source verification, close evidence inspection, or direct manipulation. These transitions should remain transparent and user-directed, with a clear task-related rationale.

\designreq{DR2:}{Capture task-relevant grounding formed during situated work.}
Consequential information often emerged while researchers were observing, organizing, or manipulating Artifacts in the \textit{Shared Workspace} outside the conversational interface (\findref{F2}). A system should capture task-relevant interactions together with their resulting Artifact state and derive higher-level task semantics from these interaction--Artifact relationships. This grounding should be continuously updated as the task evolves so that subsequent human--agent collaboration builds on the latest shared understanding of actions, Artifacts, and decisions.

\designreq{DR3:}{Support selective, traceable, and revisable construction of shared task grounding.}
Researchers raised concerns about relevance, trust, and \textit{Human} control when grounding information was reused across evolving scientific tasks (\findref{F3}). A system should selectively activate grounding relevant to the current task, make \textit{Agent} outputs traceable to the evidence and interactions that informed them, and allow researchers to inspect, correct, or exclude consequential interpretations before they shape subsequent collaboration.
\section{Conceptual Framework}
\label{sec:framework}
Building on the design requirements, we introduce a conceptual framework to~\revised{R1.5}{support} information sharing between the conversational interface and specialized applications to further establish and maintain \revised{}{\textit{Common Ground}} between the \textit{Human} and the \textit{Agent}.
% \revised{R3.5}{Our formative study revealed a tension: researchers wanted the agent to follow their work across applications, but not to treat every action as a decision. E2 described having to explain Zotero highlights and comments again in conversation, and E5 wanted the agent to follow the path from one paper to another. E3, however, warned that a failed layout could mislead the agent. In response,}
% 
\revised{R3.6}{The framework is inspired by theories of grounding in communication~\cite{clark1991grounding,clark1996usinglanguage}, distributed cognition and workspace awareness~\cite{hollan2000distributed, gutwin2002workspace}, and interdependence in joint Human--Agent activity~\cite{johnson2014coactive}}, and structured in terms of core entities (Sec.~\ref{subsec:framework-entity}) and a four-step \fourstepframework (Sec.~\ref{subsec:framework-edge}). 
% The framework is inspired by theories of grounding in communication, distributed cognition and workspace awareness, and interdependence in joint Human--Agent activity~\cite{clark1991grounding,clark1996usinglanguage,hollan2000distributed,gutwin2002workspace,johnson2014coactive}, and structured in terms of core entities (Sec.~\ref{subsec:framework-entity}) and a four-step \fourstepframework (Sec.~\ref{subsec:framework-edge}). 
% Example: DuoDrama (CHI 2026) - "We design aworkflowthat originates from a conceptual formulation but is specified in a way that affords technical implementation (see Sec. 3.5). The workflow, inspired by performance theories, integrates immersive enactment and critical detachment within a single agent, enabling AI to support two-perspective reflection. We further detail its computational instantiation in our system (see Sec. 3.3.1 & Sec. 3.3.2), including the agent’s state transitions and data-flow structures." 

\begin{figure*} [t]
    \centering
    \includegraphics[width=\linewidth]{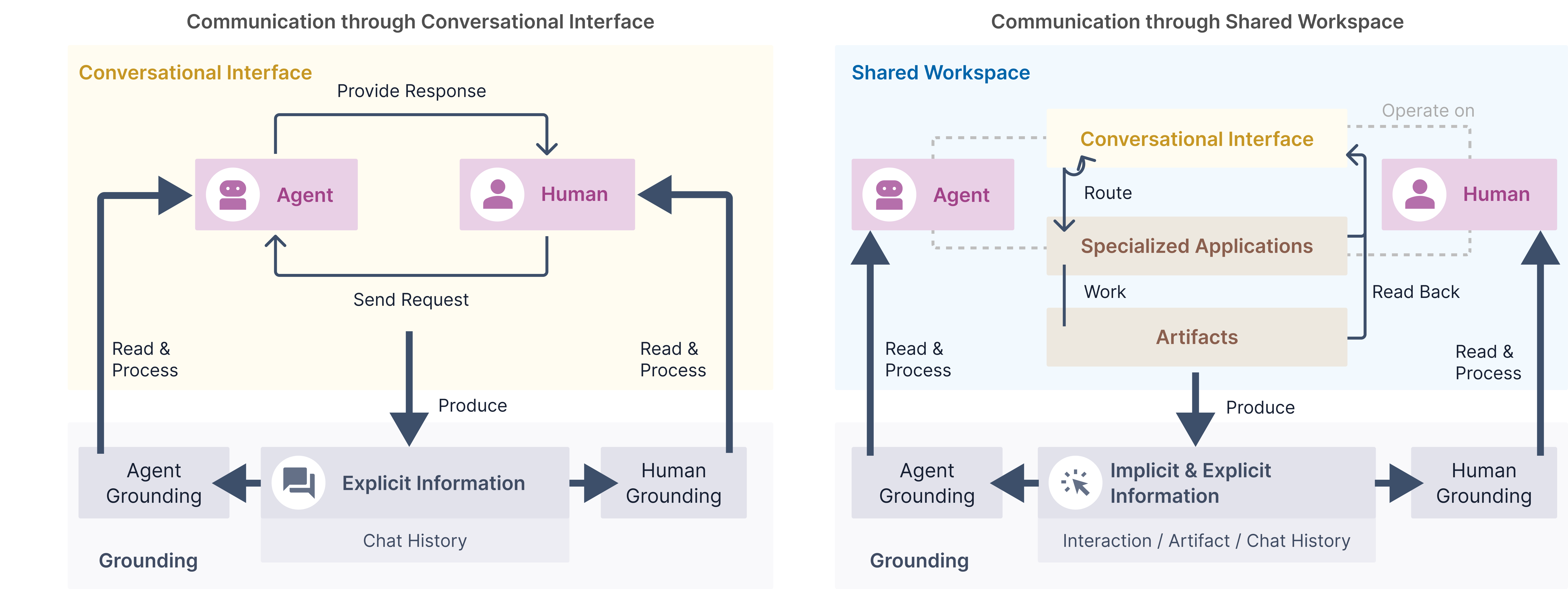}
    \caption{Comparison of the traditional workflow (Left), where human--agent communication occurs through the conversational interface, and \toolname{}'s workflow (Right), where communication extends through the \textit{Shared Workspace}.
    Thin arrows indicate the interaction workflow, while thick arrows indicate the grounding information processing flow.
    }    
    \label{fig:entity-relation}
\end{figure*}

\subsection{Entities}
\label{subsec:framework-entity}
We first define the core concepts in our framework as follows: 
% Table~\ref{tab:framework-entities} summarizes these concepts and their relationships:

\begin{itemize}
    \item \textbf{Human ($\mathbf{H}$).} 
    The \textit{Human}, typically a researcher, \revised{R1.5}{collaborates} with an AI \textit{Agent} on a complex scientific discovery task. 
    \textit{Humans} \revised{R1.5}{act} in both the \textit{Conversational Interface} and the \textit{Specialized Application}, contributing expert judgment and domain knowledge through explicit communication and situated interaction. 
    \revised{}{Task-relevant grounding thus spans conversation and situated work in the \textit{Shared Workspace}.}

    \item \textbf{Agent ($\mathbf{G}$).} 
    The \textit{Agent} is an AI collaborator that interprets the \textit{Human}'s discovery goals, communicates its understanding, generates responses using its internal knowledge or invoking external tools, and identifies when additional grounding information or specialized work is needed. 
    In our setting, the \textit{Human} interacts with the \textit{Agent} primarily through the \textit{Conversational Interface}. We do not assume that the \textit{Agent} can observe the entire computing environment, as some computer-use agents can. Access to \textit{Specialized Applications} and their state is instead mediated through Route, Work, and Read Back.
    \revised{}{Through this interface, the \textit{Agent} draws on the conversation history for subsequent tasks.} 

    \item \textbf{Shared Workspace ($\mathbf{S}$).} 
    % three elements
    The \textit{Human} and \textit{Agent} collaborate on a scientific discovery task in this broader environment, which comprises the \textit{Conversational Interface} and the \textit{Specialized Applications} used throughout the workflow. 
    Within this workspace, the \textit{Human} and the \textit{Agent} work with \textit{Artifacts} ($\mathbf{A}$) in \textit{Specialized Applications}. These \textit{Artifacts} are persistent task objects created, inspected, manipulated, or revised through situated Work. Examples include papers and annotations, datasets, code, and visualizations. We reserve \textit{Artifact} for these application-side task objects, excluding outputs exchanged only through the \textit{Conversational Interface}.

    \item \textbf{Common Ground ($\mathbf{C}$).} 
    % common ground
    The outcomes of these activities contribute to the \textit{Common Ground} between the \textit{Human} and \textit{Agent}, which we define as task-relevant information that both entities mutually treat as sufficiently established for their current collaborative purpose~\cite{clark1991grounding,clark1996usinglanguage}. 
    \revisedbyyifang{AC.7, R2.2, R3.5}{
    In a joint activity, \textit{Common Ground} includes the current state of the activity and the events that led to it, and it is often carried by an external representation that all participants can access~\cite{clark1996usinglanguage}. 
    We focus on the informational basis of \textit{Common Ground}, specifically how information about the \textit{Human}'s or \textit{Agent}'s activity in \textit{Specialized Applications} is collected and returned to the conversation.
    We treat information as sufficiently established, at the informational level, once the activity in the \textit{Specialized Application} has been captured and returned to the conversation, where both parties can inspect, filter, or correct it. 
    This availability to both parties does not by itself mean that the interpretation of that information is mutually established: whether the \textit{Human} and the \textit{Agent} understand the returned information in the same way still has to be worked out in the conversation that follows. 
    We therefore regard this availability as a precondition for higher-level mutual understanding between the \textit{Human} and the \textit{Agent}.
    % Once captured and returned, this information becomes available to both parties as a common reference that they can inspect, filter, or correct.
    % However, having access to the same information does not establish that both parties interpret it in the same way.
    % We therefore regard shared access to task-relevant information as a precondition for mutual understanding rather than evidence that mutual understanding has been established.
    % For example, capturing a highlighted passage establishes what the researcher selected, not what they meant by selecting it.
    }
    In conventional human-agent communication through a \textit{Conversational Interface} (Fig.~\ref{fig:entity-relation}, Left), grounding is established primarily through explicit conversational information, including natural language exchanges, user-provided files, and artifacts generated within the conversation, such as code and documents.
    In our scenario, by contrast, where communication is mediated through the \textit{Shared Workspace} (Fig.~\ref{fig:entity-relation}, Right), grounding additionally draws on implicit information: interaction logs and resulting \textit{Artifacts} and their versions. % workspace states
    Such implicit information is far larger in volume and noisier than the explicit information described above, and it differs in modality as well\revised{R1.5}{. It consists} of event streams, application state, and heterogeneous \textit{Artifacts} rather than natural-language utterances\revadd{, making it more complex to interpret}.
    % and it differs in modality as well---consists of event streams, application state, and heterogeneous \textit{Artifacts} rather than natural-language utterances---which makes it considerably more complex to interpret. 
    As a result, grounding becomes more challenging in this setting; at the same time, the richer information available allows the \textit{Common Ground} between \textit{Human} and \textit{Agent} to be more complete and their teamwork to be more efficient.
    % \revised{AC.7, R2.2, R3.5}{
    % % In general, we focus on the informational basis of \textit{Common Ground}. 
    % % We treat information as sufficiently established once the \textit{Human}'s activity in the application has been captured and returned to the conversation, where both parties work from it and the \textit{Human} can correct it. 
    % % This is a precondition for mutual understanding, not a demonstration of it, as for example, capturing a highlighted passage establishes what the researcher selected, not what they meant by selecting it.
    % }
    
\end{itemize}

\subsection{\fourstepframework}
\label{subsec:framework-edge}
Building on the entities, we introduce four relations (\ie, \textit{Route}, \textit{Work}, \textit{Read Back}, and \textit{Ground}) that specify how collaborative tasks \revised{R1.5}{are} coordinated and \textit{Common Ground} is maintained across them \revised{}{in the} \textit{Shared Workspace} (Fig.~\ref{fig:entity-relation}). 

\textbf{Route (R)} determines \textit{when and how} the next collaborative activity should proceed when the current grounding information available through the conversational interface is no longer sufficient to advance the task\revised{R3.6}{, \ie, falls short of the grounding criterion~\cite{clark1991grounding} (\textbf{DR1})}. 
Routing can be initiated by either the \textit{Human} or the \textit{Agent}, based on their current \textit{Common Ground}\revised{R3.6}{, so that each entity can direct the other~\cite{johnson2014coactive}}.
% , when additional capability, evidence, clarification, or situated judgment is needed to make further progress~\cite{horvitz1999mixed}.
For \textit{Agent}-initiated routing, the \textit{Agent} considers the current task state, goal, and unresolved needs to determine what should happen next and where that activity should take place. 
\revised{}{The resulting route may remain within the conversational interface, for example, to request further clarification or file sharing, or transition the activity to a \textit{Specialized Application}, where the \textit{Human} or \textit{Agent} can inspect or manipulate an \textit{Artifact}.}
Effective routing \revised{}{avoids} unnecessary transitions \revised{}{and makes} the rationale for each transition intelligible to the collaborators.

\textbf{Work (W)} refers to situated task activity in which the \textit{Human} or \textit{Agent} directly operates on an \textit{Artifact} within the \textit{Specialized Application}~\revised{R3.6}{(\textbf{DR2})}.
\revised{}{\textit{Work} generates task-relevant traces and states, including \textit{Interaction Logs} produced by the \textit{Human} or \textit{Agent} and resulting \textit{Artifact} versions.}
These traces and states then constitute a large body of implicit information that can enrich subsequent grounding activities\revised{R3.6}{, as cognitive work extends into external tools and artifacts~\cite{hollan2000distributed}}.
For example, during close reading, a researcher may highlight and annotate a paper in a PDF reader (\ie, the \textit{Specialized Application}). 
Here, the original PDF serves as the input \textit{Artifact}, while the annotated PDF constitutes a resulting \textit{Artifact} version that records the researcher's situated judgments.

% Read-back: only filter our noisy information
\textbf{Read Back (RB).} 
The products of \textit{Work}---the traces and states described above---do not inherently convey their task-level meaning.
An observed interaction may represent exploratory behavior, a tentative choice, or a decision that the \textit{Human} merely tried and later abandoned, and may therefore carry little relevance for subsequent grounding.
Moreover, these traces and states do not leave the \textit{Specialized Application} on their own\revised{R3.6}{, whereas collaborators working side by side rely in part on changes to artifacts to perceive each other's actions~\cite{gutwin2002workspace}}.
\textit{Read Back} therefore provides a continuous return path through which situated activity can be captured, interpreted, and returned to the \textit{Conversational Interface}\revised{R3.6}{, making the \textit{Human}'s situated activity observable to the \textit{Agent}~\cite{johnson2014coactive} (\textbf{DR2})}.
Beyond returning raw interactions and resulting \textit{Artifact} states, \textit{Read Back} should derive higher-level semantic information from these observations, such as the user's inferred intent, decisions, or task-relevant meaning~\cite{gotz2009characterizing,ragan2016provenance,shaikh2025gum}.
\revised{}{\textit{Read Back} concerns the capture and return of situated activity, not its activation in a particular turn; Sec.~\ref{subsubsec:shared-readback} specifies its layered representations.}
% \wyf{For the agent, readback provides perception: its next contribution starts from the team's actual state. 
% For the human, it is voice and verification: their actions count as communication without being re-narrated, and they can see — and fix — how the agent understood their external work. 
% For the team, it maintains common ground and continuity, so that collaboration resumes from the real state of the work rather than from an outdated chat history.}

% Grounding: filter sementically relevant information
\textbf{Ground (GD).}
\textit{Ground} determines which returned information should be activated as grounding information for the current task\revised{R3.6}{, since grounding need only be sufficient for the current purpose~\cite{clark1991grounding} (\textbf{DR3})}.
\revised{}{Grounding is ongoing, spanning conversational turns and possibly multiple sessions.}
The \textit{Agent} selects information based on the current task goal and constraints, explicit \textit{Human} judgments, and the provenance and uncertainty of the returned evidence; information not currently relevant in the broader \textit{Common Ground} remains available for subsequent tasks.
% This selection is guided by the current task goal and constraints, explicit \textit{Human} judgments, and the provenance and uncertainty associated with the returned information.
% The \textit{Agent} first automatically classifies the information returned through \textit{Read Back} according to its relevance to the current task: information deemed relevant is activated for the current interaction, whereas other information remains available in the broader \textit{Common Ground} and may become relevant to subsequent tasks.
For example, when a researcher asks the \textit{Agent} to summarize related work on a particular topic, the \textit{Agent} may use previously read-back folder or tag information from a PDF reader or reference manager to focus only on papers associated with that topic, while retaining the remaining papers for later use.
% For example, when a researcher asks the \textit{Agent} to summarize related work on a particular topic, the \textit{Agent} may infer from previously read-back information that the researcher has already organized papers in a PDF reader or reference manager using topic-specific folders or tags. 
% Rather than summarizing all previously reviewed papers, the \textit{Agent} can activate only those papers associated with the requested topic, while retaining the remaining papers and their associated reading history for possible use in later tasks.
\revised{}{The challenge is to do so without discarding provenance, overriding explicit \textit{Human} judgments, or treating uncertain interpretations as established state.} 
Next, the \textit{Human} can inspect or correct consequential selections through interaction with the \textit{Agent}, allowing \textit{Common Ground} to be revised as collaboration continues\revised{R3.6}{, which keeps the \textit{Agent} directable~\cite{johnson2014coactive}}. 
Please refer to Sec.~\ref{subsubsec:shared-grounding} for more details.
% The AI's response exposes the grounding it used, allowing the researcher to correct consequential interpretations or selections. 
% These corrections update the shared grounding state and can trigger another routing decision. 
% The loop is therefore iterative: a grounded response may resolve the current task, expose remaining uncertainty, or reveal the need for additional situated work.

The four steps form a grounding loop through which the \textit{Human} and \textit{Agent} build and selectively use \textit{Common Ground} as the task evolves\revised{}{; each subsequent task can revise it and trigger another cycle.}
\revised{R3.2, R3.6}{
Treating the four relations as distinct steps supports three design decisions. 
First, separating \textit{Route} from \textit{Work} makes the decision to leave the conversation explicit, so either party can initiate it and its rationale can be shown. 
Second, \textit{Work} stays in the application while \textit{Read Back} handles capture, so researchers keep using mature tools unchanged and the return path can be adapted to each application.
% Second, separating \textit{Work} from \textit{Read Back} lets researchers keep working in mature applications unchanged, while capture is handled by a distinct return path that can be adapted to each application. 
Third, separating \textit{Read Back} from \textit{Ground} lets the \textit{Agent} capture continuously but activate selectively, and lets the \textit{Human} inspect or correct what is activated.
% For example, an abandoned network layout can be retained with its provenance without shaping the next response, and the Human can inspect or correct what is activated. 
The decomposition also gives us a unit of analysis, which informed our evaluation design to assess each relation separately (Sec.~\ref{sec:user-study}).
% The decomposition also gives us a unit of analysis. 
% Using the two instantiations introduced in Section~5 below, we evaluate each relation separately and report where the loop was strained in each workflow (Section~7).
}

% Tiantian: 我突然想到了一个特别需要agent+read back的场景。我有时候让agent给我写网页或者小app，结果用的时候遇上了bug，每次我都觉得特别难给agent描述这个bug长什么样，因为我要描述的包括具体是哪个button、什么情况下去按、得到了什么反馈，这个太难了
% Yifang: 这个是否也属于我们readback的另一种场景？就是我们不一定要真的在external app操作，其实可以是interactions within any applications? internal generative UI app or existing app?

% Tiantian's comment: 
% Section 4.3: 我觉得这段其实就挺像你说的把两个具体application抽象出来，只是感觉抽象的目前entity（更像是数据结构）比较多，entity之间的linkage（也就是算法）感觉有点缺失. 比如说到底是怎么基于Grounding Component来做grounding的
    % Yifang: 那我感觉可以用entity-link来抽想表达？
    
% Previous 4.3: 4.3我有点lost，我读完4.2的期待可能接下来要讲这些state是如何结合semantic events来update和使用的。感觉4.3讲human control有点小奇怪，前面讲的更多还是agent的事情
% \input{sections/004_BridgeCLI_abstract}
\section{\toolname{}: Closing the Grounding Loop in Human--Agent Collaboration}
\label{sec:bridgecli}

We operationalize our framework in \toolname{}, a generalizable system architecture, and further instantiate it in two scientific discovery scenarios: \caseliteraturesynthesis and \casenetworkanalysis.

\subsection{General Technical Pipeline}
\label{subsec:bridgecli-overview}
\toolname{} implements the \fourstepframework as a shared runtime pipeline connecting conversational requests with situated work in the \textit{Specialized Applications}. 
A \textit{Human} request is first represented as a structured task specification; \textit{Interaction Logs} and \textit{Artifact} state produced during \textit{Work} are then read back into the \textit{Conversational Interface} and \textit{Grounded} against the current task before the \textit{Agent} responds or acts. 
For each instantiation (Sec.~\ref{subsec:bridgecli-literature} and Sec.~\ref{subsec:bridgecli-network}), the pipeline provides an \textit{adapter} that maps instantiation-specific objects, interactions, and constraints to these shared representations, while reusing the same processing logic.

\subsubsection{Task Resolver and Router}
\label{subsubsec:shared-task-specification}

The \textit{Task Resolver} converts each \textit{Human} request into a shared task specification $T$ with four fields: 
\[
T=\langle \textit{intent},\ \textit{scope},\ \textit{constraints},\ \textit{operations}\rangle.
\]
\tasktag{INTENT} represents what the \textit{Human} is trying to accomplish, 
\tasktag{SCOPE} identifies the portion of the task or the \textit{Artifact} implicated by the request,
\tasktag{CONSTRAINT} records requirements that must be met and exclusions that must be respected, 
and \tasktag{OPERATION} identifies additional actions needed to obtain sufficient grounding information to fulfill the \textit{Human} request, including interaction through a \textit{Specialized Application} when necessary.
% and \tasktag{OPERATION} identifies the actions required to highlight grounding information that are need to proceed the user request. 
Workflow \textit{adapters} then resolve \tasktag{SCOPE}, \tasktag{CONSTRAINT}, and \tasktag{OPERATION} against the objects and actions of each instantiation.
% Workflow \textit{adapters} map domain-specific requests and task objects into these fields
% while follow-up requests refine, extend, or replace the current specification as the task evolves.

The \textit{Router} compares the requirements in $T$ with the grounding information and capabilities currently available to the \textit{Agent} in the conversational interface. 
For \textit{Agent}-initiated routing, a request that can be fulfilled within the conversational interface is passed directly to the \textit{Ground} step; 
otherwise, the \textit{Router} identifies the missing information or required operation and directs subsequent activity to the \textit{Specialized Application} that can provide it. 
% The routing logic is shared, while \textit{adapters} specify which \wyf{capabilities} and \textit{Artifact} states are available in each workflow.

\subsubsection{Read-Back Processor}
\label{subsubsec:shared-readback}
\textit{Read Back} builds on prior work showing that interaction histories and evolving system state can preserve analytical provenance and reconstruct how work develops over time~\cite{gotz2009characterizing,ragan2016provenance,dou2009recovering}\revised{}{, and on work that abstracts often fine-grained, noisy interactions into higher-level structures and inferred semantics}~\cite{yan2021tessera,endert2012sensemaking, shaikh2025gum}.
% Raw interaction traces alone often remain too fine-grained, noisy, and with large volume to express task-level meaning, motivating abstractions that organize activity into higher-level structures and infer semantics from interaction~\cite{yan2021tessera,endert2012sensemaking, shaikh2025gum}
% Recent work further demonstrates that computer-use observations can be transformed into higher-level representations for subsequent AI assistance~\cite{shaikh2025gum}. 
For Human--Agent grounding, however, such abstractions must preserve evidentiary provenance and distinguish what \revised{}{observed \textit{Work} directly supports} from \revised{}{\textit{Human}-established or \textit{Agent}-inferred interpretations}.
We therefore define \textit{Read Back} as a progressive transformation through three shared representation layers. 
Raw \textbf{Interactions and Artifact States} capture observable actions and resulting \textit{Artifact} states. 
\textbf{Interaction Episodes} \revised{R1.5}{group} temporally or contextually related records into locally coherent periods of \textit{Work}. 
\textbf{Semantic Observations} \revised{R1.5}{represent} task-level meaning in three forms: \textit{descriptive} observations grounded in the captured state, \textit{explicit} interpretations provided by the \textit{Human}, and \textit{inferred} interpretations \revised{}{by the \textit{Agent} with an indication of uncertainty}.  
\revised{}{Provenance is preserved across the three layers, tying increasingly abstract representations to the underlying \textit{Work}.}
% Using the three layers, the system retains provenance throughout, so that as representations become more abstract they remain tied to the \textit{Work} on which they are based.
% Across the three layers, provenance is comprehensively retained so that increasing semantic abstraction does not sever an interpretation from the Work on which it is based.

The workflow \textit{adapters} stream two types of information into the \textit{Read-Back Processor}: \readtag{INTERACTION} and \readtag{ARTIFACT STATE}. 
For an ordered interaction stream $r_1,\ldots,r_n$, an \readtag{INTERACTION EPISODE} is represented as a contiguous subsequence
\[
E_k=\langle r_s,\ldots,r_e\rangle .
\]

The \textit{Read-Back Processor} starts a new interaction episode when the current period of \textit{Work} reaches a meaningful boundary. 
Such boundaries include the end or restart of a chat session, a switch in the active \textit{Artifact} or task object, a transition to a different operation family, or an explicit checkpoint created by the \textit{Human} or inferred by the system from a stable intermediate state. 
\revised{}{\textit{Adapters} map application events onto these cues: for example, opening a new paper can signal an \textit{Artifact} switch, and moving from layout configuration to node inspection can signal an operation-family transition.}
Once an episode closes, the processor derives provenance-linked \readtag{SEMANTIC OBSERVATION} records from its constituent interactions and artifact states, preserving the semantic distinctions above for the subsequent \textit{Ground} step.
% Shared boundary cues include session or lifecycle changes, changes in the active \textit{Artifact} or task object, transitions between operation families, and explicit workflow checkpoints; adapters map application-specific events onto these cues. 
% When an episode closes, the processor derives \readtag{SEMANTIC OBSERVATION} records according to the semantic distinctions above, yielding a common, provenance-linked representation that can be retained for subsequent Ground.

\subsubsection{Grounding Composer}
\label{subsubsec:shared-grounding}

\revised{}{\textit{Ground} determines which accumulated read-back information becomes active for the current task need, since grounding need only be sufficient for the collaborators' present purpose~\cite{clark1991grounding,clark1996usinglanguage}; not all retained information should shape every subsequent contribution.}
Unlike approaches that infer high-level user preferences from observed activity~\cite{shaikh2025gum}, our approach focuses on the evolving evidence for a specific joint task. 
Unlike memory systems that primarily retrieve useful stored information~\cite{packer2023memgpt,tan2025reflectivememory}, ours must also check whether that information is admissible and sufficient for the current task or whether remaining uncertainty calls for clarification or further \textit{Work}~\cite{zhang2025clarifying,testoni2024asking,ren2023robots}.
% Retaining task information is only useful if the system can decide what should matter for the current collaborative step. 
% Classical accounts of grounding emphasize that shared understanding need only be sufficient for the collaborators' present purpose~\cite{clark1991grounding,clark1996usinglanguage}, suggesting that accumulated information should not influence every subsequent contribution equally. 
% This also distinguishes Ground from adjacent approaches. 
% General User Models infer persistent propositions about a user's knowledge or preferences from observed activity~\cite{shaikh2025gum}, whereas our concern is the evolving evidence, decisions, and \textit{Artifact} state of a particular joint task. 
% Likewise, memory-management systems primarily focus on recovering useful stored information~\cite{packer2023memgpt,tan2025reflectivememory}; grounding additionally requires judging whether that information is admissible and sufficient for the current need, or whether unresolved uncertainty should motivate clarification or further Work~\cite{zhang2025clarifying,testoni2024asking,ren2023robots}.

\revised{}{We treat \textit{Ground} as four decisions over accumulated \textit{Read-Back} state: \textbf{Task Framing} from $T$ (Sec.~\ref{subsubsec:shared-task-specification}), \textbf{Task--Evidence Relevance Assessment} (\groundtag{RELATION}), \textbf{Evidence Selection} (\groundtag{SELECTION}), and \textbf{Evidence Sufficiency Evaluation} (\groundtag{SUFFICIENCY}).}
Other \textit{Read Back} information remains part of \textit{Common Ground} without becoming active grounding for the current turn.
% \textbf{Evidence Selection} applies \groundtag{SELECTION} to determine which relevant evidence can be used for the current task, based on instantiation-specific requirements and any additional constraints provided by the \textit{Human}.
% Finally, \textbf{Evidence Sufficiency Evaluation} applies \groundtag{SUFFICIENCY} to assess whether the selected evidence is \textit{insufficient}, \textit{partial}, or \textit{sufficient} for the current task, and whether further \textit{Work} is needed.

For each semantic observation $o_j$, \groundtag{RELATION} classifies its role in the current task \revised{}{$T$} as follows:
% assign one of three relations for each \textit{Read Back} record to decide whether this record is directly relevant to the current task, or as contextual information, or totally irrelevant.
\[
R(T,o_j)\in\{\textit{direct},\ \textit{contextual},\ \textit{unrelated}\}.
\]

\groundtag{SELECTION} then applies instantiation-specific requirements and any additional constraints from the \textit{Human} to determine which relevant evidence is usable for the current task. 
% by applying explicit \textit{Human}, \textit{Agent}, and \textit{Artifact} constraints. 
It prioritizes direct evidence and retains contextual evidence when needed.
In a related-work draft, for example, the \textit{Agent} may still exclude a relevant paper if the \textit{Human} has marked it ``do not cite'' in the PDF reader.
% \groundtag{SELECTION} excludes unrelated information that violates explicit \textit{Human}, \textit{Agent}, or \textit{Artifact} constraints, prioritizing direct evidence while retaining contextual evidence when needed to interpret or complete the task. 

\groundtag{SUFFICIENCY} evaluates the resulting ground sets against the requirements encoded in $T$. 
Missing required information produces an \textit{insufficient} assessment; otherwise, the grounding is classified as \textit{partial} or \textit{sufficient} and packaged for the \textit{Agent}.
% Missing required information produces an \textit{insufficient} assessment; otherwise, \textit{sufficient} or \textit{partial} grounding is assembled into a bounded evidence package for the \textit{Agent}. 
% Finally, \textbf{Evidence Sufficiency Evaluation} applies \groundtag{SUFFICIENCY} to assess whether the selected evidence is \textit{insufficient}, \textit{partial}, or \textit{sufficient} for the current task, and whether further \textit{Work} is needed.
Alongside the resulting output, \toolname{} preserves an \textit{explainable grounding trace} linking selected observations and their provenance to how they were interpreted and reflected in that output. 
If grounding is \textit{insufficient}, the missing information is instead returned to the \textit{Router} for another round of targeted \textit{Work}.

\begin{figure*} [t]
    \centering
    \includegraphics[width=\textwidth]{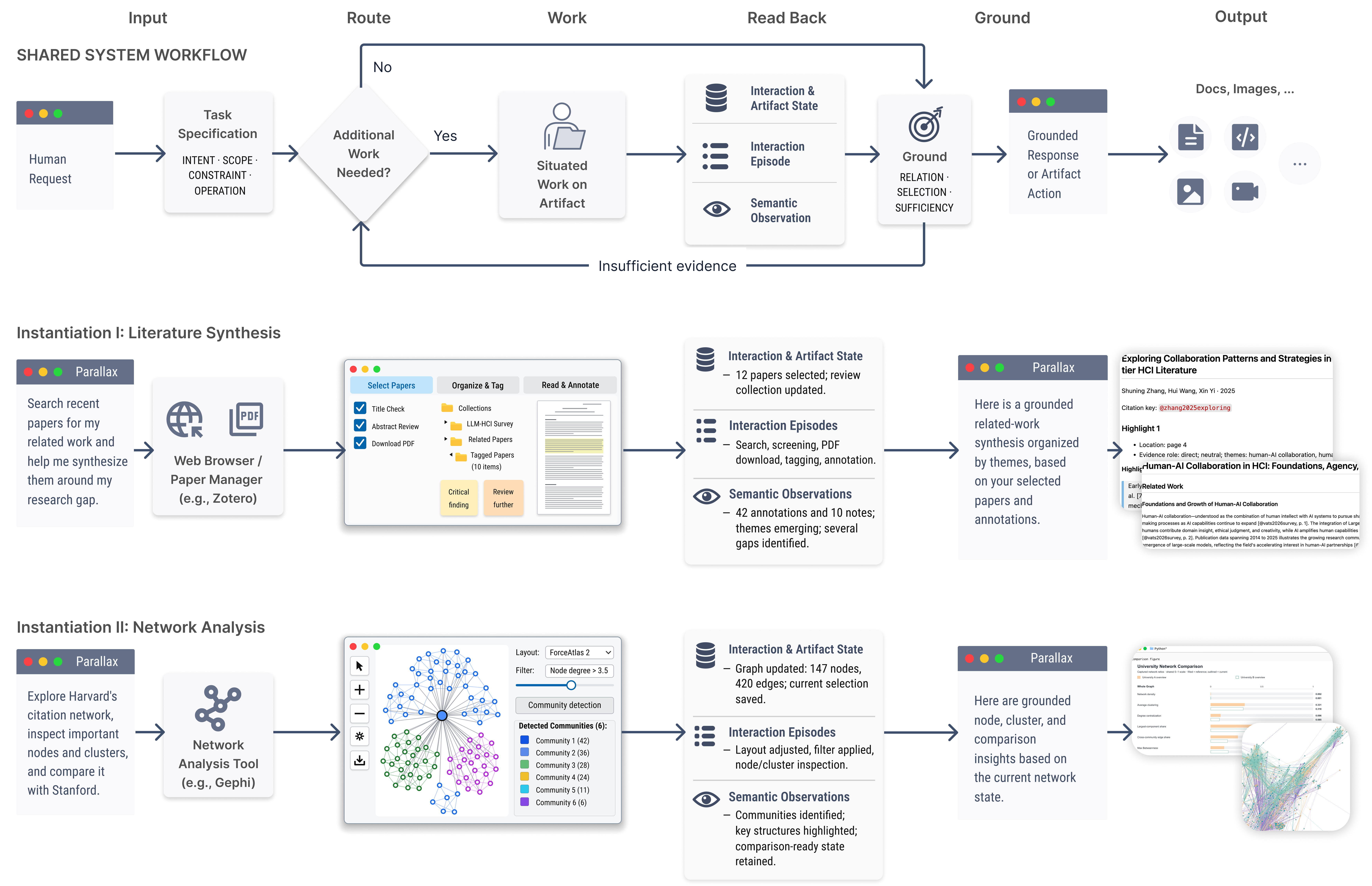}
    \caption{\toolname{} workflows. \caseliteraturesynthesis illustrates explicit grounding elicitation; \casenetworkanalysis illustrates observational grounding and task-conditioned reuse of historical state stored in the \textit{Common Ground}.}
    \label{fig:bridgecli-workflows}
\end{figure*}

\subsection{Instantiation I: Literature Synthesis}
\label{subsec:bridgecli-literature}

We use \caseliteraturesynthesis as an instantiation because it is a common research activity across disciplines that involves a complex workflow spanning browser-based search, close reading in PDF readers, evidence assessment, and synthesis.
Appendix~\ref{app:instantiation-literature-synthesis} details the instantiation-specific technical customization. 
Below, we illustrate the exploration workflow through a usage scenario. 

A researcher begins by describing a project topic, intended contribution, and tentative research gap to \toolname{}, and asks the conversational interface to find recent literature for a Related Work section.  
% Without \textit{Read Back}, the researcher faces two common options. They can ask the \textit{Agent} to search online and directly synthesize the literature, risking mischaracterized papers, unsupported comparisons, or an inaccurate synthesis structure. Alternatively, they can distribute the work across the conversational interface, browser, and PDF reader, but must then manually re-explain which papers were useful, why they mattered, and which passages supported particular claims before the \textit{Agent} can continue reliably.
As shown in Fig.~\ref{fig:bridgecli-workflows}, the \textit{Router} first directs the researcher to a search browser, where they inspect results and queue relevant papers for the PDF reader application. 
% The proposed gap is retained as a question to investigate rather than treated as an established claim. 
The researcher then reads the selected papers in the PDF reader, highlighting passages, writing comments, and marking papers they intend to cite. 
\textit{Read Back} captures these interactions and the associated content (\eg, annotations and judgments) during the close-reading process.

When the researcher returns to \toolname{} to generate related work, \textit{Ground} selects evidence relevant to the current synthesis, distinguishing direct and contextual \revised{R1.5}{evidence} and surfacing uncertain or insufficiently annotated papers for the researcher to review. 
If important claims remain weakly supported, \toolname{} can route the researcher back to additional search or close reading before synthesis continues. 
The researcher can confirm the citation range and section organization before the \textit{Agent} generates prose from this bounded evidence. 

Finally, \toolname{} generates the Related Work section together with an explainable trace that links the researcher’s annotations and source evidence to the corresponding generated paragraphs, making the synthesis more transparent and easier to verify. 
% \revisedbyyifang{AC.1}{
% Appendix~\ref{app:interpretation-walkthroughs} provides a concrete episode that illustrates this workflow.
% % Appendix~\ref{app:interpretation-walkthroughs} traces how P7 marked a paper for citation, confirmed its placement in a modeling subsection, and saw the highlighted passage used there in the generated review.
% }

\subsection{Instantiation II: Network Analysis}
\label{subsec:bridgecli-network}
We use \casenetworkanalysis as a second instantiation because it is a widely used method for analyzing relational data across disciplines and reflects many common data-driven workflows built around iterative inspection, parameter adjustment, and interpretation.\footnote{Network Science Society (\url{https://netscisociety.net/}) and NetSci Conference (\url{https://www.netsci2026.com/}).}
See Appendix~\ref{app:instantiation-network-analysis} for implementation details.

A researcher asks \toolname{} to explore a university paper--patent citation network and characterize its innovation landscape.
The \textit{Router} opens Gephi~\cite{bastian2009gephi} and loads the prepared dataset (Fig.~\ref{fig:bridgecli-workflows}). 
The researcher then adjusts layouts, changes colors, and explores individual nodes directly in the software. 
% \revised{AC.1}{Appendix~\ref{app:interpretation-walkthroughs} follows one such coloring request from the agent's initial instructions to the verified change in the University A graph after the participant asked again.}
\textit{Read Back} continuously captures the evolving graph state and salient interactions. 
After clicking a node, for example, the researcher returns to the conversational interface and asks, `\textit{`tell me about the node I just clicked.''} 
\textit{Ground} resolves ``the node'' from the latest captured interaction and returns a compact table of its attributes together with a summary of its neighbors and relationships filtered from the raw data. 
Similarly, after brushing a visual cluster in the network, the researcher asks, \textit{``tell me more information about this cluster.''} 
\toolname{} retrieves the identifiers of the selected nodes and edges, computes statistics, and returns grounded summaries and visualizations (\eg, semantic-group and internal-degree distributions) directly in the conversational interface. 
\revised{}{In conventional workflows, users must identify and transfer these nodes from Gephi manually.}
% These data exploration are very tedious in conventional workflow as users have to manually identify and transfer that node's information in Gephi for subsequent analysis. 
% Without \textit{Read Back}, the \textit{Agent} has no representation of which visual data point was clicked; answering the question would require the researcher to manually identify and transfer that node's information.

The retained state also supports reuse across multi-round conversations. 
For example, if a researcher requests the same layout and color scheme for another university's dataset, \toolname{} can retrieve the prior configuration from the updated \textit{Common Ground}, check its compatibility, and replay only transferable operations. 
% In this way, \textit{Read Back} makes otherwise ephemeral style configuration and analytical state available for continued conversation, comparison, and reuse without requiring the researcher to reconstruct the Gephi session manually.

\subsection{Implementation Details}
\label{subsec:bridgecli-implementation}

\toolname{} is \revised{}{a} local Python conversational system with a Rich\footnote{\url{https://github.com/Textualize/rich}} and Questionary\footnote{\url{https://github.com/tmbo/questionary}} \revised{}{terminal interface}. A coordinator maintains conversational and task state and connects to workflow-specific adapters. For literature review, Playwright-controlled Chromium\footnote{\url{https://playwright.dev/python/}} captures browser activity, while a custom PDF reader extension streams reading interactions and persistent paper, collection, tag, and annotation state. For network analysis, a custom Java module \revised{}{for} Gephi\footnote{\url{https://gephi.org/}} exchanges structured interaction events and visualization commands with the coordinator through bidirectional JSONL channels\revised{}{; each workflow keeps} separate task state and provenance.

\revised{}{In this deterministic-primary hybrid,} deterministic components segment interaction episodes, preserve provenance, enforce workflow constraints, check grounding sufficiency, and validate commands and citations. Claude Sonnet 4.6 \revised{}{(Anthropic Messages API) handles semantic interpretation}, including ambiguous request resolution, higher-level observations, task--evidence relation assessment, and grounded response generation. 
Model outputs are validated against structured schemas and available evidence before use in grounding~\revisedbyyifang{AC.2, R2.3}{(Appendix~\ref{app:results-additional-checks})}. 
Invalid outputs fall back to deterministic state; explicit \textit{Human} judgments \revised{}{override} inferences.
% \revised{AC.2, R2.2}{When the model proposes how a highlight relates to an aspect of the synthesis task, the literature adapter checks that the annotation and task aspect were supplied together as a candidate and that the proposed relation is an allowed label. For the same valid candidate, both \texttt{direct} and \texttt{contextual} can pass this check. Passing therefore does not establish which use the reader intended. During synthesis, the claim-plan validator checks how proposed claims use the linked evidence, while the prose validator checks whether the draft includes each required claim. Appendix~\ref{app:interpretation-walkthroughs} illustrates how these checks flag counterevidence used as positive support and a required qualification omitted from a draft. It also shows why a separate model-based evidence audit matters: a sentence can reference the correct claim yet report an interview preference as a measured improvement in accuracy.}

% \input{sections/05_Evaluation}
% \section{Technique Evaluation}
% \wyf{TODO: think about: if we also need technique evaluation (check Jelly paper)}

\section{User Study}
\label{sec:user-study}
In our study with researchers, we used both instantiations as design probes \revised{R1.5}{to assess} the perceived usefulness, usability, and limitations of \toolname{}\revadd{.} Three research questions guided the study:
% and further deriving implications for human–agent collaboration across conversational interfaces and the shared workspace in scientific discovery and beyond.
% Rather than treating the study as a performance benchmark, we use two scientific workflows to examine whether the Route--Work--Read Back--Ground loop corresponds to meaningful coordination needs when Human--Agent collaboration spans conversation and situated task work in a \textit{Shared Workspace}. 
% The study serves two complementary purposes: first, to characterize how \toolname{} compares with a conventional conversational-AI workflow in perceived workload, usability, usefulness, and task support; and second, to understand which parts of the proposed grounding framework participants find useful, limited, or in need of further design.
\begin{itemize}
    \item \textbf{RQ1:} % Grounding mechanisms
    How well does \sidecomment{R1.5}\toolname{} capture and use \textit{Shared Workspace} information needed for these human–agent tasks?
    % accurately and selectively capture, trace, and reuse information from ...
    % grounding requests, tool routing, semantic read-back, and user review capture and reuse app-side evidence needed for subsequent collaboration?
    \item \textbf{RQ2: } % User experience and task support
    Compared with a conventional conversational human--agent workflow, how useful and effective is \toolname{} in helping users move between the conversational interface and other applications in the \textit{Shared Workspace} to complete their tasks and \revised{R1.5}{meet their} needs? 
    \item \textbf{RQ3: }
    What are the advantages and limitations of using the \toolname{} pipeline to enhance human--agent grounding during scientific discovery tasks within the \textit{Shared Workspace}? 
    % What benefits, costs, control and privacy concerns, and boundary conditions arise when using BridgeCLI for cross-application scientific discovery workflows?
    % Such as human-agent teaming continuity
    % What challenges do users encounter when generating and adapting the UIs to suit their needs? Are these challenges primarily due to the limitations of the generation pipeline or the interaction mechanisms? -- Cite Jelly
    % What are perceived benefits and limitations of Synergi-augmented workflows? -- Synergi （UIST2023)
\end{itemize}

\subsection{Participants}
\label{subsec:evaluation-participants}

We recruited twelve researchers \revised{}{experienced with} AI or LLM-based tools \revised{}{for research and assigned each} to the domain \revised{}{best matching} their experience: eight in \caseliteraturesynthesis and four in \casenetworkanalysis. 
Participants included seven PhD students, three postdoctoral researchers, one research staff \revised{R1.5}{member}, and one junior faculty member, \revised{}{aged} 22 to 34 \revised{}{(Appendix Table~\ref{tab:user_study_participants})}. 
Their \revised{}{backgrounds spanned} human--computer interaction, data science, network science, and visualization. \revised{}{Participants varied in their experience with} tools for literature management, data analysis, and visualization. 
\revised{}{All were} at least 18\revised{}{,} provided informed consent\revised{}{, and received a \$20 gift card after the session; the study} received IRB \revised{R1.5}{approval}.
% \revised{}{Appendix Table~\ref{tab:user_study_participants} details participant demographics.}

\subsection{Baseline}
\label{subsec:evaluation-baseline}

\revised{}{We designed the Baseline to isolate the grounding workflow's contribution from} differences in model capability or tool access. Both conditions used Claude Sonnet 4.6 \revised{}{and the same CLI modality and} task-relevant research tools; they differed in whether \textit{Work} elsewhere in the \textit{Shared Workspace} could serve as structured grounding for later Human--Agent interaction. 
In the Baseline, participants used a conventional Claude CLI workflow\revised{}{:} the \textit{Agent} retained conversation history but had no structured access to situated \textit{Work}. To \revised{}{share} externally produced information, participants had to explicitly describe what they inspected or changed, transfer task information, or restate prior judgments and decisions. 
\toolname{} \revised{}{augmented the same model and tools with} the \fourstepframework mechanisms \revised{}{(Sec.~\ref{sec:bridgecli}), which selectively incorporate task-relevant interactions and \textit{Artifact} state into subsequent collaboration.} 
% \revised{AC.3}{Because participants in this Baseline transferred situated \textit{Work} to the \textit{Agent} themselves, we also compared \toolname{} with an automatic state-sharing condition, in which the \textit{Agent} directly received the same application records, using constructed sessions for each workflow (Appendix~\ref{app:state-sharing-comparison}).}

\subsection{Tasks and Procedure}
\label{subsec:evaluation-procedure}

Before the formal study, we conducted a pilot session with two participants to refine task scope, instructions, tutorials, and timing; pilot data were excluded from analysis. 
% The formal study covered two instantiations, \caseliteraturesynthesis and \casenetworkanalysis, with eight and four participants, respectively. 
Within each domain, participants completed one task \revised{}{per condition}, with materials and condition order counterbalanced. We analyze the two instantiations separately because their forms of \textit{Work}, \textit{Artifact} state, and grounding information differ.

\revisedbyyifang{AC.13, R3.7}{For \caseliteraturesynthesis, participants prepared two research topics they had previously begun exploring but had not comprehensively reviewed}, each with approximately 10--15 relevant papers and a tentative research question or a potential gap in the literature. Backup topics and paper collections were provided when needed. 
% \revised{R3.6}{Participants were asked to choose two topics familiar to them, but the topics were not matched for difficulty. Prior familiarity with the topics did not require having read the individual papers.} 
\revisedbyyifang{AC.5, AC.10, R2.4}{In both conditions, they began with clean copies containing no prior highlights, notes, or comments \revised{}{and were asked to read every paper}. \revised{}{Annotating during reading was required in the \toolname{} condition and recommended but optional in the Baseline, where they could instead} explain their understanding of the literature manually in conversation.} The task emphasized close reading and synthesis rather than initial discovery: \revised{}{they} inspected papers, \revised{AC.5, R2.4}{selected evidence for synthesis}, judged source relevance, and worked with the \textit{Agent} to produce a Related Work synthesis grounded in the paper collection and their research direction.

For \casenetworkanalysis, participants worked with four network datasets \revised{}{we prepared}, two in each condition. % 都是他们熟悉的数据
Each pair shared \revised{}{a} schema and overall structure but represented different entities \revised{}{(e.g., institutions)}. 
Using Gephi and the conversational \textit{Agent}, they explored individual nodes and their neighbors, brushed visual clusters and summarized their characteristics, and compared datasets for shared structural or semantic features. 
% These activities produced analytical state in Gephi that participants subsequently reasoned about conversationally. Under \toolname{}, relevant selections and graph state could be read back and grounded in later requests; under the Baseline, participants manually communicated the state they wanted the \textit{Agent} to use.

Each session began with consent, a background questionnaire, a study overview, and a tutorial. Participants thought aloud during both tasks. 
\revised{R3.7}{Each task was limited to 30 minutes, and participants were asked to complete as much of it as they could within that time. 
One coauthor moderated each session and provided assistance during the tasks, such as clarifying instructions and resolving technical problems, but did not guide participants' analytical choices (Appendix~\ref{app:formal-study-qualitative-analysis}).}
% \revised{R3.6}{During each task, one coauthor acted as the moderator, could clarify instructions and help resolve technical problems but did not guide participants' analytical choices. At the end of each task period, participants were asked to stop editing and leave the current result visible; a favorable assessment of the output was not a condition for ending the task.} 
After each task, participants evaluated the resulting output and completed NASA-TLX, SUS, and TAM questionnaires. After both tasks, they completed a custom questionnaire on the overall \toolname{} workflow and its key components, followed by a semi-structured interview covering existing practices, comparisons with \toolname{}, perceived advantages and limitations, and the potential value of \toolname{} in other scientific-discovery tasks.

\subsection{Measures and Analysis}
\label{subsec:evaluation-analysis}

To assess the effectiveness of the grounding framework (\textbf{RQ1}), participants rated the overall grounding workflow and each of \revised{}{the four relations} after using \toolname{}, with task-specific output ratings assessing whether the resulting synthesis or analysis reflected their evidence and judgments. 
\revisedbyyifang{AC.5, AC.10, R2.3}{We compared the two conditions in terms of task workload (NASA-TLX), usability (SUS), and usefulness (TAM) (\textbf{RQ2}).}
% Workload, usability, usefulness, and workflow fit (\textbf{RQ2}) were measured through NASA-TLX, SUS, and TAM measures of perceived usefulness, perceived ease of use, and behavioral intention after each condition\revdeleted{AC.5}{, together with descriptive behavioral measures such as task timing and conversational interaction where available}. 
% \revised{AC.5}{We report perceived workload and usability. 
% We use recorded interactions to illustrate how participants performed particular operations, not to estimate differences in completion time or correction frequency between conditions.
% } 
To examine how the proposed workflow relates to participants' existing practices and future expectations (\textbf{RQ3}), we analyzed think-aloud comments, open-ended questionnaire responses, and \revised{}{the comparative interviews described in Sec.~\ref{subsec:evaluation-procedure}.}

Given the small, domain-specific cohorts, we do not pool responses across task domains or conduct inferential significance tests. Instead, we report participant-level responses, counts and frequencies, and descriptive summaries; for paired Baseline--\toolname{} measures, we also report how many participants gave \toolname{} higher, equal, or lower scores relative to the Baseline. SUS \revised{}{uses standard 0--100 scoring}, TAM constructs are computed from their item sets, and NASA-TLX dimensions are reported descriptively. 
We conducted a thematic analysis~\cite{bowman2023using} of the qualitative data, focusing on grounding continuity, the four framework relations, comparisons with existing workflows, and emergent limitations and design opportunities. 
% Qualitative data are analyzed using a hybrid inductive--deductive thematic analysis organized around grounding continuity, the four framework relations, comparisons with existing workflows, and emergent limitations and design opportunities. 
\revisedbyyifang{AC.12, R1.3, R3.7}{
The first author coded the interview \revised{}{and open-ended questionnaire responses} and compiled the codes into a draft codebook organized by research question and interview topic. 
All authors then refined the codebook through discussion and used it to develop the themes \revised{}{(Appendix~\ref{app:formal-study-qualitative-analysis} presents representative prompts and details this process)}.
% The first author coded the interview responses and open-ended questionnaire responses, grouping them by research question and interview topic and comparing participants' accounts within each group. 
% Appendix~\ref{app:formal-study-qualitative-analysis} presents representative questions and describes how the authors refined the codebook and how the first author developed the themes.
}

\revisedbyyifang{AC.2, R2.3, R3.4}{For \caseliteraturesynthesis, we examined all eight participants' ratings of the completed related-work paragraph in both conditions across seven output-quality dimensions (Appendix~\ref{app:results-additional-checks})\revised{}{: \revised{}{fit with} what the participant intended and provided (\emph{Topic Relevance}, \emph{Information Accuracy}, and \emph{Consistency with Judgments}), coverage (\emph{Theme and Evidence Coverage} and \emph{Comprehensiveness}), and the result and its use (\emph{Coherent Organization} and \emph{Helpfulness for Framing}).}
}
\revisedbyyifang{AC.2, R2.3, R3.4}{
For \casenetworkanalysis, we examined all substantive graph tasks in the four participants' sessions. 
\revised{}{The unit of our correctness check is the \emph{graph request}: a single participant request \revised{}{asking} the \textit{Agent} to change the graph or answer a question about it, with a single outcome \revised{}{that can be checked manually} against the graph in Gephi to determine whether it is correct (Appendix~\ref{app:results-additional-checks}).}
% We defined a task as a request to change the graph or answer a question about it, such as coloring nodes by group, characterizing a brushed selection, transferring a configuration, or comparing two networks. 
% We counted each task once and assessed its final edit or answer against the participant's request and the recorded graph state. 
% For edits, we checked whether the requested change was applied to the intended network; 
% for analytical answers, we checked whether the reported values or labels described the intended node, selection, or network. 
% We recorded tasks that produced neither an edit nor an answer separately and excluded them from the output assessment.
% When a task produced an output but the graph record was insufficient to verify it independently, we marked the output as unverified. 
% Appendix~\ref{app:interpretation-walkthroughs} details these checks.
% Each graph request has one outcome that can be checked as correct or incorrect against the graph in Gephi. 
\revised{}{We counted each \emph{graph request} once, treating clarifications and retries as part of it.}
An LLM acting as a judge assisted with verification, and the first author checked its comparisons and calculations against the graph records and assigned the final labels (Appendix~\ref{app:results-additional-checks}). }
\section{Results}
\label{sec:results}

\subsection{Quantitative Results}
\label{subsec:results-quantitative}

We first evaluate the grounding mechanisms proposed in our framework, addressing \textbf{RQ1}, and then compare participants' experiences with \toolname{} and the Baseline on usability, technology acceptance, and workload, addressing \textbf{RQ2}.

\subsubsection{Participants Rated the Grounding Relations Positively Across Both Workflows}
\label{subsubsec:framework-ratings}

\begin{figure*}[htbp]
    \centering
    \includegraphics[width=\textwidth]{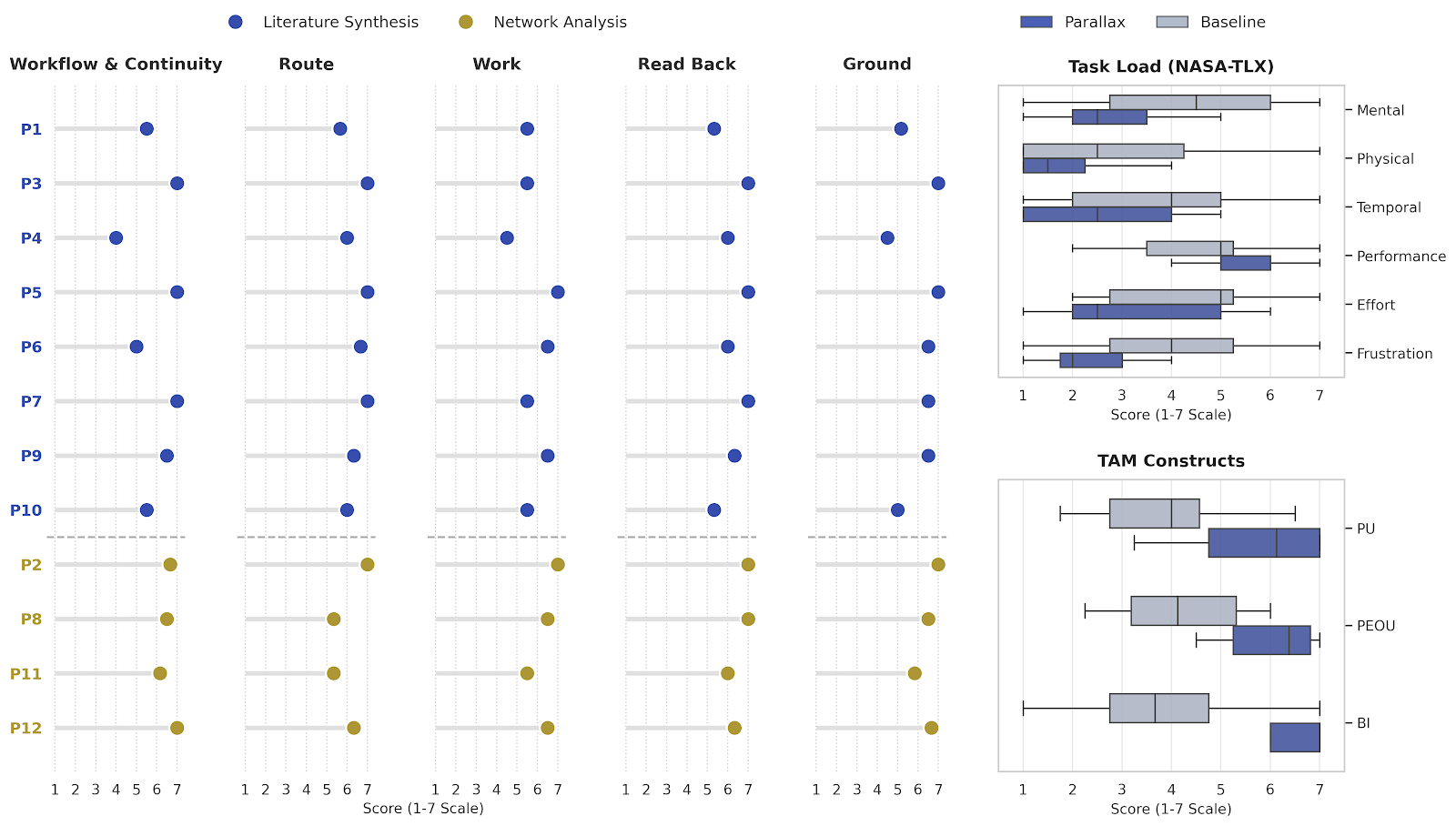}
    \caption{Participant-level ratings of Workflow \& Continuity, Route, Work, Read Back, and Ground (left). The horizontal dashed line separates the two task groups. Box plots compare \toolname{} and the Baseline on NASA-TLX workload ratings (top right) and TAM ratings (bottom right).}
    \label{fig:framework-participant}
\end{figure*}

Participants rated Workflow \& Continuity and the four grounding relations---Route, Work, Read Back, and Ground---positively across both task domains (Fig.~\ref{fig:framework-participant}).

For \caseliteraturesynthesis, Workflow \& Continuity averaged $5.97/7$. Route received the highest relation-level rating ($M=6.46$), followed by Read Back ($M=6.25$), Ground ($M=6.02$), and Work ($M=5.81$). Route was also the relation with the most consistently high ratings, with $22$ of $24$ item responses ($91.7\%$) rated $6$ or $7$, compared with $18$ of $24$ ($75.0\%$) for Read Back, $33$ of $48$ ($68.8\%$) for Ground, and $10$ of $16$ ($62.5\%$) for Work.

The four participants in \casenetworkanalysis showed a similar pattern. Workflow \& Continuity averaged $6.59/7$, while Read Back received the highest relation-level rating ($M=6.58$), followed by Ground ($M=6.50$), Work ($M=6.38$), and Route ($M=6.00$). All $12$ Read Back responses were rated $6$ or $7$, whereas Route showed greater variation, with $8$ of $12$ responses ($66.7\%$) rated $6$ or $7$.

Item-level ratings further clarify where the grounding loop succeeded and where it remained less reliable. In \caseliteraturesynthesis, participants strongly agreed that they understood what information the system used ($M=6.63$), while requesting additional input and guiding participants toward the next activity each averaged $6.50$. In contrast, correcting or refining an incorrect interpretation ($M=5.38$), carrying out Work without unnecessary interruption ($M=5.50$), and recognizing insufficient evidence ($M=5.75$) received lower ratings. 
\casenetworkanalysis showed a related pattern: overall support for Human--Agent collaboration averaged $7.00$, whereas recognizing when more information was needed ($M=5.75$) and requesting additional input appropriately ($M=5.50$) were lower. Overall, the ratings suggest that capturing and representing completed Work through Read Back and Ground was comparatively strong, while determining when to intervene and supporting repair remained less consistent.

% Fig.~\ref{fig:framework-participant} summarizes participants' post-task evaluations under the Baseline and \toolname{} conditions across NASA-TLX, Technology Acceptance Model (TAM), and System Usability Scale (SUS) measures.

% \begin{figure*}[htbp]
%     \centering
%     \includegraphics[width=\textwidth]{figures/fig_posttask_comparison.png}
%     \caption{Post-task comparison between the Baseline and \toolname{} across NASA-TLX, TAM, and SUS measures.}
%     \label{fig:posttask-comparison}
% \end{figure*}

\subsubsection{\toolname{} Improved Perceived Usability and Technology Acceptance}
\label{subsubsec:usability-acceptance}

For \caseliteraturesynthesis, participants rated \toolname{} as more usable than the Baseline ($M = 74.38$ for \toolname{} vs. $M = 59.38$ for the Baseline), with six of eight participants reporting higher SUS scores.
% \toolname{} falls in the good'' range, whereas the Baseline falls between OK'' and ``good''~\cite{bangor2008empirical}. 
% For \caseliteraturesynthesis, mean SUS increased from 59.38 under the Baseline to 74.38 with \toolname{}, with six of eight participants reporting higher scores. 
Perceived usefulness increased from $3.88/7$ to $5.53$ and perceived ease of use from $4.44$ to $5.88$, with seven of eight participants favoring \toolname{} on each construct. Behavioral intention increased from $3.25$ to $5.71$, with all eight participants reporting a higher score under \toolname{}.

Ratings from the four participants in \casenetworkanalysis{} followed the same pattern. Mean SUS increased from $47.50$ to $86.88$, perceived usefulness from $4.25$ to $6.50$, and perceived ease of use from $3.62$ to $6.38$; all four participants favored \toolname{} on these measures. 
\revisedbyyifang{R2.3}{
The selection-comparison task provides context for these ratings. 
Both conditions used the same underlying model, but in the Baseline, participants had to pass the relevant Gephi selections to their own coding agent manually. None of the four completed the comparison within the allotted time. 
In \toolname{}, \textit{Read Back} automatically passed the current selection to the \textit{Agent} (Appendix~\ref{app:network-paired-sus}).
% In the Baseline, participants could use their own coding agent with the same underlying model as \toolname{}, but had to make the relevant Gephi selections available to it themselves. None of the four participants completed the comparison within the allotted time in the Baseline. 
% In \toolname{}, Read Back made the current selection available to the agent for follow-up questions (Appendix~\ref{app:network-paired-sus}). 
% Appendix~\ref{app:network-paired-sus} reports the paired SUS scores and describes the operations required in each condition.
} 
Behavioral intention increased from $4.50$ to $7.00$, with three participants reporting higher scores and one already at the maximum under the Baseline. 
% Across both workflows, the additional grounding and cross-tool coordination mechanisms were therefore generally perceived as more useful and easier to use than the conversational Baseline.

\subsubsection{Grounded Coordination Reduced Several Forms of Workload and Improved Perceived Performance}
\label{subsubsec:workload}

NASA-TLX ratings generally favored \toolname{} (Fig.~\ref{fig:framework-participant}). \revised{}{Lower values indicate less demand, except for Performance, where higher is better.}

For \caseliteraturesynthesis, Mental Demand decreased from $4.00$ to $3.00$, Physical Demand from $2.38$ to $1.88$, Temporal Demand from $3.25$ to $2.88$, Effort from $3.75$ to $3.38$, and Frustration from $3.50$ to $2.62$. Performance increased from $4.63$ to $5.38$. The largest descriptive reductions appeared in Mental Demand and Frustration, although participant-level responses were mixed: Mental Demand decreased for three participants, remained unchanged for three, and increased for two.

The participants in \casenetworkanalysis showed a stronger and more consistent reduction in workload. Mental Demand decreased from $4.75$ to $2.75$, Physical Demand from $4.50$ to $2.00$, Temporal Demand from $4.75$ to $2.25$, Effort from $5.25$ to $2.75$, and Frustration from $5.00$ to $2.25$. Performance increased from $4.00$ to $6.00$. All four participants reported lower Physical Demand, Temporal Demand, Effort, and Frustration under \toolname{}; Mental Demand decreased for two participants and remained unchanged for two. These patterns suggest that moving between conversation and situated Work did not generally increase perceived workload and, particularly for \casenetworkanalysis, reduced several forms of operational demand.

\subsection{Shared Findings Across the Two Instantiations}
\label{subsec:shared-outcomes}

To address \textbf{RQ3}, we examine advantages and limitations that emerged across both scientific-discovery workflows. 
% These open-ended responses also help explain the usability and workload differences observed in the quantitative comparison.

\paragraph[Participants valued reusing context across tools]{
\revisedbyyifang{AC.5}{Participants valued \toolname{}'s automatic reuse of context across tools, which they felt reduced repeated context reconstruction and coordination.}} 
Across both tasks, participants contrasted \toolname{} with workflows in which they repeatedly moved information between research tools and conversational AI through prompting, summarization, file loading, or explanation. 
In the \caseliteraturesynthesis task, P5 described the main benefit as having the AI already situated in their ongoing \textit{Work}: \textit{``When I am working on something, [the AI] already knows what I am working on [...] there is no need to go back and forth''}. 
P10 similarly emphasized how retained \textit{Work} reduced duplication: \textit{``Work that has already been done does not need to be repeated''}.

\revisedbyyifang{AC.5}{In the \casenetworkanalysis task, participants likewise reported fewer manual operations.} 
P8 emphasized that \toolname{} \textit{``definitely improves efficiency [...] I do not need to find files and import them myself''}. P11 similarly valued turning interface operations into Human--Agent interaction\revised{}{, which reduced the burden of} repeatedly manipulating the analysis environment. In both workflows, participants valued grounding not just because the \textit{Agent} had more context, but because they no longer had to repeatedly reconstruct which parts of their situated Work should matter.

\paragraph{Participants wanted grounding to be inspectable, not merely persistent.} Although participants valued continuity, several distinguished between knowing that information had been incorporated and understanding why it influenced the \textit{Agent}. P7 appreciated that \textit{``I can see how it uses my annotations and where they are used''}, but remained uncertain about \textit{``how it determines that [the annotations] support my goal''}. Similarly, P4 wanted the system to \textit{``explain why a particular annotation is being used''}, especially when users had not yet developed confidence in AI-generated research outputs.

Participants also wanted clearer boundaries between information the \textit{Agent} could act on and decisions reserved for the \textit{Human}. P9 wanted to understand \textit{``which parts of the AI's output I can rely on and which parts still need [me] to judge''}. These responses qualify the strong quantitative ratings for Read Back and transparency: participants valued seeing \revised{}{the} evidence from Work but also wanted to inspect \revised{}{how it related to} the \textit{Agent}'s interpretation and \revised{}{response. Read Back thus served as both} a continuity mechanism and \revised{}{a} potential way to inspect how task evidence entered \textit{Common Ground}.

\paragraph{\textit{Common Ground} needed to remain selective and controllable as task goals changed.} Participants supported maintaining \textit{Common Ground} \revised{}{but not letting} all previously observed information influence future interaction indefinitely. P8 \revised{}{called} persistent context \textit{``a good thing and not always a good thing''}: retaining a familiar research domain could \revised{}{aid} continuity, but \textit{``if I need [the AI] to jump outside those areas to answer a question, it may become more troublesome''}. P9 distinguished information that should establish a durable \textit{``overview''} \revised{}{from} ordinary conversational context \revised{}{deserving} less weight.
Participants expected the \textit{Agent} to actively resolve uncertainty about what belonged in \textit{Common Ground}\revised{}{; P11 argued it} should \textit{``understand what information it needs to capture [...] and proactively ask the user to clarify''}. P12 \revised{}{went} beyond alignment, envisioning an AI that could act as \textit{``an advisor''} or a \textit{``close collaborator''} and \textit{``push back''} when \revised{}{that} would better support the user. \revised{}{These findings suggest effective grounding requires, beyond persistence, relevance, revision, clarification, and \textit{Human} control.}

\revisedbyyifang{AC.7}{
\paragraph{A shared informational basis may support mutual understanding.}
% \textit{A shared informational basis showed early signs of supporting mutual understanding.}
A shared informational basis is where \textit{Common Ground} begins, and it is a precondition for mutual understanding (Sec.~\ref{subsec:framework-entity}).
% Participants' feedback suggests that meeting this precondition can potentially benefit mutual understanding between the \textit{Human} and the \textit{Agent}.
In \caseliteraturesynthesis{}, P3 valued \revised{}{the \textit{Agent}'s selection among} annotated papers: \textit{``Even if I had annotated [the papers], it would only pick out the most relevant ones for the review. I thought that was quite good.''}
P6 identified their ideas in the draft: \textit{``I can see the AI adopt the ideas I wrote in the annotations more, and it does provide a good framework [for the related-work draft] by itself.''}
In \casenetworkanalysis{}, P12 valued \revised{}{following up on Gephi results}: \textit{``It can also record the current results in [Gephi] in real time, [so I can] ask follow-up questions [about those results].''}
% In \caseliteraturesynthesis{}, P3 appreciated that annotating a paper did not automatically mean including it in the review: \textit{``even if I had annotated [the papers], it would only pick out the most relevant ones for the review. I thought that was quite good.''} 
% P6 identified their own ideas in the draft: \textit{``I can see the AI adopt the ideas I wrote in the annotations more, and it does provide a good framework [for the related-work draft] by itself.''}
% In \casenetworkanalysis{}, P12 described how a result in Gephi could become the subject of the next exchange: \textit{``It can also record the current results in [Gephi] in real time, [so I can] ask follow-up questions [about those results].''}
In general, the \textit{Agent}'s subsequent responses built on participants' own work in ways that matched their intent. 
This suggests that some mutual understanding had begun to form.
However, this evidence comes from participants' perceptions and feedback rather than systematic measurements. 
We discuss this limitation in Sec.~\ref{subsec:limitation}.
% For P3 and P6, the \textit{Agent}'s writing choices matched what they wanted. For P12, a result in Gephi became something they could refer back to in the conversation.
% These accounts suggest that once the \textit{Human} and the \textit{Agent} work from the same information, the \textit{Agent}'s responses can come closer to what the \textit{Human} means.
% They are participants' perceptions, however, and do not establish that the \textit{Agent} understood why a participant highlighted a passage or selected part of a graph (Sec.~\ref{subsec:limitations}).
}

% In Literature Synthesis, P3 appreciated that annotating a paper did not automatically mean including it in the review: \textit{``Even if I had annotated [the papers], it would only pick out the most relevant ones for the review. I thought that was quite good''} (P3, translated from Chinese). P6 recognized their own ideas in the draft: \textit{``I can see the AI adopt the ideas I wrote in the annotations more, and it does provide a good framework [for the related-work draft] by itself''} (P6). In Network Analysis, P12 described how a result in Gephi could become the subject of the next exchange: \textit{``It can also record the current results in [Gephi] in real time, [so I can] ask follow-up questions [about those results]''} (P12). P3 and P6 identified writing choices that matched what they wanted, while P12 described being able to refer back to a graph result. 

\subsection{Instantiation-Specific Findings}
\label{subsec:case-specific-findings}

We next report findings specific to each task. 
For \caseliteraturesynthesis, we examine a task-specific output-quality measure that complements the broader workflow comparison in \textbf{RQ2}. 
We do not report this measure for \casenetworkanalysis because its outputs are objectively verifiable rather than graded in quality. 
% manual inspection by the authors confirmed all results were correct.
\revised{}{We then characterize task-specific advantages and limitations (\textbf{RQ3}).}

\subsubsection{\caseliteraturesynthesis}
% Annotation-Grounded Evidence Improved Alignment but Added Curation Costs
\label{subsubsec:literature-findings}

\begin{figure}[htbp]
    \centering
    \includegraphics[width=\linewidth]{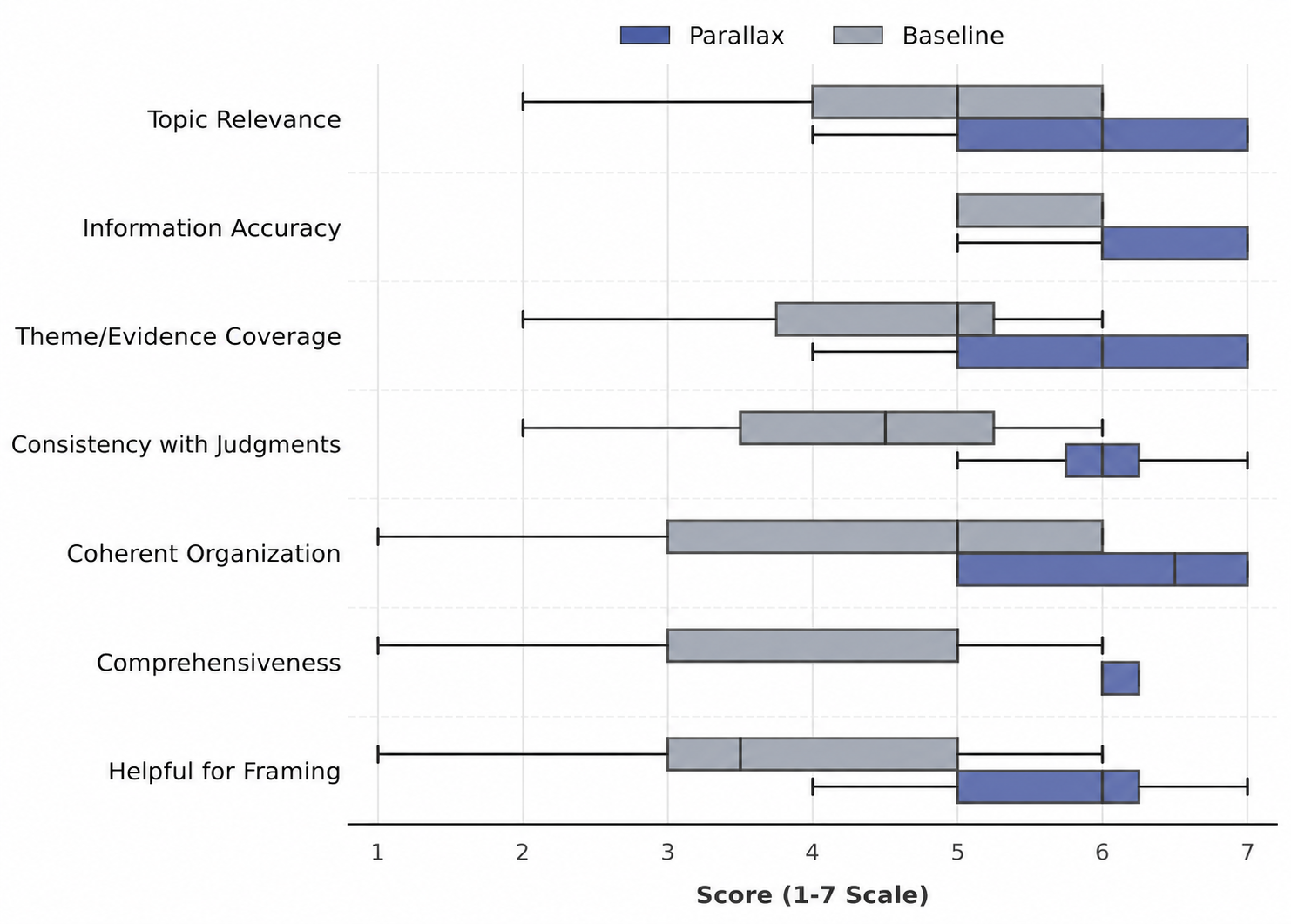}
    \caption{Perceived quality of related-work outputs under the Baseline and \toolname{} conditions.}
    \label{fig:output-quality}
\end{figure}

Participants' \revised{}{ratings} of the related-work \revised{}{output} favored \toolname{} across all seven output-quality dimensions (Fig.~\ref{fig:output-quality}). The overall mean increased from $4.39/7$ under the Baseline to $6.00/7$ with \toolname{}, and all eight \revised{}{rated \toolname{} higher overall}. The largest descriptive increases appeared in Comprehensiveness ($4.12$ to $6.12$) and Helpfulness for Framing ($3.75$ to $5.75$), followed by Consistency with Judgments ($4.25$ to $6.00$) and Coherent Organization ($4.38$ to $6.12$). 
\revisedbyyifang{AC.2, R2.3, R3.4}{
% The Consistency with Judgments item asked whether the generated paragraph reflected the participant's own decisions and intents, including their annotations, how they organized the papers, and which papers they chose to include or exclude. 
% The Coherent Organization item asked whether the generated paragraph itself was clearly and coherently organized.
% All eight participants rated \toolname{} above the midpoint of the seven-point scale on both \emph{Consistency with Judgments} and \emph{Coherent Organization}.
For perceived alignment \revised{}{with their intent}, all eight rated \toolname{} at least \revised{}{$5/7$} on \emph{Consistency with Judgments}. 
% In addition, In the four \caseliteraturesynthesis sessions available for retrospective analysis, P4 and P5 rated the completed review 6 out of 7 on \emph{Consistency with Judgments}, and P3 and P7 rated it 7 out of 7.
P3 \revised{}{described} how their annotations shaped the synthesis: \textit{``the system works out which papers are relevant and filters them. It analyzes and organizes the papers based on the user's annotations and the topic.''}
P4 emphasized the work of connecting the material: \textit{``the AI helps me draw out some important relationships, so it has already done one step of the work for me.''}
Appendix~\ref{app:interpretation-walkthroughs} traces how \revised{}{one} participant's annotations and citation decisions shaped the generated text.
For perceived \revised{}{output quality}, all eight also rated \toolname{} at least 5 on \emph{Coherent Organization}. 
Seven rated its synthesis more comprehensive than the \revised{}{Baseline's}, and the eighth rated both equally (Appendix Table~\ref{tab:literature-paired-output-ratings}). 
% For the latter two dimensions, the individual ratings (Appendix Table~\ref{tab:literature-paired-output-ratings}) show that every participant rated \toolname{} at 5 or higher, whereas Baseline ratings ranged from 2 to 6 for \emph{Consistency with Judgments} and from 1 to 6 for \emph{Coherent Organization}. 
% This indicates that \toolname{} produced syntheses that all eight participants perceived as largely aligned with their own judgments and coherently organized.
% The largest gains came from participants who had rated the Baseline output low (e.g., P7 moved from 2 to 7 and from 1 to 7), and ratings were higher with \toolname{} for five and six of the eight participants, respectively.
}

\revisedbyyifang{AC.3, AC.8}{Being able to see how and where their annotations were used in the generated review contributed to P7's trust in \toolname{}: \textit{``I have a great deal of trust in this system.''}
% \revised{AC.3, R1.3}{Participants valued seeing their annotations used in the resulting synthesis.} 
P3 valued how the system used the current topic and the user's annotations to analyze and organize papers, contrasting this with repeatedly correcting a conversational AI that strayed from their intended direction.
% \revdeleted{AC.5}{, rather than requiring repeated correction when a conversational AI drifted away from the intended direction}. 
% The visible connection between annotations and subsequent \textit{Agent} behavior, documented in the generated output, contributed \revdeleted{AC.3}{directly} to trust of AI generated results: ``I can see how it uses my annotations and where they are used'' (P7).
% \revdeleted{AC.3}{The visible connection between annotations and subsequent \textit{Agent} behavior, documented in the generated output, contributed directly to trust of AI generated results:}
% \revised{AC.3, R1.3}{P7 described being able to trace annotations into the resulting text:} \textit{``I can see how it uses my annotations and where they are used''} (P7).
% 
}

% \revised{AC.3, R1.3, R3.1, R3.2}{
% These findings concern the complete workflow. In the Baseline, participants communicated their external work manually, and the state-sharing comparison (Appendix~\ref{app:state-sharing-comparison}) varied how the shared records were organized, not the \textit{Read Back} layers. We therefore frame the role of the three layers as a design proposition: linking an observed action to its interaction episode and labeling the interpretation derived from it may help readers distinguish their own decisions from the agent's inferences. For example, a reader can decide to cite a paper without deciding that it belongs in a modeling subsection; the latter is a proposal the agent can expose for inspection. Whether this representation improves alignment, increases trust, or reduces correction effort beyond sharing the same annotations and citation decisions remains untested.
% }

\revisedbyyifang{AC.5, AC.10, R2.4}{However, P10, who does not typically engage in close reading or annotation, also described the additional effort of deciding what to mark for the \textit{Agent}:} \textit{``I need to mark everything that is needed, which takes more time''}. 
\revisedbyyifang{AC.5, R2.4}{Nevertheless, the effort paid off at a later stage. 
When checking the generated text against the marked passages, P10 felt that ``\textit{it [does] save time checking the outputs, since I would easily tell if the [LLM] outputs have hallucinated or not.}''} 
P5 and P6 also called for greater workflow flexibility, particularly the ability to revisit, revise, and adapt the results of the synthesis process.

% However, producing richer grounding evidence also introduced curation costs. 
% P10 found that more careful highlighting could improve later recall, but also meant that \textit{``I need to mark everything that is needed, which takes more time''} (P10). 
% Others described friction in the interface used to conduct that situated Work. 
% P4 noted that \textit{``the CLI is too difficult to use [...] reading papers is already tiring''} and suggested that \textit{``if there were more visualizations, the work would be more user-friendly''} (P4). 
% These accounts help explain why Work received a lower relation-level rating than Route or Read Back: participants valued the evidence produced through situated reading, but the process of producing that evidence could itself introduce additional effort.

% Participants also resisted treating \caseliteraturesynthesis as a fixed pipeline. P5 described the main limitation as that \textit{``the current version has a fixed workflow [and] does not allow the user to design it themselves''} (P5). P6 similarly wanted stronger support for returning to and revising the synthesis after additional reading: \textit{``I still need a major revision, but [the workflow does not include] how I can revise the writing''} (P6). These responses suggest that annotation-based grounding should preserve the products of reading while allowing the workflow itself to remain iterative and revisable.

\subsubsection{\casenetworkanalysis}
% Natural-Language Coordination Reduced Operational Burden but Needed to Preserve Analytical Flexibility
\label{subsubsec:network-findings}

Participants described conventional workflows that combined Gephi with Python, NetworkX, R, or custom visualization tools. 
The grounding challenge here was less about selecting evidence from many documents and more about reducing the operational complexity of manipulating network data while preserving an evolving analytical state.

\revisedbyyifang{AC.5}{
% 1. perceived effeciency
All four researchers identified accessibility as a key advantage of \toolname{} because it eliminated manual steps needed to restore \revised{}{data-exploration} contexts. 
% example: 
% \revised{AC.5, R2.2}{
In one session, \revised{}{P11 brushed a cluster in Gephi}, and \toolname{} automatically identified the brushed nodes and passed them to the \textit{Agent}, which could then generate a bar chart of \revised{}{additional selection statistics (e.g., node counts per semantic group)}.  
These observations align with the lower workload observed for \casenetworkanalysis under \toolname{}.
% In one \toolname{} session, P11 brushed a cluster in Gephi and asked the \textit{Agent} to describe it. The brush identified the nodes P11 wanted to analyze, so P11 did not have to list their identifiers or describe the region in words. The \textit{Agent} returned a profile of the selected cluster. For this type of request, \toolname{} can also generate a bar chart showing the number and proportion of selected nodes in each semantic group, making it possible to see which groups are most common within the selection. 
% In the Baseline, none of the four participants completed the two-region comparison within the allotted time, as they had to communicate each selection to the agent themselves. 
% This resembles their usual practice of moving data between tools by hand: \textit{``I will use Python to prepare the Gephi file, and then [load] the Gephi file into Gephi, I will then change the layouts, coloring, etc.''} (P8).
% These comments align with the lower workload observed for \casenetworkanalysis under \toolname{}.
% }
% 2. accuracy
The benefit extends beyond efficiency to precision. 
A GUI selection over the network visualization can cover many data points at once, and \toolname{} passes it to the \textit{Agent} as the exact set of selected nodes and edges, together with the surrounding graph state. 
Reproducing such a selection by hand is difficult: the researcher would need to list each visual element or describe the region in words, and a verbal description may not recover the same set or its data context accurately. 
% This precision matters because network analysis often moves between visual and programmatic tools. 
% P11 described choosing between them depending on whether they needed to see the graph first: \textit{``I will load the datas to Gephi, [but] if I don't want to visualize it first, I will use R to analyze [it], for example, to see some feature[s] [of the network]''} (P11). In a workflow like this, taking a pattern spotted in Gephi into further analysis means specifying the subset of interest again by hand. \toolname{} removes that step because GUI actions become context for natural-language requests. 
P12 explained: \textit{``I can use natural language to operate [the system] [...] it can also capture some actions which [are] hard to manually describe to other LLM conversational tools''}.
}

Participants rated \revised{}{\textit{Read Back} and \textit{Ground}} particularly highly, suggesting that preserving and returning the state, especially data-relevant information produced by an analytical operation, was valuable for subsequent analysis. 
\textit{Route} received lower and more variable ratings, as deciding what to do next---whether to adjust a layout, inspect a subgraph, change a visual encoding, or move into another analytical environment---\revised{R1.5}{requires} more open-ended \textit{Human} judgment than representing completed \textit{Work}.
Participants also identified flexibility as the main remaining concern: some may prefer other analytical tools or visualizations beyond networks, which fall outside the scope of this instantiation.

% At the same time, participants did not want reduced interaction complexity to constrain analytical freedom or eliminate opportunities for learning. 
% P11 noted that the system \textit{``is not something you can immediately pick up [...] for some users, it may not be especially friendly''} (P11). P12 raised a complementary trade-off: AI assistance may remove \textit{``some of the learning process''} that comes from working directly with the underlying software, although whether this matters depends on the user's goal (P12). Their existing practices reinforce this tension: participants combined Gephi with other analytical environments, while P2 increasingly used AI to construct D3-based visualization tools rather than relying solely on Gephi.

\revisedbyyifang{AC.2, R2.3, R3.4}{\textit{Correctness of network outputs.} 
We validated each \emph{graph request} \revised{}{(Sec.~\ref{subsec:evaluation-analysis};} Appendix~\ref{app:results-additional-checks}). 
Across the four \casenetworkanalysis{} sessions, 20 of 22 \emph{graph \revised{}{requests}} produced a graph edit or an analytical answer. 
The remaining two were invalid requests: one asked to color nodes by an attribute \revised{}{absent from} the dataset, and the other followed a brush action that failed to select a visual cluster.
\revised{}{We checked the outputs against the participants' requests and found that 16 of 20 (80\%) were correct.} 
Of the four mismatches, two answers described a node other than the \revised{}{selected one}, because \textit{Read Back} had captured the clicked node \revised{}{and} its highlighted neighbors as the selection. 
\revised{}{In the third case, the system reversed the intended direction of a visualization style transfer between two networks.}
In the fourth case, the \textit{Agent}'s textual response \revised{}{described} a metric computed for the participant's selected region as a \revised{}{whole-graph metric}.
% Appendix~\ref{app:results-additional-checks} provides the detailed analysis procedure, participant-level counts, and the evidence available for verification.
}
\section{Discussion}

Our exploratory evaluation shows that \toolname{} can help establish \textit{Common Ground} between \textit{Humans} and \textit{Agents} across conversational interfaces and specialized applications. 
We conclude with limitations and broader implications for supporting \textit{Common Ground} in future Human--AI collaboration.
\subsection[Read-Back for Distributed Human--AI Activity]{\revisedbyyifang{AC.1, AC.4, R1.2, R2.4}{Read-Back for Distributed Human--AI Activity}}

We instantiated \toolname{} in \revisedbyyifang{}{\revised{}{two example scientific-discovery workflows. 
We first discuss what our evaluation suggests.}} 
% \revdeleted{AC.4, R1.1}{, but grounding asymmetry arises wherever a person acts outside the conversation in ways that change the shared task.} 
% R1.3: "The literature workflow depends on explicit judgments, while the Gephi workflow often uses directly available selections and configurations."
\revisedbyyifang{}{
% 1. shared implication for two workflows
\revisedbyyifang{AC.1}{Across both workflows, our findings suggest that read-back should carry evidence from specialized applications into the conversation, \revised{}{so researchers do not need to manually reconstruct their work's context}.
Labeling this evidence as \emph{descriptive}, \emph{explicit}, or \emph{inferred} makes the system's interpretation more transparent and directs researchers' attention to where it is needed (Appendix~\ref{app:interpretation-walkthroughs}). 
% In the episodes traced in Appendix~\ref{app:episode-traces}, both the uncertainty and the error lay in what the \textit{Agent} \emph{inferred}.
Researchers should be able to inspect, revise, and select evidence. Agents should ask for clarification when they are unsure how to interpret it. 
Future systems could provide a design space in which researchers respond to different kinds of interpretation in different ways.
}
\revised{}{The workflows differ, however,} in what to capture and where the researcher's burden falls, so each \revised{}{needs} workflow-specific support.
In \caseliteraturesynthesis, the evidence is the researcher's explicit judgment \revised{}{in} highlights and annotations, and the burden is in producing it (Sec.~\ref{subsubsec:literature-findings})\revised{}{, suggesting the system should accept lightweight marks, request further annotation only where it would change the synthesis, and keep passage--claim links visible and open to correction.}
% % a1. what to capture, & how to represent this activity
% In \caseliteraturesynthesis, the evidence is the researcher's explicit judgment, expressed through highlights and annotations, and the burden is in producing it.
% Participants valued seeing how their annotations shaped the synthesis, and some wanted to know why the agent had used a particular passage to support a claim. 
% % b1. where the researcher's burden lies
% The burden lies in how human produced these evidence, so the system should accept lightweight marks, request further annotation only where it would change the synthesis, and keep the link between a passage and the claim it supports open to correction. 
% % c1. implication
% Thus, implementing this grounding loop in this workflow requires making the link between a passage and the claim it supports visible and open to correction, without asking researchers to annotate more than they normally would. 
% 
In \casenetworkanalysis, the evidence is the graph state, such as visual selections and configurations. 
Capturing \revised{}{it} requires no additional \revised{}{researcher action}, so the system should carry the selection into the conversation and leave the researcher free to decide what to examine next (Sec.~\ref{subsubsec:network-findings}).
% \revised{}{the remaining burden, \textit{Route} (deciding what to do next), to the researcher} (Sec.~\ref{subsubsec:network-findings}).
% % a2. what to capture, & how to represent this activity
% In \casenetworkanalysis, the evidence is from the activity is the graph state the researcher had reached in Gephi such as visual selections and configurations. 
% % b2. where the researcher's burden lies
% Capturing it takes no extra effort from the researcher, so the remaining burden lies in directing the next step. 
% % c2. implication
% The system should carry the selection into the conversation while leaving the researcher free to decide what to examine next. 
}
% These actions not only changed the state of the artifact but also shaped the common ground the human and the agent would need for their next exchange. 
% In both workflows, it advanced because researchers exercised their own judgment in the \textit{Specialized Applications}, deciding which passage to highlight or which nodes to select and how to configure the view. 
% These acts may differ in form, since a highlight marks a reading of the text while a selection or configuration is expressed directly in the application's state, but each is a decision about what matters next. 
% What changes is therefore not just the state of an artifact, but what the human and the agent can reasonably take for granted in their next exchange. 
% Sharing the passage or selection gives the human and the agent a common reference. 
% Grounding its role meant establishing how that reference would be used in the next step and gives human and agent a basis for acting together.
% Grounding its role gives them a basis for acting together.

\revisedbyyifang{AC.4, R1.2}{
More generally, our \textit{Grounding Loop} framework offers a way to reason about grounding asymmetry in other scientific workflows and in settings beyond science. 
% Beyond these two discovery tasks, our conceptual framework suggests that the grounding asymmetry can arise wherever a person acts outside the conversation in ways that change the shared task.
} 
% \revised{AC.4, R1.1}{Beyond scientific discovery, our conceptual framework suggests that the same grounding asymmetry can arise whenever a decision made in one setting changes the premises of collaboration in another.} 
A traveler might ask an agent to plan a trip and then rebook a flight in an airline app. When the traveler returns to the conversation, the agent may still be using the original dates. People working with web agents make similar changes outside the conversation. Substituting an ingredient while cooking can change the task state just as a click can; wearable and embodied assistants already perceive such physical activity~\cite{huh2025vid2coach, li2025satori, ghose2026bali}, though they still struggle to act on it. In each case, \textit{Work} happens elsewhere, \textit{Read Back} draws on a different evidence channel, and \textit{Ground} determines which evidence matters.

The environment may itself be AI-generated. Generative interfaces~\cite{cao2025generative, chen2026generative} and vibe-coded applications~\cite{kobiella2026throw, tholander2026vibe} are synthesized in conversation yet tested outside it. 
Reporting a bug then means explaining the affected component, the prior application state, the action sequence, the expected behavior, and the observed result. Today this is done through code snippets, screenshots, and mostly prose, so the quality of a report depends on how well the person writes.
% Reporting a bug then means explaining the affected component, prior application state, action sequence, expected behavior, and observed result---today through code snippets, screenshots, and above all prose; writing skill predicts vibe-coding proficiency.
Interaction-augmented prompting shows that interaction traces convey intent beyond language~\cite{shen2025interactionaugmented}; read-back treats situated activity the same way. 
A grounding loop between \revisedbyyifang{AC.4, R1.2}{an} \textit{Agent} and \revaddbyyifang{its generated interface could connect} the tester's actions and \revaddbyyifang{the resulting} interface state \revaddbyyifang{to the code under discussion. 
The tester could then explain what should have happened without first reconstructing what did happen. 
This points to a broader design implication: crossing an interface boundary should not require collaborators to explain the task again from scratch.} 
\textit{Read Back} \revaddbyyifang{can carry forward what happened across that boundary. The \textit{Human} and the \textit{Agent} still need to determine together what it means.}

\subsection{From Context Accumulation to Active Grounding Management}
% \wyf{Also to justify difference with context management}

As the \fourstepframework{} spans longer workflows, accumulating \textit{Read Back} information becomes increasingly problematic.
LLM memory systems address this with selective retrieval and hierarchical management~\cite{packer2023memgpt, tan2025reflectivememory}, but grounding is not exactly context management. 
First, the evidence \textit{Read Back} needs does not exist until \textit{Read Back} produces it. 
Context management selects among text that already exists, whereas the rejection of a paper or the acceptance of a layout exists only as situated action; no memory system can retrieve what was never textualized. 

Second, context management asks what information the model should hold, whereas grounding asks what the \textit{Human} and \textit{Agent} can mutually rely on as established~\cite{clark1991grounding}. 
This requires attention to both information and its status in the collaboration.
Our work primarily addresses the \textit{Agent}'s access to grounding evidence from specialized applications. 
A complementary direction we have not explored is the \textit{Human}'s understanding of \textit{Agent} activity. 
During extended workflows, people may lose track of the \textit{Agent}'s actions, assumptions, and outputs, even when the conversation history records them. 
Supporting \textit{Common Ground} therefore also requires helping people understand what the \textit{Agent} has done, which results remain tentative, and where their judgment is needed.

Future systems could combine memory techniques with \emph{active grounding management} by maintaining a shared account of task state that both entities can inspect and correct. 
Such systems could organize raw traces, interaction episodes, semantic observations, and task-level state while preserving links to their provenance~\cite{ragan2016provenance}. 

\subsection{Toward Dual-Native Grounding for Future Human--AI Collaboration}

The \fourstepframework{} also raises a broader question: should human--agent grounding simply reproduce human--human grounding? 
\textit{Human} collaborators build \textit{Common Ground} from a shared environment and assumptions about what partners know and perceive~\cite{clark1991grounding, klein2004teamplayer, johnson2014coactive}, and our framework borrows this vocabulary. 
An \textit{Agent}, however, is not a \textit{Human} collaborator: it sees the same logs and artifact states as the \textit{Human}, but the two differ in how they perceive and remember this information and how they reason about it. 
Literature on language models suggests the two parties need not ground through the same representation: models respond to prompts no person would write or read~\cite{shin2020autoprompt, lester2021power}; when agents communicate with one another, natural language gives way to machine-oriented formats~\cite{chen2024beyond}; and interfaces and protocols are increasingly designed for agents, not humans~\cite{lu2025build}.

Future systems may therefore benefit from \emph{dual-native grounding}, in which the same read-back evidence is grounded twice: as a human-legible account that supports communication and repair, and as a machine-native representation of state, uncertainty, and memory that the \textit{Agent} uses directly. 
The two do not need to be symmetric, but they cannot be fully separate. 
Whatever both entities must jointly examine and revise---what was observed, how it was interpreted, and what status it was granted---must remain readable to both, because a representation the \textit{Human} cannot read is one the \textit{Human} cannot repair. 
\revised{}{As grounded state persists across sessions and environments, both entities will also need explicit mechanisms for inspection, correction, consent, and forgetting, since observable information is not automatically appropriate grounding context.}

\subsection{Limitations and Future Work}
\label{subsec:limitation}

\textit{Observable activity does not fully reveal} \textit{Human} \textit{intent.}
\textit{Read Back} can recover interactions and changes to artifacts but cannot always infer why they occurred. Opening a paper may indicate interest or uncertainty, while changing a visualization may reflect exploration rather than commitment. \toolname{} distinguishes explicit grounding signals from observational evidence and preserves provenance, but other task-relevant state---such as a newly formed hypothesis or reason for a specific interaction---may remain internal to the user. 
\textit{Read Back} therefore complements rather than eliminates clarification and grounding repair.
\revisedbyyifang{AC.7}{
For the same reason, our claims concern the informational basis of \textit{Common Ground} between the \textit{Human} and the \textit{Agent} (Sec.~\ref{subsec:framework-entity}).
Access to the same task-relevant information gives both sides a common reference point. 
% In Literature Synthesis, P3 appreciated that annotating a paper did not automatically mean including it in the review: \textit{``Even if I had annotated [the papers], it would only pick out the most relevant ones for the review. I thought that was quite good''} (P3, translated from Chinese). P6 recognized their own ideas in the draft: \textit{``I can see the AI adopt the ideas I wrote in the annotations more, and it does provide a good framework [for the related-work draft] by itself''} (P6). In Network Analysis, P12 described how a result in Gephi could become the subject of the next exchange: \textit{``It can also record the current results in [Gephi] in real time, [so I can] ask follow-up questions [about those results]''} (P12). P3 and P6 identified writing choices that matched what they wanted, while P12 described being able to refer back to a graph result. 
Our user study suggests that shared information can potentially support mutual understanding (Sec.~\ref{subsec:shared-outcomes}).
However, whether the \textit{Agent} fully understood the reasoning behind participants' actions remains an open question.
For example, correctly identifying and reusing a highlighted passage does not necessarily mean that the \textit{Agent} understood why the participant highlighted it or how they intended to use it.
Future work could examine this directly by proactively asking participants to confirm or correct the \textit{Agent}'s stated interpretation during a task and checking whether subsequent outputs reflect those corrections.
% Our user study illustrated how shared information can potentially support mutual understanding (Sec.~\ref{subsec:shared-outcomes}), but they do not systematically establish that the agent understood why a participant highlighted a passage or selected part of a graph. 
% Future work could measure this more directly, for example by asking participants to confirm or correct the \textit{Agent}'s stated interpretation at set points in a task and recording whether later outputs follow those corrections.
% Future work could ask participants to confirm or correct the agent's interpretation before it acts, then examine whether its next action reflects that feedback.
}
% \revisedbyyifang{AC.7}{For the same reason, our claims about \textit{Common Ground} concern its informational basis (Sec.~\ref{subsec:framework-entity}) and not mutual understanding between the \textit{Human} and the \textit{Agent}. 
% Accordingly, our evaluation did not directly measure mutual understanding, in particular whether the \textit{Agent}'s interpretation of the captured information matched what participants meant. 
% Participants' ratings of the outputs in the user study are only indirect evidence of this match. 
% % Our evaluation differs between the two workflows. In \caseliteraturesynthesis{}, it is end-to-end and subjective: participants judged whether the final output matched their expectations. In \casenetworkanalysis{}, the outcomes can be checked objectively, so we also checked the outcome of each graph request for correctness.
% % Our evaluation covers what information reached the conversation and how participants judged the resulting outputs end-to-end. 
% Future work could measure this more directly, for example by asking participants to confirm or correct the \textit{Agent}'s stated interpretation at set points in a task and recording whether later outputs follow those corrections.
% }

\textit{Capture introduces trade-offs in control and privacy.}
Observing implicit information (Fig.~\ref{fig:entity-relation}) may reduce re-explanation, but also increases the amount of irrelevant or sensitive information a system could capture. 
Task-conditioned selection, provenance, and user review constrain what \toolname{} uses as grounding context, but open questions remain about when observation is appropriate, how long captured state should persist, and what information should be excluded. 
These issues become more consequential as grounding spans additional applications and longer periods of work.

\textit{Scope of supported workflows and applications.}
\revised{}{\toolname{}'s two current scenarios,} \caseliteraturesynthesis and \casenetworkanalysis{}\revised{}{, exercise} different grounding mechanisms \revised{}{but} do not represent the diversity of scientific work.
% spans heterogeneous tools and environments, from computational experimentation and visualization to simulation and physical experimentation~\cite{wang2023scientificdiscovery}.
Our prototype relies primarily on digitally observable application state, leaving simulation, physical experimentation, multi-user collaboration, and other less observable environments outside its current scope~\cite{wang2023scientificdiscovery}. 
In a wet-lab workflow, for example, a protocol adjustment or an unexpected physical observation may shape subsequent reasoning even when not recorded in a conventional digital interface. 
\revised{}{Extending grounding beyond digital interactions and artifact states is important future work.}
% We therefore treat broader applicability as a direction for investigation rather than an empirical claim about the present system.
\revisedbyyifang{AC.5, R2.4}{
Even within a supported workflow, what \textit{Read Back} \revised{}{captures} depends on each user's practices. 
For example, in the \caseliteraturesynthesis{} task, some researchers highlight passages and add notes as they read, which fits \toolname{} well.
Others highlight without commenting or do not annotate at all. For these users, \toolname{} adds work during reading.
Future work could therefore personalize how our conceptual framework is instantiated, so that the same workflow is supported differently for users with different practices.
% Even within a supported workflow, what the agent can carry forward depends on users' existing practices. In \caseliteraturesynthesis{}, a researcher might highlight a finding as evidence for a claim or as an example of the research gap. 
% A reading note can make that distinction explicit; a highlight alone identifies the passage but not necessarily how the researcher intends to use it. 
% For researchers who typically highlight without commenting, explaining that choice adds work during reading. 
% For those who do not usually annotate at all, even marking the passage is an additional step. 
% When annotations convey little about why the selected passages matter, the agent has less evidence of the researcher's reasoning, and the resulting synthesis may offer little advantage over the Baseline, where the researcher can let the agent to freely elaborate.
}

\revisedbyyifang{AC.4, AC.13, R2.4, R3.4, R3.7}{
{\textit{Scope of the evaluation.} Our evaluation is exploratory\revised{}{, using} two example discovery workflows to probe the framework.
% 1. number of users recruited
First, the \revised{}{sample} is small\revised{}{:} eight participants in \caseliteraturesynthesis and four in \casenetworkanalysis.
The \casenetworkanalysis group is smaller because \revised{}{network scientists} with the required Gephi experience \revised{}{were difficult to recruit}.
\revised{}{The four network-analysis sessions illustrate} how researchers used graph selections and configurations to guide follow-up questions, but they do not show how common these practices are among network scientists.
% future work
\revised{}{We plan} to recruit more participants for both workflows and use inferential statistical tests to examine common preferences and interaction behaviors. 
% 2. Expand example scenarios to other scenarios
Second, we plan to \revised{}{evaluate} other discovery workflows\revised{}{, comparing} which actions researchers expect the \textit{Agent} to carry forward and which require further explanation.
% 3. add more baselines to exaimine each step of our framework 
\revisedbyyifang{AC.3, R1.4, R3.2, R3.3}{
Third, the user study compares the complete grounding workflow (\toolname{}) with manual communication (the Baseline). 
It therefore cannot separate the benefit of transferring user interactions and artifact states automatically from the benefit of further interpretation (\ie, episode construction and semantic observations) and selective grounding of this information. 
We thus treat the role of the three \textit{Read Back} layers as a design proposition. 
As an initial step, we built a new baseline \revised{}{giving} the \textit{Agent} only the raw interactions and artifact states \revised{}{and compared it} with \toolname{} on one illustrative example per workflow (Appendix~\ref{app:state-sharing-comparison}).
In both \revised{}{workflows}, the \textit{Agent} \revised{}{was correct} more often with \toolname{} than with this baseline.
\revised{}{We plan to run a user study with more ablation baselines, each} removing the semantic observations, the episodes, or both, to \revised{}{isolate each component's contribution}.
% Because participants in this Baseline transferred situated \textit{Work} to the \textit{Agent} themselves, we also compared \toolname{} with an automatic state-sharing condition, in which the \textit{Agent} directly received the same application records, using constructed sessions for each workflow (Appendix~\ref{app:state-sharing-comparison}).
% We also plan to include the automatic state-sharing condition (Appendix~\ref{app:state-sharing-comparison}) as an additional baseline in these studies, so that it can be compared with the Baseline and \toolname{} more systematically on participants' own sessions.}
% to see whether and how they use graph selections and configurations to frame follow-up questions. 
}
% 2. Literature Synthesis
Lastly, \caseliteraturesynthesis{} participants worked on self-selected topics.
We asked for paper collections of comparable size, but did not match topics for difficulty or measure participants' prior familiarity with them, so differences between conditions may partly reflect differences between topics.
Future studies could \revised{}{match topic difficulty} or collect familiarity ratings before each task.
}
% 1. current workflows are limited (only two) + users in the evluation are also limited (8 + 4 (In particular, the four-participant network-analysis group lets us characterize grounding demands observed in those sessions, but not estimate how common they are among network scientists.), 加一句理由解释4：因为network scinetists很难recruit)
% 2. in the future, improve evaluation (1) 扩大scale -- to expand more application scenarios, and recruit more users in different scenarios to systematically observe users' interaction behaviours. 
% 3. in the future, improve evaluation (2) introduce statistical testing and analysis
}

\textit{Future development of the general technical pipeline.}
\toolname{} provides a general design pipeline, but extending it to a broader range of applications and conversational interfaces requires further development.
Just as the Model Context Protocol (MCP) standardizes access to external tools,\footnote{\url{https://modelcontextprotocol.io/specification/2026-07-28}} future implementations could establish a common read-back structure while accommodating application-specific semantics through \textit{adapters}.
These \textit{adapters} could be maintained and shared by communities, as in Zotero's translator ecosystem,\footnote{\url{https://www.zotero.org/support/dev/translators}} and packaged as reusable skills, with programming by demonstration and LLM-assisted authoring reducing the effort of defining application-specific semantic mappings.

\section{Conclusion}
We introduced \textit{cross-application grounding} as a framework for maintaining human--AI task continuity when consequential work moves between conversation and external applications, and presented \toolname{} as one instantiation. Informed by our formative study, \toolname{} helps determine when work should move beyond chat, transforms task-relevant application activity into provenance-linked semantic read-back, and selectively grounds subsequent interaction in the evidence, judgments, and artifact state relevant to the current task. We instantiated these principles through workflow-specific systems for literature review and network analysis, illustrating complementary forms of judgment-conditioned evidence grounding and history-conditioned observational and actionable grounding. Rather than replacing mature work surfaces or accumulating ever more conversational context, our work points toward human--AI systems that remain situated in evolving task state as collaboration crosses application boundaries.

%%
%% The acknowledgments section is defined using the "acks" environment
%% (and NOT an unnumbered section). This ensures the proper
%% identification of the section in the article metadata, and the
%% consistent spelling of the heading.

\begin{acks}
We thank Rui Pan, Jianjian Gao, Yifan Qian, and Yongyuan Huang for sharing their expertise in network science.
The use of the AI model is fully in compliance with the model provider's requirements.
\end{acks}

%%
%% The next two lines define the bibliography style to be used, and
%% the bibliography file.
\bibliographystyle{ACM-Reference-Format}
\bibliography{refs}

@inproceedings{bowman2023using,
  title={Using thematic analysis in healthcare HCI at CHI: A scoping review},
  author={Bowman, Robert and Nadal, Camille and Morrissey, Kellie and Thieme, Anja and Doherty, Gavin},
  booktitle={Proceedings of the 2023 CHI conference on human factors in computing systems},
  pages={1--18},
  year={2023}
}

@misc{lu2025build,
  title={Build the web for agents, not agents for the web},
  author={L{\`u}, Xing Han and Kamath, Gaurav and Mosbach, Marius and Reddy, Siva},
  year={2025},
  note={arXiv preprint arXiv:2506.10953}
}

@inproceedings{huh2025vid2coach,
  author = {Huh, Mina and Xue, Zihui and Das, Ujjaini and Ashutosh, Kumar and Grauman, Kristen and Pavel, Amy},
  title = {Vid2Coach: Transforming How-To Videos into Task Assistants},
  booktitle = {Proceedings of the 38th Annual ACM Symposium on User Interface Software and Technology},
  pages = {1--24},
  year = {2025},
  doi = {10.1145/3746059.3747612}
}

@inproceedings{li2025satori,
  author = {Li, Chenyi and Wu, Guande and Chan, Gromit Yeuk-Yin and Turakhia, Dishita G. and Castelo Quispe, Sonia and Li, Dong and Welch, Leslie and Silva, Claudio and Qian, Jing},
  title = {Satori: Towards Proactive AR Assistant with Belief-Desire-Intention User Modeling},
  booktitle = {Proceedings of the 2025 CHI Conference on Human Factors in Computing Systems},
  pages = {1--24},
  year = {2025},
  doi = {10.1145/3706598.3714188}
}

@inproceedings{ghose2026bali,
  author = {Ghose, Debasmita and Gitelson, Oz and Vazquez, Marynel and Scassellati, Brian},
  title = {Open-Ended Goal Inference through Actions and Language for Human-Robot Collaboration},
  booktitle = {Proceedings of the 2026 ACM/IEEE International Conference on Human-Robot Interaction},
  pages = {68--77},
  year = {2026},
  doi = {10.1145/3757279.3785540}
}

@inproceedings{chen2024beyond,
  title={Beyond natural language: Llms leveraging alternative formats for enhanced reasoning and communication},
  author={Chen, Weize and Yuan, Chenfei and Yuan, Jiarui and Su, Yusheng and Qian, Chen and Yang, Cheng and Xie, Ruobing and Liu, Zhiyuan and Sun, Maosong},
  booktitle={Findings of the Association for Computational Linguistics: EMNLP 2024},
  pages={10626--10641},
  year={2024}
}

@inproceedings{lester2021power,
  title={The power of scale for parameter-efficient prompt tuning},
  author={Lester, Brian and Al-Rfou, Rami and Constant, Noah},
  booktitle={Proceedings of the 2021 conference on empirical methods in natural language processing},
  pages={3045--3059},
  year={2021}
}

@inproceedings{shin2020autoprompt,
  title={Autoprompt: Eliciting knowledge from language models with automatically generated prompts},
  author={Shin, Taylor and Razeghi, Yasaman and Iv, Robert L Logan and Wallace, Eric and Singh, Sameer},
  booktitle={Proceedings of the 2020 conference on empirical methods in natural language processing (EMNLP)},
  pages={4222--4235},
  year={2020}
}

@inproceedings{tholander2026vibe,
  title={Vibe Coding Entanglements--Repositioning Boundaries of Intention, Authorship, and Responsibility in Programming with Generative AI},
  author={Tholander, Jakob and Jonsson, Martin},
  booktitle={Proceedings of the 2026 CHI Conference on Human Factors in Computing Systems},
  pages={1--16},
  year={2026}
}

@inproceedings{kobiella2026throw,
  title={From Throw-Away to Takeaway: How GenAI and Vibe Coding Accelerate Prototyping Across Technical Skill Levels},
  author={Kobiella, Charlotte and Breidenstein, Daniela and Schmidt, Albrecht},
  booktitle={Proceedings of the 2026 CHI Conference on Human Factors in Computing Systems},
  pages={1--23},
  year={2026}
}

@inproceedings{chen2026generative,
  title={Generative interfaces for language models},
  author={Chen, Jiaqi and Zhang, Yanzhe and Zhang, Yutong and Shao, Yijia and Yang, Diyi},
  booktitle={Findings of the Association for Computational Linguistics: ACL 2026},
  pages={1499--1519},
  year={2026}
}

@article{hollan2000distributed,
  title={Distributed cognition: toward a new foundation for human-computer interaction research},
  author={Hollan, James and Hutchins, Edwin and Kirsh, David},
  journal={ACM Transactions on Computer-Human Interaction (TOCHI)},
  volume={7},
  number={2},
  pages={174--196},
  year={2000},
  publisher={ACM New York, NY, USA}
}

@book{hutchins1995cognition,
  title={Cognition in the Wild},
  author={Hutchins, Edwin},
  year={1995},
  publisher={MIT press Cambridge, MA}
}

@article{braun2006using,
  author = {Braun, Virginia and Clarke, Victoria},
  title = {Using thematic analysis in psychology},
  journal = {Qualitative Research in Psychology},
  volume = {3},
  number = {2},
  pages = {77--101},
  year = {2006},
  doi = {10.1191/1478088706qp063oa}
}

@inproceedings{zhang2025appagent,
  title={Appagent: Multimodal agents as smartphone users},
  author={Zhang, Chi and Yang, Zhao and Liu, Jiaxuan and Li, Yanda and Han, Yucheng and Chen, Xin and Huang, Zebiao and Fu, Bin and Yu, Gang},
  booktitle={Proceedings of the 2025 CHI conference on human factors in computing systems},
  pages={1--20},
  year={2025}
}

@misc{claudeconnectors,
    author = {{Anthropic}},
    title = {{Use Connectors to Extend Claude's Capabilities}},
    url = {https://support.claude.com/en/articles/11176164-use-connectors-to-extend-claude-s-capabilities},
    note = {Accessed: 2026-09-06}
}

@misc{ironman2008,
  author       = {Favreau, Jon},
  title        = {{Iron Man}},
  year         = {2008},
  publisher    = {Marvel Studios},
  note         = {Motion picture}
}

@inproceedings{shen2026interaction,
  title={Interaction-augmented instruction: Modeling the synergy of prompts and interactions in human-genai collaboration},
  author={Shen, Leixian and Wang, Yifang and Qu, Huamin and Xie, Xing and Li, Haotian},
  booktitle={Proceedings of the 2026 CHI Conference on Human Factors in Computing Systems},
  pages={1--21},
  year={2026}
}

@inproceedings{feng2026cocoa,
  title={{CocoA}: Co-planning and co-execution with ai agents},
  author={Feng, KJ Kevin and Pu, Kevin and Latzke, Matt and August, Tal and Siangliulue, Pao and Bragg, Jonathan and Weld, Daniel S and Zhang, Amy X and Chang, Joseph Chee},
  booktitle={Proceedings of the 2026 CHI Conference on Human Factors in Computing Systems},
  pages={1--23},
  year={2026}
}

@article{boiko2023autonomous,
  title={Autonomous chemical research with large language models},
  author={Boiko, Daniil A and MacKnight, Robert and Kline, Ben and Gomes, Gabe},
  journal={Nature},
  volume={624},
  number={7992},
  pages={570--578},
  year={2023},
  publisher={Nature Publishing Group UK London}
}

@article{heer2019agency,
  title={Agency plus automation: Designing artificial intelligence into interactive systems},
  author={Heer, Jeffrey},
  journal={Proceedings of the National Academy of Sciences},
  volume={116},
  number={6},
  pages={1844--1850},
  year={2019},
  publisher={National Academy of Sciences}
}

@incollection{engelbart2023augmenting,
  title={Augmenting human intellect: A conceptual framework},
  author={Engelbart, Douglas C},
  booktitle={Augmented education in the global age},
  pages={13--29},
  year={2023},
  publisher={Routledge}
}

@article{licklider1960man,
  title={Man-computer symbiosis},
  author={Licklider, Joseph CR},
  journal={IRE transactions on human factors in electronics},
  volume={HFE-1},
  number={1},
  pages={4--11},
  year={1960},
  publisher={IEEE}
}

@misc{codex,
    author = {{OpenAI}},
    title = {{Codex}},
    year = {2026},
    url = {https://chatgpt.com/codex/},
    note = {Accessed: 2026-09-06}
}

@misc{claudecode,
    author = {{Anthropic}},
    title = {{Claude Code}},
    year = {2026},
    url = {https://claude.com/product/claude-code},
    note = {Accessed: 2026-09-06}
}

@inproceedings{arawjo2024chainforge,
  title={{ChainForge}: A visual toolkit for prompt engineering and llm hypothesis testing},
  author={Arawjo, Ian and Swoopes, Chelse and Vaithilingam, Priyan and Wattenberg, Martin and Glassman, Elena L},
  booktitle={Proceedings of the 2024 CHI Conference on Human Factors in Computing Systems},
  pages={1--18},
  year={2024}
}

@inproceedings{wu2022ai,
  title={{AI} chains: Transparent and controllable human-ai interaction by chaining large language model prompts},
  author={Wu, Tongshuang and Terry, Michael and Cai, Carrie Jun},
  booktitle={Proceedings of the 2022 CHI conference on human factors in computing systems},
  pages={1--22},
  year={2022}
}

@article{shneiderman1983direct,
  author = {Shneiderman, Ben},
  title = {Direct Manipulation: A Step Beyond Programming Languages},
  journal = {Computer},
  volume = {16},
  number = {8},
  pages = {57--69},
  year = {1983},
  doi = {10.1109/MC.1983.1654471}
}

@inproceedings{horvitz1999mixed,
  author = {Horvitz, Eric},
  title = {Principles of Mixed-Initiative User Interfaces},
  booktitle = {Proceedings of the SIGCHI Conference on Human Factors in Computing Systems},
  series = {CHI '99},
  pages = {159--166},
  year = {1999},
  publisher = {ACM},
  address = {New York, NY, USA},
  doi = {10.1145/302979.303030}
}

@article{johnson2014coactive,
  author = {Johnson, Matthew and Bradshaw, Jeffrey M. and Feltovich, Paul J. and Hoffman, Robert R. and Jonker, Catholijn M. and van Riemsdijk, M. Birna and Sierhuis, Maarten},
  title = {Coactive Design: Designing Support for Interdependence in Joint Activity},
  journal = {Journal of Human-Robot Interaction},
  volume = {3},
  number = {1},
  pages = {43--69},
  year = {2014},
  doi = {10.5898/JHRI.3.1.Johnson}
}

@inproceedings{wu2022promptchainer,
  author = {Wu, Tongshuang and Jiang, Ellen and Donsbach, Aaron and Gray, Jeff and Molina, Alejandra and Terry, Michael and Cai, Carrie J.},
  title = {PromptChainer: Chaining Large Language Model Prompts through Visual Programming},
  booktitle = {Extended Abstracts of the 2022 CHI Conference on Human Factors in Computing Systems},
  series = {CHI EA '22},
  year = {2022},
  pages = {1--10},
  publisher = {ACM},
  address = {New York, NY, USA},
  doi = {10.1145/3491101.3519729}
}

@inproceedings{zamfirescupereira2023johnny,
  author = {Zamfirescu-Pereira, J. D. and Wong, Richmond Y. and Hartmann, Bj{\"o}rn and Yang, Qian},
  title = {Why Johnny Can't Prompt: How Non-AI Experts Try and Fail to Design LLM Prompts},
  booktitle = {Proceedings of the 2023 CHI Conference on Human Factors in Computing Systems},
  series = {CHI '23},
  year = {2023},
  pages = {1--21},
  publisher = {ACM},
  address = {New York, NY, USA},
  doi = {10.1145/3544548.3581388}
}

@inproceedings{masson2024directgpt,
  author = {Masson, Damien and Malacria, Sylvain and Casiez, G{\'e}ry and Vogel, Daniel},
  title = {DirectGPT: A Direct Manipulation Interface to Interact with Large Language Models},
  booktitle = {Proceedings of the CHI Conference on Human Factors in Computing Systems},
  series = {CHI '24},
  year = {2024},
  pages = {1--16},
  publisher = {ACM},
  address = {New York, NY, USA},
  doi = {10.1145/3613904.3642462}
}

@inproceedings{cao2025generative,
  author = {Cao, Yining and Jiang, Peiling and Xia, Haijun},
  title = {Generative and Malleable User Interfaces with Generative and Evolving Task-Driven Data Model},
  booktitle = {Proceedings of the CHI Conference on Human Factors in Computing Systems},
  series = {CHI '25},
  articleno = {686},
  pages = {1--20},
  year = {2025},
  publisher = {ACM},
  address = {New York, NY, USA},
  doi = {10.1145/3706598.3713285}
}

@inproceedings{suh2023sensecape,
  author = {Suh, Sangho and Min, Bryan and Palani, Srishti and Xia, Haijun},
  title = {Sensecape: Enabling Multilevel Exploration and Sensemaking with Large Language Models},
  booktitle = {Proceedings of the 36th Annual ACM Symposium on User Interface Software and Technology},
  series = {UIST '23},
  year = {2023},
  pages = {1--18},
  publisher = {ACM},
  address = {New York, NY, USA},
  doi = {10.1145/3586183.3606756}
}

@inproceedings{jiang2023graphologue,
  author = {Jiang, Peiling and Rayan, Jude and Dow, Steven P. and Xia, Haijun},
  title = {Graphologue: Exploring Large Language Model Responses with Interactive Diagrams},
  booktitle = {Proceedings of the 36th Annual ACM Symposium on User Interface Software and Technology},
  series = {UIST '23},
  year = {2023},
  pages = {1--20},
  publisher = {ACM},
  address = {New York, NY, USA},
  doi = {10.1145/3586183.3606737}
}

@inproceedings{kuznetsov2022fuse,
  author = {Kuznetsov, Andrew and Chang, Joseph Chee and Hahn, Nathan and Rachatasumrit, Napol and Breneisen, Bradley and Coupland, Julina and Kittur, Aniket},
  title = {Fuse: In-Situ Sensemaking Support in the Browser},
  booktitle = {Proceedings of the 35th Annual ACM Symposium on User Interface Software and Technology},
  series = {UIST '22},
  year = {2022},
  pages = {1--15},
  publisher = {ACM},
  address = {New York, NY, USA},
  doi = {10.1145/3526113.3545693}
}

@inproceedings{kang2022threddy,
  author = {Kang, Hyeonsu B. and Chang, Joseph Chee and Kim, Yongsung and Kittur, Aniket},
  title = {Threddy: An Interactive System for Personalized Thread-Based Exploration and Organization of Scientific Literature},
  booktitle = {Proceedings of the 35th Annual ACM Symposium on User Interface Software and Technology},
  series = {UIST '22},
  year = {2022},
  pages = {1--15},
  publisher = {ACM},
  address = {New York, NY, USA},
  doi = {10.1145/3526113.3545660}
}

@inproceedings{liu2022crystalline,
  author = {Liu, Michael Xieyang and Kittur, Aniket and Myers, Brad A.},
  title = {Crystalline: Lowering the Cost for Developers to Collect and Organize Information for Decision Making},
  booktitle = {Proceedings of the 2022 CHI Conference on Human Factors in Computing Systems},
  series = {CHI '22},
  year = {2022},
  pages = {1--16},
  publisher = {ACM},
  address = {New York, NY, USA},
  doi = {10.1145/3491102.3501968}
}

@inproceedings{gero2024sensemaking,
  author = {Gero, Katy Ilonka and Swoopes, Chelse and Gu, Ziwei and Kummerfeld, Jonathan K. and Glassman, Elena L.},
  title = {Supporting Sensemaking of Large Language Model Outputs at Scale},
  booktitle = {Proceedings of the CHI Conference on Human Factors in Computing Systems},
  series = {CHI '24},
  year = {2024},
  pages = {1--21},
  publisher = {ACM},
  address = {New York, NY, USA},
  doi = {10.1145/3613904.3642139}
}

@inproceedings{yao2023react,
  author = {Yao, Shunyu and Zhao, Jeffrey and Yu, Dian and Du, Nan and Shafran, Izhak and Narasimhan, Karthik and Cao, Yuan},
  title = {{ReAct}: Synergizing Reasoning and Acting in Language Models},
  booktitle = {Proceedings of the International Conference on Learning Representations},
  series = {ICLR '23},
  year = {2023},
  url = {https://openreview.net/forum?id=WE_vluYUL-X}
}

@inproceedings{deng2023mind2web,
  author = {Deng, Xiang and Gu, Yu and Zheng, Boyuan and Chen, Shijie and Stevens, Samuel and Wang, Boshi and Sun, Huan and Su, Yu},
  title = {Mind2Web: Towards a Generalist Agent for the Web},
  booktitle = {Advances in Neural Information Processing Systems},
  volume = {36},
  pages = {28091--28114},
  year = {2023},
  url = {https://proceedings.neurips.cc/paper_files/paper/2023/hash/5950bf290a1570ea401bf98882128160-Abstract-Datasets_and_Benchmarks.html}
}

@inproceedings{zhou2024webarena,
  author = {Zhou, Shuyan and Xu, Frank F. and Zhu, Hao and Zhou, Xuhui and Lo, Robert and Sridhar, Abishek and Cheng, Xianyi and Ou, Tianyue and Bisk, Yonatan and Fried, Daniel and Alon, Uri and Neubig, Graham},
  title = {WebArena: A Realistic Web Environment for Building Autonomous Agents},
  booktitle = {Proceedings of the International Conference on Learning Representations},
  series = {ICLR '24},
  year = {2024},
  url = {https://openreview.net/forum?id=oKn9c6ytLx}
}

@inproceedings{koh2024visualwebarena,
  author = {Koh, Jing Yu and Lo, Robert and Jang, Lawrence and Duvvur, Vikram and Lim, Ming and Huang, Po-Yu and Neubig, Graham and Zhou, Shuyan and Salakhutdinov, Russ and Fried, Daniel},
  title = {VisualWebArena: Evaluating Multimodal Agents on Realistic Visual Web Tasks},
  booktitle = {Proceedings of the 62nd Annual Meeting of the Association for Computational Linguistics (Volume 1: Long Papers)},
  pages = {881--905},
  year = {2024},
  month = aug,
  publisher = {Association for Computational Linguistics},
  address = {Bangkok, Thailand},
  doi = {10.18653/v1/2024.acl-long.50},
  url = {https://aclanthology.org/2024.acl-long.50/}
}

@inproceedings{xie2024osworld,
  author = {Xie, Tianbao and Zhang, Danyang and Chen, Jixuan and Li, Xiaochuan and Zhao, Siheng and Cao, Ruisheng and Hua, Toh Jing and Cheng, Zhoujun and Shin, Dongchan and Lei, Fangyu and Liu, Yitao and Xu, Yiheng and Zhou, Shuyan and Savarese, Silvio and Xiong, Caiming and Zhong, Victor and Yu, Tao},
  title = {{OSWorld}: Benchmarking Multimodal Agents for Open-Ended Tasks in Real Computer Environments},
  booktitle = {Advances in Neural Information Processing Systems},
  volume = {37},
  year = {2024},
  pages = {52040--52094},
  url = {https://proceedings.neurips.cc/paper_files/paper/2024/hash/5d413e48f84dc61244b6be550f1cd8f5-Abstract-Datasets_and_Benchmarks_Track.html}
}

@inproceedings{zhang2025ufo,
  author = {Zhang, Chaoyun and Li, Liqun and He, Shilin and Zhang, Xu and Qiao, Bo and Qin, Si and Ma, Minghua and Kang, Yu and Lin, Qingwei and Rajmohan, Saravan and Zhang, Dongmei and Zhang, Qi},
  title = {{UFO}: A {UI}-Focused Agent for Windows {OS} Interaction},
  booktitle = {Proceedings of the 2025 Conference of the Nations of the Americas Chapter of the Association for Computational Linguistics: Human Language Technologies (Volume 1: Long Papers)},
  pages = {597--622},
  year = {2025},
  month = apr,
  publisher = {Association for Computational Linguistics},
  address = {Albuquerque, New Mexico},
  doi = {10.18653/v1/2025.naacl-long.26},
  url = {https://aclanthology.org/2025.naacl-long.26/}
}

@misc{lu2024omniparser,
  author = {Lu, Yadong and Yang, Jianwei and Shen, Yelong and Awadallah, Ahmed},
  title = {OmniParser for Pure Vision Based GUI Agent},
  year = {2024},
  eprint = {2408.00203},
  archivePrefix = {arXiv},
  primaryClass = {cs.CV},
  url = {https://arxiv.org/abs/2408.00203}
}

@misc{qin2025uitars,
  author = {Qin, Yujia and Ye, Yining and Fang, Junjie and Wang, Haoming and Liang, Shihao and Tian, Shizuo and Zhang, Junda and Li, Jiahao and Li, Yunxin and Huang, Shijue and Zhong, Wanjun and Li, Kuanye and Yang, Jiale and Miao, Yu and Lin, Woyu and Liu, Longxiang and Jiang, Xu and Ma, Qianli and Li, Jingyu and Xiao, Xiaojun and Cai, Kai and Li, Chuang and Zheng, Yaowei and Jin, Chaolin and Li, Chen and Zhou, Xiao and Wang, Minchao and Chen, Haoli and Li, Zhaojian and Yang, Haihua and Liu, Haifeng and Lin, Feng and Peng, Tao and Liu, Xin and Shi, Guang},
  title = {{UI-TARS}: Pioneering Automated {GUI} Interaction with Native Agents},
  year = {2025},
  eprint = {2501.12326},
  archivePrefix = {arXiv},
  primaryClass = {cs.AI},
  url = {https://arxiv.org/abs/2501.12326}
}

@inproceedings{xu2024agentcompany,
  author = {Xu, Frank F. and Song, Yufan and Li, Boxuan and Tang, Yuxuan and Jain, Kritanjali and Bao, Mengxue and Wang, Zora Z. and Zhou, Xuhui and Guo, Zhitong and Cao, Murong and Yang, Mingyang and Lu, Hao Yang and Martin, Amaad and Su, Zhe and Maben, Leander and Mehta, Raj and Chi, Wayne and Jang, Lawrence and Xie, Yiqing and Zhou, Shuyan and Neubig, Graham},
  title = {TheAgentCompany: Benchmarking {LLM} Agents on Consequential Real World Tasks},
  year = {2025},
  booktitle = {Advances in Neural Information Processing Systems},
  pages = {10291--10321}
}

@article{ragan2016provenance,
  author = {Ragan, Eric D. and Endert, Alex and Sanyal, Jibonananda and Chen, Jian},
  title = {Characterizing Provenance in Visualization and Data Analysis: An Organizational Framework of Provenance Types and Purposes},
  journal = {IEEE Transactions on Visualization and Computer Graphics},
  volume = {22},
  number = {1},
  pages = {31--40},
  year = {2016},
  doi = {10.1109/TVCG.2015.2467551}
}

@article{narechania2025provenancelens,
  author = {Narechania, Arpit and Guo, Shunan and Koh, Eunyee and Endert, Alex and Hoffswell, Jane},
  title = {Utilizing Provenance as an Attribute for Visual Data Analysis: A Design Probe with ProvenanceLens},
  journal = {IEEE Transactions on Visualization and Computer Graphics},
  volume = {31},
  number = {10},
  pages = {8452--8465},
  year = {2025}
}

@article{wang2023dataformulator,
  author = {Wang, Chenglong and Thompson, John and Lee, Bongshin},
  title = {Data Formulator: AI-powered Concept-driven Visualization Authoring},
  journal = {IEEE Transactions on Visualization and Computer Graphics},
  volume = {30},
  number = {1},
  pages = {1128--1138},
  year = {2024}
}

@inproceedings{wang2024dataformulator2,
  author = {Wang, Chenglong and Lee, Bongshin and Drucker, Steven M. and Marshall, Dan and Gao, Jianfeng},
  title = {Data Formulator 2: Iterative Creation of Data Visualizations, with AI Transforming Data Along the Way},
  booktitle = {Proceedings of the CHI Conference on Human Factors in Computing Systems},
  year = {2025},
  pages = {1--17}
}

@inproceedings{dang2025corpusstudio,
  author = {Dang, Hai and Swoopes, Chelse and Buschek, Daniel and Glassman, Elena L.},
  title = {{CorpusStudio}: Surfacing Emergent Patterns in a Corpus of Prior Work while Writing},
  booktitle = {Proceedings of the CHI Conference on Human Factors in Computing Systems},
  series = {CHI '25},
  year = {2025},
  pages = {1--19},
  doi = {10.1145/3706598.3713974},
  url = {https://doi.org/10.1145/3706598.3713974}
}

@article{wang2023scientificdiscovery,
  author = {Wang, Hanchen and Fu, Tianfan and Du, Yuanqi and Gao, Wenhao and Huang, Kexin and Liu, Ziming and Chandak, Payal and Liu, Shengchao and Van Katwyk, Peter and Deac, Andreea and Anandkumar, Anima and Bergen, Karianne and Gomes, Carla P. and Ho, Shirley and Kohli, Pushmeet and Lasenby, Joan and Leskovec, Jure and Liu, Tie-Yan and Manrai, Arjun and Marks, Debora and Ramsundar, Bharath and Song, Le and Sun, Jimeng and Tang, Jie and Veli{\v{c}}kovi{\'c}, Petar and Welling, Max and Zhang, Linfeng and Coley, Connor W. and Bengio, Yoshua and Zitnik, Marinka},
  title = {Scientific Discovery in the Age of Artificial Intelligence},
  journal = {Nature},
  volume = {620},
  pages = {47--60},
  number = {7972},
  year = {2023},
  doi = {10.1038/s41586-023-06221-2}
}

@article{bran2024chemcrow,
  author = {Bran, Andres M. and Cox, Sam and Schilter, Oliver and Baldassari, Carlo and White, Andrew D. and Schwaller, Philippe},
  title = {{ChemCrow}: Augmenting Large-Language Models with Chemistry Tools},
  journal = {Nature Machine Intelligence},
  volume = {6},
  pages = {525--535},
  year = {2024},
  number = {5},
  doi = {10.1038/s42256-024-00832-8}
}

@misc{huang2024crisprgpt,
  author = {Huang, Kaixuan and Qu, Yuanhao and Cousins, Henry and Johnson, William A. and Yin, Di and Shah, Mihir and Zhou, Denny and Altman, Russ and Wang, Mengdi and Cong, Le},
  title = {{CRISPR-GPT}: An {LLM} Agent for Automated Design of Gene-Editing Experiments},
  year = {2024},
  eprint = {2404.18021},
  archivePrefix = {arXiv},
  primaryClass = {cs.AI},
  url = {https://arxiv.org/abs/2404.18021}
}

@inproceedings{pu2025ideasynth,
  author = {Pu, Kevin and Feng, K. J. Kevin and Grossman, Tovi and Hope, Tom and Mishra, Bhavana Dalvi and Latzke, Matt and Bragg, Jonathan and Chang, Joseph Chee and Siangliulue, Pao},
  title = {{IdeaSynth}: Iterative Research Idea Development Through Evolving and Composing Idea Facets with Literature-Grounded Feedback},
  booktitle = {Proceedings of the CHI Conference on Human Factors in Computing Systems},
  series = {CHI '25},
  year = {2025},
  pages = {1--31},
  doi = {10.1145/3706598.3714057},
  url = {https://doi.org/10.1145/3706598.3714057}
}

@incollection{clark1991grounding,
  author = {Clark, Herbert H. and Brennan, Susan E.},
  title = {Grounding in Communication},
  booktitle = {Perspectives on Socially Shared Cognition},
  editor = {Resnick, Lauren B. and Levine, John M. and Teasley, Stephanie D.},
  publisher = {American Psychological Association},
  address = {Washington, DC, USA},
  pages = {127--149},
  year = {1991},
  doi = {10.1037/10096-006}
}

@book{clark1996usinglanguage,
  author = {Clark, Herbert H.},
  title = {Using Language},
  publisher = {Cambridge University Press},
  address = {Cambridge, UK},
  year = {1996},
  doi = {10.1017/CBO9780511620539}
}

@article{klein2004teamplayer,
  author = {Klein, Gary and Woods, David D. and Bradshaw, Jeffrey M. and Hoffman, Robert R. and Feltovich, Paul J.},
  title = {Ten Challenges for Making Automation a ``Team Player'' in Joint Human-Agent Activity},
  journal = {IEEE Intelligent Systems},
  volume = {19},
  number = {6},
  pages = {91--95},
  year = {2004},
  doi = {10.1109/MIS.2004.74}
}

@inproceedings{dourish1992awareness,
  author = {Dourish, Paul and Bellotti, Victoria},
  title = {Awareness and Coordination in Shared Workspaces},
  booktitle = {Proceedings of the 1992 ACM Conference on Computer-Supported Cooperative Work},
  series = {CSCW '92},
  pages = {107--114},
  year = {1992},
  publisher = {Association for Computing Machinery},
  address = {New York, NY, USA},
  doi = {10.1145/143457.143468}
}

@article{gutwin2002workspace,
  author = {Gutwin, Carl and Greenberg, Saul},
  title = {A Descriptive Framework of Workspace Awareness for Real-Time Groupware},
  journal = {Computer Supported Cooperative Work},
  volume = {11},
  number = {3--4},
  pages = {411--446},
  year = {2002},
  doi = {10.1023/A:1021271517844}
}

@inproceedings{shaikh2024groundinggaps,
  author = {Shaikh, Omar and Gligori{\'c}, Kristina and Khetan, Ashna and Gerstgrasser, Matthias and Yang, Diyi and Jurafsky, Dan},
  title = {Grounding Gaps in Language Model Generations},
  booktitle = {Proceedings of the 2024 Conference of the North American Chapter of the Association for Computational Linguistics: Human Language Technologies (Volume 1: Long Papers)},
  pages = {6279--6296},
  year = {2024},
  month = jun,
  publisher = {Association for Computational Linguistics},
  address = {Mexico City, Mexico},
  doi = {10.18653/v1/2024.naacl-long.348},
  url = {https://aclanthology.org/2024.naacl-long.348/}
}

@article{hutchins1985direct,
  author = {Hutchins, Edwin L. and Hollan, James D. and Norman, Donald A.},
  title = {Direct Manipulation Interfaces},
  journal = {Human--Computer Interaction},
  volume = {1},
  number = {4},
  pages = {311--338},
  year = {1985},
  doi = {10.1207/s15327051hci0104_2}
}

@inproceedings{shen2025interactionaugmented,
  author    = {Leixian Shen and Haotian Li and Yifang Wang and Xing Xie and Huamin Qu},
  title     = {Prompting Generative AI with Interaction-Augmented Instructions},
  booktitle = {Extended Abstracts of the CHI Conference on Human Factors in Computing Systems},
  year      = {2025},
  pages     = {1--9},
  publisher = {Association for Computing Machinery},
  doi       = {10.1145/3706599.3720080}
}

@inproceedings{shaikh2025rifts,
  author    = {Omar Shaikh and Hussein Mozannar and Gagan Bansal and Adam Fourney and Eric Horvitz},
  title     = {Navigating Rifts in Human-LLM Grounding: Study and Benchmark},
  booktitle = {Proceedings of the 63rd Annual Meeting of the Association for Computational Linguistics (Volume 1: Long Papers)},
  year      = {2025},
  pages     = {20832--20847},
  publisher = {Association for Computational Linguistics},
  doi       = {10.18653/v1/2025.acl-long.1016}
}

@inproceedings{huang2025proactive,
  author  = {Tenghao Huang and Sihao Chen and Muhao Chen and Jonathan May and Longqi Yang and Mengting Wan and Pei Zhou},
  title   = {Teaching Language Models To Gather Information Proactively},
  booktitle = {Findings of the Association for Computational Linguistics: EMNLP 2025},
  pages = {15588--15599},
  year    = {2025}
}

@inproceedings{shaikh2025gum,
  author    = {Omar Shaikh and Shardul Sapkota and Shan Rizvi and Eric Horvitz and Joon Sung Park and Diyi Yang and Michael S. Bernstein},
  title     = {Creating General User Models from Computer Use},
  booktitle = {Proceedings of the 38th Annual ACM Symposium on User Interface Software and Technology},
  year      = {2025},
  pages     = {1--23},
  publisher = {Association for Computing Machinery},
  doi       = {10.1145/3746059.3747722}
}

@article{lu2024aiscientist,
  author  = {Chris Lu and Cong Lu and Robert Tjarko Lange and Jakob Foerster and Jeff Clune and David Ha},
  title   = {The AI Scientist: Towards Fully Automated Open-Ended Scientific Discovery},
  journal = {arXiv preprint arXiv:2408.06292},
  year    = {2024}
}

@inproceedings{garikaparthi2025iris,
  author    = {Aniketh Garikaparthi and Manasi Patwardhan and Lovekesh Vig and Arman Cohan},
  title     = {IRIS: Interactive Research Ideation System for Accelerating Scientific Discovery},
  booktitle = {Proceedings of the 63rd Annual Meeting of the Association for Computational Linguistics (Volume 3: System Demonstrations)},
  year      = {2025},
  pages     = {592--603},
  publisher = {Association for Computational Linguistics},
  doi       = {10.18653/v1/2025.acl-demo.57}
}

@inproceedings{palani2023relatedly,
  author    = {Srishti Palani and Aakanksha Naik and Doug Downey and Amy X. Zhang and Jonathan Bragg and Joseph Chee Chang},
  title     = {Relatedly: Scaffolding Literature Reviews with Existing Related Work Sections},
  booktitle = {Proceedings of the 2023 CHI Conference on Human Factors in Computing Systems},
  year      = {2023},
  pages     = {1--20},
  publisher = {Association for Computing Machinery},
  doi       = {10.1145/3544548.3580841}
}

@article{shao2025sciscigpt,
  author  = {Erzhuo Shao and Yifang Wang and Yifan Qian and Zhenyu Pan and Han Liu and Dashun Wang},
  title   = {SciSciGPT: Advancing Human-AI Collaboration in the Science of Science},
  journal = {Nature Computational Science},
  volume = {6},
  number = {3},
  pages = {301--315},
  year = {2026}
}

@article{murimboh2012zotero,
  author = {John D. Murimboh and Christie R. Hollingdale},
  title = {Zotero: A Reference Manager for Everyone},
  journal = {Journal of Chemical Education},
  volume = {89},
  number = {1},
  year = {2012},
  pages = {173--174},
  publisher = {American Chemical Society},
  doi = {10.1021/ed1010618}
}

@misc{google-scholar,
  author = {{Google}},
  title = {About Google Scholar},
  year = {2026},
  url = {https://scholar.google.com/intl/en/scholar/about.html},
  note = {Accessed: 2026-09-06}
}

@article{qin2018overleaf,
  author = {Na Qin},
  title = {Collaborative Publishing with Overleaf},
  journal = {Issues in Science and Technology Librarianship},
  number = {88},
  year = {2018},
  doi = {10.29173/istl1722}
}

@inproceedings{bastian2009gephi,
  author = {Mathieu Bastian and Sebastien Heymann and Mathieu Jacomy},
  title = {Gephi: An Open Source Software for Exploring and Manipulating Networks},
  booktitle = {Proceedings of the Third International AAAI Conference on Weblogs and Social Media},
  pages = {361--362},
  year = {2009},
  doi = {10.1609/icwsm.v3i1.13937}
}

@misc{benchling,
  author = {{Benchling}},
  title = {Benchling for Academics},
  year = {2026},
  url = {https://www.benchling.com/academic},
  note = {Accessed: 2026-09-06}
}

@article{gotz2009characterizing,
  author    = {Gotz, David and Zhou, Michelle X.},
  title     = {Characterizing Users' Visual Analytic Activity for Insight Provenance},
  journal   = {Information Visualization},
  volume    = {8},
  number    = {1},
  pages     = {42--55},
  year      = {2009},
  publisher = {Palgrave Macmillan},
  doi       = {10.1057/ivs.2008.31}
}

@misc{packer2023memgpt,
  author = {Packer, Charles and Wooders, Sarah and Lin, Kevin and Fang, Vivian and Patil, Shishir G. and Stoica, Ion and Gonzalez, Joseph E.},
  title = {{MemGPT}: Towards {LLM}s as Operating Systems},
  year = {2023},
  eprint = {2310.08560},
  archivePrefix = {arXiv},
  primaryClass = {cs.AI},
  url = {https://arxiv.org/abs/2310.08560}
}

@inproceedings{tan2025reflectivememory,
  author = {Tan, Zhen and Yan, Jun and Hsu, I-Hung and Han, Rujun and Wang, Zifeng and Le, Long and Song, Yiwen and Chen, Yanfei and Palangi, Hamid and Lee, George and Iyer, Anand Rajan and Chen, Tianlong and Liu, Huan and Lee, Chen-Yu and Pfister, Tomas},
  title = {In Prospect and Retrospect: Reflective Memory Management for Long-term Personalized Dialogue Agents},
  booktitle = {Proceedings of the 63rd Annual Meeting of the Association for Computational Linguistics (Volume 1: Long Papers)},
  pages = {8416--8439},
  year = {2025},
  month = jul,
  address = {Vienna, Austria},
  publisher = {Association for Computational Linguistics},
  doi = {10.18653/v1/2025.acl-long.413},
  url = {https://aclanthology.org/2025.acl-long.413/}
}

@article{dou2009recovering,
  author = {Dou, Wenwen and Jeong, Dong Hyun and Stukes, Felesia and Ribarsky, William and Lipford, Heather Richter and Chang, Remco},
  title = {Recovering Reasoning Processes from User Interactions},
  journal = {IEEE Computer Graphics and Applications},
  volume = {29},
  number = {3},
  pages = {52--61},
  year = {2009},
  doi = {10.1109/MCG.2009.49}
}

@inproceedings{yan2021tessera,
  author = {Yan, Jing Nathan and Gu, Ziwei and Rzeszotarski, Jeffrey M.},
  title = {Tessera: Discretizing Data Analysis Workflows on a Task Level},
  booktitle = {Proceedings of the 2021 CHI Conference on Human Factors in Computing Systems},
  year = {2021},
  publisher = {Association for Computing Machinery},
  address = {New York, NY, USA},
  pages = {1--15},
  doi = {10.1145/3411764.3445728}
}

@article{endert2012sensemaking,
  author = {Endert, Alex and Fiaux, Patrick and North, Chris},
  title = {Semantic Interaction for Sensemaking: Inferring Analytical Reasoning for Model Steering},
  journal = {IEEE Transactions on Visualization and Computer Graphics},
  volume = {18},
  number = {12},
  pages = {2879--2888},
  year = {2012},
  doi = {10.1109/TVCG.2012.260}
}

@inproceedings{zhang2025clarifying,
  author = {Zhang, Michael J. Q. and Knox, W. Bradley and Choi, Eunsol},
  title = {Modeling Future Conversation Turns to Teach LLMs to Ask Clarifying Questions},
  booktitle = {International Conference on Learning Representations},
  year = {2025}
}

@inproceedings{testoni2024asking,
  author = {Testoni, Alberto and Fern{\'a}ndez, Raquel},
  title = {Asking the Right Question at the Right Time: Human and Model Uncertainty Guidance to Ask Clarification Questions},
  booktitle = {Proceedings of the 18th Conference of the European Chapter of the Association for Computational Linguistics (Volume 1: Long Papers)},
  pages = {258--275},
  year = {2024},
  publisher = {Association for Computational Linguistics},
  doi = {10.18653/v1/2024.eacl-long.16}
}

@inproceedings{ren2023robots,
  author = {Ren, Allen Z. and Dixit, Anushri and Bodrova, Alexandra and Singh, Sumeet and Tu, Stephen and Brown, Noah and Xu, Peng and Takayama, Leila and Xia, Fei and Varley, Jake and Xu, Zhenjia and Sadigh, Dorsa and Zeng, Andy and Majumdar, Anirudha},
  title = {Robots That Ask For Help: Uncertainty Alignment for Large Language Model Planners},
  booktitle = {Proceedings of the 7th Conference on Robot Learning},
  series = {Proceedings of Machine Learning Research},
  volume = {229},
  pages = {661--682},
  year = {2023},
  publisher = {PMLR}
}

@inproceedings{chen2026thinkflow,
  author    = {Chen, Xinyue and Manjunatha, Varun and Wang, Xu and Siu, Alexa},
  title     = {From Conversation to Human-AI Common Ground: Extracting Cognitive Workflows for Reuse in Sense-making Tasks},
  booktitle = {Proceedings of the 2026 CHI Conference on Human Factors in Computing Systems},
  year      = {2026},
  publisher = {Association for Computing Machinery},
  doi       = {10.1145/3772318.3791669}
}

%%
%% If your work has an appendix, this is the place to put it.
% \appendix
\newpage
\appendix

\section{Formative Study Details}
\label{app:formative-study-details}

\subsection{Participants}
See Table~\ref{tab:formative-participants}.

\begin{table}[htbp]
\centering
\renewcommand{\arraystretch}{1.10}
\begin{tabularx}{\columnwidth}{
    @{}
    l
    l
    l
    >{\raggedright\arraybackslash}X
    >{\raggedright\arraybackslash}X
    >{\raggedright\arraybackslash}X
    @{}
}
\toprule
\textbf{ID} &
\textbf{Gender} &
\textbf{Res. Exp.} &
\textbf{Field} &
\textbf{Role} &
\textbf{\textit{Agent} Exp.} \\
\midrule
E1 & Female & 3 years & CSS & Research Assistant & 4 years; Claude Code \\
E2 & Male & 7 years & CSS, VIS & Postdoc & 4 years; multiple agent tools \\
E3 & Female & 7 years & Network Science, CSS & PhD student & 4 years; Claude Code \\
E4 & Female & 7 years & CSS, Data Science, Network Science & Postdoctoral Research Associate & 4 years; Claude Code \\
E5 & Male & 5 years & CSS, HCI, VR/AR & PhD student & 4 years; multiple agent tools \\
\bottomrule
\end{tabularx}
\caption{Formative-study participant characteristics ($N=5$). CSS = Computational Social Science; VIS = Visualization; HCI = Human--Computer Interaction.}
\label{tab:formative-participants}
\end{table}

\subsection{Procedure}

Each remote interview lasted approximately 45--60 minutes. With participant consent, sessions were recorded for transcription and analysis; screen and Artifact sharing were optional. Participants first described their research activities, prior use of conversational agents, and commonly used tools. They then reconstructed a recent research workflow involving activities such as literature review, data analysis, visualization, coding, or scholarly writing.

During the walkthrough, we asked participants about their goals, which work surface they used at each stage, why they switched tools, what information or judgments emerged during situated Work, and what happened when they resumed interacting with an agent. Follow-up probes covered verification, direct manipulation, repeated context reconstruction, version mismatch, ambiguous or exploratory activity, and preferences for automatic versus user-confirmed grounding. Participants could describe workflows verbally or use sanitized examples and were not required to share private, confidential, or unpublished material.

\subsection{Data Analysis}

Our data included interview recordings made with participants' consent, researcher notes, workflow descriptions, participant backgrounds, and optional examples. After each session, we summarized the workflow, \textit{Human} and \textit{Agent} roles, tool choices, transition points, grounding breakdowns, consequential application-side activity, and control concerns.

We used a hybrid deductive--inductive coding approach. Deductive codes included \textit{tool purpose}, \textit{Human} \textit{role}, \textit{Agent} \textit{role}, \textit{verification}, \textit{grounding gap}, \textit{application-side action}, \textit{Artifact status}, \textit{context repair}, \textit{version mismatch}, and \textit{control preference}. Inductive codes included \textit{fine-grained interpretation}, \textit{evolving priority}, \textit{exploration trajectory}, \textit{publishability judgment}, \textit{failed exploration}, and \textit{workflow-specific trust}. We iteratively compared cases and grouped recurring patterns into the three findings reported in Sec.~\ref{subsec:formative-findings}. Given the five-participant sample, we use these findings to characterize recurring design challenges rather than to estimate their prevalence.

Interviews were conducted in English, Chinese, or a mixture of both. Quotations originally provided in Chinese or a mix of Chinese and English were translated into English and lightly edited for readability without changing their substantive meaning.

\section{\toolname{}: Implementation Details} 
% Additional Read-Back and Grounding Details
\label{app:grounding-mechanisms}

This appendix provides additional implementation details for the shared Read-Back and Grounding pipeline described in Sec.~\ref{subsec:bridgecli-overview}, focusing on processing choices and workflow-specific constraints omitted from the main text for brevity.

\subsection{General Technical Pipeline}
\label{app:shared-grounding-details}

The Read-Back Processor preserves provenance across its representations: \readtag{INTERACTION}, \readtag{ARTIFACT STATE}, \readtag{INTERACTION EPISODE}, and \readtag{SEMANTIC OBSERVATION} records remain linked rather than being replaced by standalone summaries. Episode boundaries use shared cues including changes in session or active \textit{Artifact}, transitions between operation families, and explicit workflow checkpoints; workflow adapters map application-specific events onto these cues.

We represent each semantic observation as
\[
o_j=\langle \tau_j,\ m_j,\ P_j,\ u_j\rangle,
\qquad
\tau_j\in\{\textit{descriptive},\textit{explicit},\textit{inferred}\},
\]
where $m_j$ denotes the task-semantic content, $P_j$ retains provenance links to the underlying episode, interactions, and \textit{Artifact} state, and $u_j$ records uncertainty when the interpretation is inferred by the \textit{Agent}. This representation allows higher-level task meaning to be retained without collapsing Human-established judgments and \textit{Agent} inference into the same evidentiary status.

During Ground, relevance assessment and workflow constraints jointly determine the candidate grounding set. Let $C(T,o_j)$ denote whether observation $o_j$ satisfies the applicable \textit{Human}, workflow, and \textit{Artifact} constraints for task $T$. We define the selected set as
\[
G_T=\{o_j \mid R(T,o_j)\neq \textit{unrelated}\ \land\ C(T,o_j)=1\}.
\]
The Grounding Composer then evaluates the set as a whole,
\[
S(T,G_T)\in\{\textit{insufficient},\textit{partial},\textit{sufficient}\},
\]
rather than assuming that individually relevant observations collectively provide enough evidence. Explicit \textit{Human} exclusions and corrections take precedence over inferred interpretations; an \textit{insufficient} result returns the missing requirements to the Router for another round of Work.

\subsection{Instantiation I: Literature Synthesis}
\label{app:instantiation-literature-synthesis}
% We use \caseliteraturesynthesis as an instantiation because it is a common research activity across disciplines that involves a complex workflow spanning browser-based search, close reading in PDF readers, evidence assessment, and synthesis.
% The literature-synthesis workflow instantiates the shared grounding pipeline across browser-based search and the PDF reader~\cite{murimboh2012the PDF reader}. 
The instantiation of \caseliteraturesynthesis largely reuses the general \textit{Task Resolver}, \textit{Router}, \textit{Read-Back Processor}, and \textit{Grounding Composer} (Sec.~\ref{subsec:bridgecli-overview}). 
The literature \textit{adapter} maps paper-specific requests, interactions, and \textit{Artifact} state into the shared representations and adds a small set of domain-specific evidence constraints.

\subsubsection{Routing}
\label{subsubsec:bridgecli-literature-routing}
% The \textit{Task Resolver} represents literature requests using the same \tasktag{INTENT}, \tasktag{SCOPE}, \allowbreak \tasktag{CONSTRAINT}, and \tasktag{OPERATION} fields. 
The \textit{adapter} in the \textit{Task Resolver} maps four fields (\ie, \tasktag{INTENT}, \tasktag{SCOPE}, \allowbreak \tasktag{CONSTRAINT}, and \tasktag{OPERATION}) onto literature-specific objects and activities (see Box~\ref{box:literature-task-vocabulary} for the full supported vocabulary).
% such as a topic or paper subset and operations including search, close reading, annotation, comparison, and synthesis (Box~\ref{box:literature-task-vocabulary}).
The \textit{Router} can therefore direct the researcher toward additional search when relevant papers are missing, toward the PDF reader application when close-reading evidence is insufficient, or directly toward Ground when the required evidence is already available. 
Search and reading activities stay linked to the corresponding scholarly objects so candidate papers, annotations, and explicit citation judgments can be reused later. Simply opening or saving a paper does not count as evidence for synthesis.

% The literature \textit{adapter} defines a supported vocabulary for scope, constraints, and operations, including collections or paper sets, evidence exclusions and source-linkage requirements, and retrieval or synthesis actions.
% The \textit{Task Resolver} instantiates only the subset relevant to the current request, while preserving links among papers, reading activity, annotations, and citation judgments. 
% In our implementation, the literature workflow supports the following task attributes and operation vocabulary:

\begin{tcolorbox}[validation example,
  title={Literature workflow: supported task vocabulary},
  label={box:literature-task-vocabulary}]
\ttfamily\footnotesize
\{
\\\hspace*{1em}"intent": [
\\\hspace*{2em}"search literature",
\\\hspace*{2em}"close read papers",
\\\hspace*{2em}"annotate papers",
\\\hspace*{2em}"compare papers",
\\\hspace*{2em}"synthesize related work"
\\\hspace*{1em}],
\\\hspace*{1em}"scope": [
\\\hspace*{2em}"topic",
\\\hspace*{2em}"collection",
\\\hspace*{2em}"paper",
\\\hspace*{2em}"paper\_set"
\\\hspace*{1em}],
\\\hspace*{1em}"constraints": [
\\\hspace*{2em}"review\_scope",
\\\hspace*{2em}"exclude\_rejected\_papers",
\\\hspace*{2em}"require\_source\_linked\_annotations",
\\\hspace*{2em}"require\_human\_judgment"
\\\hspace*{1em}],
\\\hspace*{1em}"operations": [
\\\hspace*{2em}"search",
\\\hspace*{2em}"retrieve\_papers",
\\\hspace*{2em}"close\_read",
\\\hspace*{2em}"retrieve\_annotations",
\\\hspace*{2em}"annotate",
\\\hspace*{2em}"compare",
\\\hspace*{2em}"synthesize"
\\\hspace*{1em}]
\}
\end{tcolorbox}

For example, a request to synthesize selected LLM--HCI papers may resolve to the following task specification:

\begin{tcolorbox}[validation example,
  title={Literature workflow: instantiated task specification}]
\ttfamily\footnotesize
\{
\\\hspace*{1em}"intent": "synthesize related work",
\\\hspace*{1em}"scope": \{
\\\hspace*{2em}"collection": "LLM-HCI Survey",
\\\hspace*{2em}"paper\_set": "human-selected papers"
\\\hspace*{1em}\},
\\\hspace*{1em}"constraints": \{
\\\hspace*{2em}"exclude\_rejected\_papers": true,
\\\hspace*{2em}"require\_source\_linked\_annotations": true,
\\\hspace*{2em}"require\_human\_judgment": true
\\\hspace*{1em}\},
\\\hspace*{1em}"operations": [
\\\hspace*{2em}"retrieve\_papers",
\\\hspace*{2em}"retrieve\_annotations",
\\\hspace*{2em}"synthesize"
\\\hspace*{1em}]
\}
\end{tcolorbox}

\subsubsection{Read Back} % from Paper Activity to Semantic Evidence
\label{subsubsec:bridgecli-literature-capture}
% The shared Read-Back Processor converts browser search and the PDF reader activity into \readtag{INTERACTION}, \readtag{ARTIFACT STATE}, \readtag{INTERACTION EPISODE}, and \readtag{SEMANTIC OBSERVATION} representations. 
% % 这一块能像task那边一样有一个vocabulary吗？
% \wyf{Specific customization is limited to mapping paper and annotation objects onto these representations and preserving provenance to papers, source passages, and citation judgments.
% Descriptive, explicit, and inferred observations retain the same semantics defined in the shared pipeline, allowing later grounding to distinguish researcher-established evidence from system interpretation.}

The literature \textit{adapter} maps browser-search and PDF-reader activity onto the shared \textit{Read Back} representations. \readtag{INTERACTION} draws from an adapter-defined but extensible vocabulary of supported interaction families, including search, paper screening, opening or downloading papers, highlighting, commenting, tagging, collection organization, and explicit citation judgment. \readtag{ARTIFACT STATE} follows a structured but extensible schema covering paper metadata, collection membership, tags, source-linked annotations, and citation judgments. These schemas provide a stable interface to the shared Read-Back Processor while allowing concrete records to reflect the evolving application state.

\readtag{INTERACTION EPISODE} and \readtag{SEMANTIC OBSERVATION} are generated dynamically as \textit{Work} unfolds. The \textit{Read-Back Processor} segments the evolving interaction stream when boundary cues indicate a meaningful change in session, active \textit{Artifact}, operation family, or working-state checkpoint. For example, opening a paper, highlighting several passages, and adding comments may form a ``close reading of Paper P17'' episode, while switching to another paper begins a new episode. When an episode closes, the processor combines its interaction trajectory, resulting \textit{Artifact} state, and current task specification to derive provenance-linked \readtag{SEMANTIC OBSERVATION} records. One such observation might state that \textit{``Paper P17 supports the evaluation-gap claim, as indicated by the researcher's highlights and comments,''} while retaining links to the corresponding paper, passages, and interactions. Observations retain the general pipeline's descriptive, explicit, and inferred categories.

\subsubsection{Ground}
\label{subsubsec:bridgecli-literature-grounding}
% Evidence Selection for \caseliteraturesynthesis
% Literature evidence goes through the same \groundtag{RELATION}, \groundtag{SELECTION}, and \groundtag{SUFFICIENCY} stages defined by the \textit{Grounding Composer}. 
% The \textit{adapter} contributes only literature-specific eligibility constraints: evidence outside the review scope or explicitly excluded by the \textit{Human} is removed, while evidence used to support generated claims must satisfy configured requirements for researcher judgment and source-linked annotation. 
% This preserves a distinction between retaining a paper in the broader review state and allowing it to support generated prose. 
% For each generated synthesis, the grounding trace is materialized as a Markdown evidence map linking highlights, comments, and citation judgments to their interpretation and use in the resulting writing; insufficient grounding instead identifies the papers, reading evidence, or annotations needed for further Work.

Literature evidence is evaluated through the shared \groundtag{RELATION}, \groundtag{SELECTION}, and \groundtag{SUFFICIENCY} stages. \groundtag{RELATION} assigns each retained observation one of the shared relevance categories---\textit{direct}, \textit{contextual}, or \textit{unrelated}---for the current synthesis request. \groundtag{SELECTION} then dynamically constructs the active evidence set under literature-specific eligibility constraints, excluding evidence outside the review scope or explicitly rejected by the \textit{Human} and enforcing configured requirements for researcher judgment and source-linked annotation. Thus, even a directly relevant paper may remain unselected if it lacks evidence the current synthesis requires.

\groundtag{SUFFICIENCY} evaluates the selected set using the shared \textit{insufficient}, \textit{partial}, and \textit{sufficient} outcomes, but against literature-specific evidence requirements. For example, grounding may remain \textit{insufficient} when relevant papers have been identified but required close-reading evidence or source-linked annotations are missing, triggering further \textit{Work}. For a generated synthesis, the resulting grounding trace is materialized as a Markdown evidence map linking selected papers, highlights, comments, and citation judgments to their use in the generated writing.

\subsection{Instantiation II: Network Analysis}
\label{app:instantiation-network-analysis}
% We use network analysis as a second instantiation because it is a widely used method for analyzing relational data across disciplines and reflects many common data-driven workflows built around iterative inspection, parameter adjustment, and interpretation.
% \footnote{Network Science Society (\url{https://netscisociety.net/}) and NetSci Conference (\url{https://www.netsci2026.com/}).}

The network analysis workflow instantiates the same shared grounding pipeline through a network visualization application, Gephi~\cite{bastian2009gephi}.
The \textit{Task Resolver}, \textit{Router}, \textit{Read-Back Processor}, and \textit{Grounding Composer} are reused directly; the network \textit{adapter} primarily maps graph-specific requests, interactions, and \textit{Artifact} state into the common representations, introducing additional logic only where network semantics require selection or compatibility constraints.

\subsubsection{Routing} % Situated Network Exploration
\label{subsubsec:bridgecli-network-routing}
Network requests use the same shared task specification, with the \textit{adapter} mapping \tasktag{SCOPE} onto a graph, node set, selection, or subgraph and \tasktag{OPERATION} onto activities such as visualization configuration, filtering, inspection, structural analysis, or comparison (see Box~\ref{box:network-task-vocabulary} for the full supported vocabulary). 
% @Tony Guo： 把CONSTRAINT的定义也加上。
% 紫色的三个词，单独写三个紫色的对应在case下的含义SCOPE，CONSTRAINT，OPERATION
% 如果这个场景下没有特殊定义，就写“没有specified定义”
The \textit{Router} applies the same availability logic as in the literature workflow, directing \textit{Work} to Gephi only when the required graph state is not already available. 
Human- or Agent-initiated operations such as applying a layout, changing visual encodings, filtering, clicking a node, or brushing a region produce graph state that can later be returned through the shared Read-Back pipeline.

% The network adapter likewise defines supported scope attributes such as dataset, node, selection, subgraph, and community; constraint types for selections, filters, and historical compatibility; and operations such as inspect, compare, compute statistics, and summarize. The \textit{Task Resolver} instantiates only the subset needed for the current request, excluding incompatible dataset-bound state during historical reuse. In our implementation, the network workflow supports the following task attributes and operation vocabulary:

\begin{tcolorbox}[validation example,
  title={Network workflow: supported task vocabulary},
  label={box:network-task-vocabulary}]
\ttfamily\footnotesize
\{
\\\hspace*{1em}"intent": [
\\\hspace*{2em}"configure visualization",
\\\hspace*{2em}"inspect graph state",
\\\hspace*{2em}"analyze selection",
\\\hspace*{2em}"analyze structure",
\\\hspace*{2em}"compare graphs",
\\\hspace*{2em}"reuse configuration"
\\\hspace*{1em}],
\\\hspace*{1em}"scope": [
\\\hspace*{2em}"dataset",
\\\hspace*{2em}"node",
\\\hspace*{2em}"node\_set",
\\\hspace*{2em}"selection",
\\\hspace*{2em}"subgraph",
\\\hspace*{2em}"community"
\\\hspace*{1em}],
\\\hspace*{1em}"constraints": [
\\\hspace*{2em}"use\_current\_selection",
\\\hspace*{2em}"preserve\_current\_filters",
\\\hspace*{2em}"require\_graph\_properties",
\\\hspace*{2em}"reuse\_transferable\_state\_only",
\\\hspace*{2em}"require\_compatible\_dataset"
\\\hspace*{1em}],
\\\hspace*{1em}"operations": [
\\\hspace*{2em}"configure\_visualization",
\\\hspace*{2em}"filter",
\\\hspace*{2em}"retrieve\_selection",
\\\hspace*{2em}"inspect",
\\\hspace*{2em}"compute\_subgraph\_statistics",
\\\hspace*{2em}"analyze\_structure",
\\\hspace*{2em}"compare",
\\\hspace*{2em}"reuse\_configuration",
\\\hspace*{2em}"summarize"
\\\hspace*{1em}]
\}
\end{tcolorbox}

For example, a request to analyze the currently selected cluster may resolve to the following task specification:

\begin{tcolorbox}[validation example,
  title={Network workflow: instantiated task specification}]
\ttfamily\footnotesize
\{
\\\hspace*{1em}"intent": "analyze selection",
\\\hspace*{1em}"scope": \{
\\\hspace*{2em}"dataset": "Harvard citation network",
\\\hspace*{2em}"selection": "current brushed cluster"
\\\hspace*{1em}\},
\\\hspace*{1em}"constraints": \{
\\\hspace*{2em}"use\_current\_selection": true,
\\\hspace*{2em}"preserve\_current\_filters": true
\\\hspace*{1em}\},
\\\hspace*{1em}"operations": [
\\\hspace*{2em}"retrieve\_selection",
\\\hspace*{2em}"compute\_subgraph\_statistics",
\\\hspace*{2em}"summarize"
\\\hspace*{1em}]
\}
\end{tcolorbox}

\subsubsection{Read Back} % From Graph Activity to Semantic State
\label{subsubsec:bridgecli-network-capture}
% The \textit{adapter} maps supported interactions and graph state onto four representations: \readtag{INTERACTION}, \readtag{ARTIFACT STATE}, \readtag{INTERACTION EPISODE}, and \readtag{SEMANTIC OBSERVATION}.
% % The \textit{adapter} streams supported interactions and graph state through the general \readtag{INTERACTION}, \readtag{ARTIFACT STATE}, \readtag{INTERACTION EPISODE}, and \readtag{SEMANTIC OBSERVATION} representations. 
% Retained state can include visualization configuration, filters, selections, topology, node and edge attributes, and analytical results, while Gephi-specific events are mapped onto the same episode-boundary cues used elsewhere. 
% Semantic observations follow the same descriptive, explicit, and inferred distinction, with provenance linking each observation to the graph state and interaction from which it was derived.

The network \textit{adapter} maps Gephi activity onto the same shared \textit{Read Back} representations. \readtag{INTERACTION} uses an extensible vocabulary of graph-interaction families, including layout adjustment, visual-encoding changes, filtering, node selection, region brushing, and supported analytical operations. \readtag{ARTIFACT STATE} captures the corresponding visualization configuration, filters, selections, topology, node and edge attributes, and analytical results. As in the literature workflow, these records provide a structured interface to the shared processor while remaining responsive to the current graph session.

The same dynamic episode-construction mechanism is applied to network activity, but with graph-specific boundary cues and semantics. For example, applying ForceAtlas~2 and repeatedly adjusting its parameters may form a ``layout configuration'' \readtag{INTERACTION EPISODE}, whereas subsequent node selection and inspection may begin a separate episode. The resulting \readtag{SEMANTIC OBSERVATION} can then capture task-level analytical meaning, such as \textit{``The researcher is focusing on a densely connected cluster under the current filter,''} while retaining provenance links to the corresponding selection, filter state, topology, and interactions.

\subsubsection{Grounding} % Current and Historical Graph State
\label{subsubsec:bridgecli-network-grounding}
% Network observations are evaluated through the shared \groundtag{RELATION}, \groundtag{SELECTION}, and \groundtag{SUFFICIENCY} stages, with case-specific logic introduced only where graph semantics require it. 
% Selection checks ensure that required graph properties or user-selected regions are available, while compatibility constraints determine whether historical state can be reused across datasets. 
% Transferable configurations or procedures can be retained, whereas dataset-bound information such as node identities, coordinates, or prior selections is excluded when it cannot be meaningfully reused. For grounded analytical outputs, the same grounding trace records the selected node, subgraph, or graph state together with the derivation of reported results; when deterministic statistics are computed, the corresponding analysis code is retained alongside the explanation. Missing or incompatible state instead triggers another round of \textit{Work} in Gephi.

Network evidence uses the same grounding stages, with graph-specific constraints governing what state can become active. \groundtag{RELATION} evaluates retained observations against the current analytical request, while \groundtag{SELECTION} dynamically composes the relevant graph state from available selections, filters, topology, attributes, analytical results, and compatible historical state. For example, a request about ``this cluster'' may select the current brushed region together with its active filter and topology, while excluding a selection retained from an incompatible dataset.

\groundtag{SUFFICIENCY} applies the same shared outcomes but evaluates whether the graph state required by the current request is available and compatible. A node-inspection request is \textit{insufficient} when no current node selection can be resolved; a cross-dataset comparison may remain \textit{partial} until compatible state from both datasets is available. For grounded analytical outputs, the grounding trace records the selected node, subgraph, or graph state together with the derivation of reported results and, where applicable, the deterministic analysis code.

\section[User Study Materials]{User Study \revadd{Materials}}
\subsection[Participants]{\revadd{Participants}}
Participant demographics and background information are summarized in Table~\ref{tab:user_study_participants}.

\begin{table*}[htbp]
\centering
\setlength{\tabcolsep}{5pt}
\renewcommand{\arraystretch}{1.12}
\caption{Participant demographics for the formal user study. Pilot participants are excluded; formal-study participants are re-indexed as P1--P12. Research experience in HCI and Data Science/Visualization is reported in years.}
\label{tab:user_study_participants}
\begin{tabular}{llllll}
\toprule
\textbf{PID} & \textbf{Gender} & \textbf{Age} & \textbf{Role} & \textbf{Case} & \textbf{Research Experience} \\
\midrule
P1  & Female & 25 & Research staff & Literature Synthesis & 5 \\
P2  & Female & 28 & PhD student (year 3+) & Network Analysis & 3 \\
P3  & Female & 25 & PhD student (years 1--2) & Literature Synthesis & 6 \\
P4  & Male   & 24 & PhD student (years 1--2) & Literature Synthesis & 4 \\
P5  & Male   & 22 & PhD student (years 1--2) & Literature Synthesis & 6 \\
P6  & Male   & 27 & PhD student (year 3+) & Literature Synthesis & 6 \\
P7  & Male   & 23 & PhD student (years 1--2) & Literature Synthesis & 6 \\
P8  & Female & 30 & Postdoctoral researcher & Network Analysis & 8 \\
P9  & Female & 26 & PhD student (year 3+) & Literature Synthesis & 5 \\
P10 & Female & 27 & Postdoctoral researcher & Literature Synthesis & 10 \\
P11 & Male   & 29 & Postdoctoral researcher & Network Analysis & 10 \\
P12 & Male   & 34 & Assistant professor / junior faculty & Network Analysis & 14 \\
\bottomrule
\end{tabular}
\end{table*}

\subsection[Qualitative Analysis of the User Study]{\revisedbyyifang{AC.12, R1.3, R3.7}{Qualitative Analysis of the User Study}}
\label{app:formal-study-qualitative-analysis}

\revisedbyyifang{AC.12 R1.3, R3.7}{
% 1. how the study is conducted; what data are collected
In the user study, the interview questions were tailored to each participant's task and asked how the study workflow compared with their usual practice, what information carried over from the external application, and how the \textit{Agent} interpreted their actions (Table~\ref{tab:formal-study-prompts}). 
% 2. coding methods
We followed Braun and Clarke's approach to thematic analysis~\cite{braun2006using}.  
The first author served as the primary coder and coded the interview responses and the open-ended questionnaire responses from the user study. 
The first author generated the initial codes and consolidated them into a draft codebook organized by research question and interview topic. 
The co-authors then reviewed the draft codebook, and all authors refined the codes through repeated discussion until they reached agreement.
% 3. derive themes
We then used the final codebook to develop and refine the themes.
% The finalized codebook then guided the development and refinement of themes. 
We compared accounts within each topic, looking both for recurring experiences and for differences that qualified a broader finding. 
For example, participant P10 found that deciding what to mark in the \caseliteraturesynthesis task added to their workload during reading, yet those same markings were useful when checking the generated review. 
This distinction helped separate the effort of preparing annotations from the value of reusing them.
% The first author analyzed interview responses and open-ended questionnaire responses from the user study. 
% % 3. results (the final codebook structure) 
% The resulting codebook reflected this structure: responses were organized by research question and interview topic, with more specific codes capturing distinctions within each topic. 
% For example, under \textit{Read Back}, the first author distinguished information that helped participants continue their work from information they still needed; under \textit{interpretation and repair}, the codes distinguished how participants noticed a misunderstanding from how they corrected it. 
}

\begin{table*}[htbp]
\centering
\caption{\revaddbyyifang{Representative open-ended questions from the user study, paraphrased for brevity. Shared questions are grouped by the Grounding Loop step they address.}}
\label{tab:formal-study-prompts}
\setlength{\tabcolsep}{4pt}
\renewcommand{\arraystretch}{1.18}
\newcommand{\ScopeW}{.14\linewidth}
\newcommand{\TopicW}{.18\linewidth}
\newcommand{\PromptW}{\dimexpr\linewidth-\ScopeW-\TopicW-4\tabcolsep\relax}
\newcommand{\TaskW}{\dimexpr(\PromptW-2\tabcolsep)/2\relax}
\newcolumntype{M}[1]{>{\raggedright\arraybackslash}m{#1}}
\begin{tabular}{@{}M{\ScopeW}l@{}}
\toprule
\revadd{\textbf{Scope}} &
\begin{tabular}[c]{@{}M{\TopicW}l@{}}
  \revadd{\textbf{Topic}} &
  \begin{tabular}[c]{@{}M{\TaskW}M{\TaskW}@{}}
    \multicolumn{2}{@{}l@{}}{\revadd{\textbf{Representative prompt}}}\\
    \midrule
    \revadd{\textbf{Literature task}} & \revadd{\textbf{Network task}}
  \end{tabular}
\end{tabular}\\
\midrule
\revadd{Task-specific} &
\begin{tabular}[c]{@{}M{\TopicW}M{\TaskW}M{\TaskW}@{}}
  \revadd{Usual workflow}
    & \revadd{How do you turn a set of papers into a related-work draft?}
    & \revadd{How do you go from loading graph data to interpreting the results?}\\[3pt]
  \revadd{Workflow comparison}
    & \multicolumn{2}{M{\PromptW}@{}}{\revadd{What worked better or worse than in your usual workflow for this task?}}
\end{tabular}\\
\midrule
\revadd{Shared} &
\begin{tabular}[c]{@{}M{\TopicW}M{\PromptW}@{}}
  \revadd{Route}
    & \revadd{When the system asked for more information or suggested more work, what made that request necessary or unnecessary?}\\[3pt]
  \revadd{Work}
    & \revadd{How do you work across tools on a complex task, and where does conversational AI fit in?}\\[3pt]
  \revadd{Read Back}
    & \revadd{What information returned through Read Back helped you continue? What was missing?}\\[3pt]
  \revadd{Ground}
    & \revadd{If the \textit{Agent} misunderstood your actions, how did you notice and correct it?}
\end{tabular}\\
\bottomrule
\end{tabular}
\end{table*}

\subsection[Result Analysis: Traces of Actual Episodes]{\revaddbyyifang{Result Analysis: Traces of Actual Episodes}}
\label{app:interpretation-walkthroughs}

\revisedbyyifang{AC.1}{In addition to the systematic analysis in the main text, we attach example episodes traced from the recorded user study sessions. 
In each walkthrough, the unit of analysis is an \textit{interaction episode} (Sec.~\ref{subsubsec:shared-readback}): a locally coherent period of \textit{Work} represented by temporally or contextually related interaction records.
Tables~\ref{tab:ac1-literature} and~\ref{tab:ac1-network} trace how participant P7's paper citation decision shaped the generated review (\caseliteraturesynthesis) and how P12's graph visualization styling request led to a graph edit (\casenetworkanalysis), respectively.}

\subsubsection[\caseliteraturesynthesis]{\revaddbyyifang{\caseliteraturesynthesis}}
\revisedbyyifang{AC.1, R1.4, R2.2, R3.5}{Table~\ref{tab:ac1-literature} traces how a passage P7 highlighted in the paper-reading application Zotero~\cite{murimboh2012zotero} became part of a review of ``Exoskeleton Systems and Walking on Terrain and Lower-Limb'' (i.e., the title of the review output). 
P7 explicitly tagged the paper P004 for citation and highlighted a sentence, but did not specify what claim it should support. 
The \textit{Agent} classified P004 as contextual rather than direct evidence, proposing to use it as background on terrain-interaction modeling.
% The agent proposed using this highlighted passage as research background on terrain modeling rather than as evidence about human gait. 
P7 confirmed that placement by approving the \textit{Agent}'s proposed outline. 
The section cited the paper for the experimental evaluation across foot shapes and gait speeds described in the highlighted sentence.
% The resulting modeling subsection cited page~2 of this paper for the two features named in the highlight: foot shape and gait speed.
}

\subsubsection[\casenetworkanalysis]{\revaddbyyifang{\casenetworkanalysis}}
\revisedbyyifang{AC.1, R1.4, R2.3, R3.5}{Table~\ref{tab:ac1-network} traces a graph coloring request in P12's visual exploration of the University~A network in the application Gephi. 
P12 explicitly asked the \textit{Agent} to color nodes by their \texttt{semantic\_group} attribute.
% P12 explicitly asked the agent to color nodes by ``semantic groups''. 
The \textit{Agent} interpreted this as a request for instructions: its reply included the instruction ``6. Click Apply,'' and the graph remained unchanged. 
When P12 repeated the request without changing the field, the \textit{Agent} applied the coloring. 
The saved graph showed that all 4,397 nodes matched the twelve-color group mapping. 
P12 then clicked a node, and the \textit{Agent} used the new coloring to identify it as belonging to the \textit{Physical Sciences} topic and report its displayed color.}

\subsection[Result Analysis: Correctness Checks and Validation Examples]{\revadd{Result Analysis: Correctness Checks and Validation Examples}}
\label{app:results-additional-checks}

\revisedbyyifang{AC.2, R2.3, R3.4}{
We conducted additional analyses to assess the correctness of the outputs generated during our user study.

First, we describe the scope of the additional checks we ran on the user study data for the two workflows.
% 1. score (8 users)
In the \caseliteraturesynthesis task, all eight participants rated the related-work paragraph they received in each condition on seven dimensions. 
\emph{Topic Relevance} asked whether the paragraph addressed the research topic and direction the participant intended to explore. \emph{Information Accuracy} asked whether it accurately reflected the information and evidence they had provided. \emph{Consistency with Judgments} asked whether it reflected their decisions, including how they annotated and organized the papers and which papers they chose to include or exclude. 
\emph{Theme and Evidence Coverage} asked whether the paragraph covered the important themes and evidence in the papers the participant worked with, and \emph{Comprehensiveness} asked whether it was comprehensive given the paper list and the additional information the participant provided. 
The former concerns whether the main points of the papers appear in the paragraph, and the latter concerns whether the paragraph accounts for all the material the participant provided. 
\emph{Coherent Organization} asked whether the paragraph was clearly and coherently organized, and \emph{Helpfulness for Framing} asked whether it helped the participant develop their related work and frame their research. 
Table~\ref{tab:literature-paired-output-ratings} reports their paired ratings on all seven dimensions.

% 2. log analysis (4 users)
We also analyzed the reviews generated in the four \caseliteraturesynthesis{} sessions for which logs were available. 
Interaction records were available for four participants (P3, P4, P5, and P7), which allowed us to trace how particular annotations and citation decisions were reflected in the generated text. 
% Log analysis was not part of our original study design, so we did not ask participants to return their local logs or generated outputs after the session. 
% Records for the other four participants were therefore not retained.
For each session, we checked how many of the distinct papers listed in the final outline were cited in the body of the generated review (Table~\ref{tab:literature-output-checks}). 
For example, P3 initially marked eight papers for citation but accepted the \textit{Agent}'s proposed outline, which listed three of them; the review cited all three, so citation coverage was 3/3. 
% We separately checked the paper and page for each citation link and compared each substantive sentence with its source evidence .
The four reviews cited 18 of the 19 papers listed in the final outlines.
% The text contained 80 citation links, each attaching a paper and a page number to a sentence. We checked whether each link pointed to the correct paper and the correct page, and 77 of the 80 passed.
% and 77 of the 80 citation links passed the paper-and-page check. 
% Next, we manually compared each of the 46 substantive sentences in the four reviews with the relevant passages in the cited papers and assigned one label per sentence.
% A sentence was labeled \emph{supported} if every substantive claim could be supported by those passages, whether quoted or paraphrased.
% It was labeled an \emph{inference beyond the evidence} if at least one claim went beyond what the passages established but none conflicted with them.
% It was labeled a \emph{contradiction} if any substantive claim conflicted with a finding in the source, even when the rest of the sentence was accurate.
% Of the 46 sentences, 31 were labeled \emph{supported}, 14 \emph{inference beyond the evidence}, and one \emph{contradiction} (Table~\ref{tab:literature-output-checks}).}

We then examined all 46 sentences in the four related-work drafts, excluding headings and reference lists. Each sentence made at least one substantive claim about what a study did or found, how studies compared, or what their findings might imply. We manually checked each claim against the source papers and assigned one label per sentence.
A sentence was \emph{supported} if the sources substantiated all its claims. 
For example, P3's draft reported that GENFIG1's automated judge ``assigns a numeric score from 0 to 10 with a brief justification,'' as described in the source. 
An \emph{inference beyond the evidence} added an interpretation that the sources neither established nor contradicted. P7's draft drew an implication for ``how assistive devices might be designed to target specific phases of sand walking'' from a study that measured gait but did not test an assistive device. 
A sentence was a \emph{contradiction} if any claim materially conflicted with its source. P4's draft characterized LIDA's goal enumeration as ``a fixed upstream task rather than a user-driven, iterative activity,'' although the paper explicitly allows users to specify their own goals.
Of the 46 sentences, 31 were supported, 14 contained an inference beyond the evidence, and one contradicted its source (Table~\ref{tab:literature-output-checks}). We report inferences separately because a study can motivate an implication without verifying it.}

\begin{table*}[htbp]
\centering
\small
\setlength{\tabcolsep}{4pt}
\caption{\revaddbyyifang{Ratings of the generated related-work paragraph by the eight participants in the \caseliteraturesynthesis task. Each item was rated on a seven-point scale under both conditions (Baseline vs. \toolname{}). The bottom row gives the condition means.}}
\label{tab:literature-paired-output-ratings}
\begin{tabular}{@{}l*{7}{c}@{}}
\toprule
\revaddbyyifang{Participant}
& \shortstack{\revaddbyyifang{Topic}\\\revaddbyyifang{Relevance}}
& \shortstack{\revaddbyyifang{Information}\\\revaddbyyifang{Accuracy}}
& \shortstack{\revaddbyyifang{Theme/Evidence}\\\revaddbyyifang{Coverage}}
& \shortstack{\revaddbyyifang{Consistency}\\\revaddbyyifang{with Judgments}}
& \shortstack{\revaddbyyifang{Coherent}\\\revaddbyyifang{Organization}}
& \revaddbyyifang{Comprehensiveness}
& \shortstack{\revaddbyyifang{Helpful}\\\revaddbyyifang{for Framing}} \\
\midrule
\revaddbyyifang{P1}  & \revaddbyyifang{6 / 6} & \revaddbyyifang{5 / 6} & \revaddbyyifang{5 / 5} & \revaddbyyifang{4 / 5} & \revaddbyyifang{5 / 5} & \revaddbyyifang{5 / 6} & \revaddbyyifang{5 / 5} \\
\revaddbyyifang{P3}  & \revaddbyyifang{2 / 7} & \revaddbyyifang{5 / 7} & \revaddbyyifang{2 / 7} & \revaddbyyifang{2 / 7} & \revaddbyyifang{5 / 7} & \revaddbyyifang{5 / 7} & \revaddbyyifang{3 / 7} \\
\revaddbyyifang{P4}  & \revaddbyyifang{5 / 6} & \revaddbyyifang{6 / 5} & \revaddbyyifang{6 / 4} & \revaddbyyifang{6 / 6} & \revaddbyyifang{6 / 5} & \revaddbyyifang{3 / 5} & \revaddbyyifang{3 / 6} \\
\revaddbyyifang{P5}  & \revaddbyyifang{6 / 5} & \revaddbyyifang{6 / 7} & \revaddbyyifang{6 / 7} & \revaddbyyifang{6 / 6} & \revaddbyyifang{6 / 7} & \revaddbyyifang{6 / 6} & \revaddbyyifang{6 / 6} \\
\revaddbyyifang{P6}  & \revaddbyyifang{5 / 5} & \revaddbyyifang{5 / 6} & \revaddbyyifang{3 / 6} & \revaddbyyifang{5 / 6} & \revaddbyyifang{6 / 6} & \revaddbyyifang{3 / 6} & \revaddbyyifang{5 / 5} \\
\revaddbyyifang{P7}  & \revaddbyyifang{6 / 7} & \revaddbyyifang{2 / 7} & \revaddbyyifang{5 / 7} & \revaddbyyifang{2 / 7} & \revaddbyyifang{1 / 7} & \revaddbyyifang{1 / 7} & \revaddbyyifang{1 / 7} \\
\revaddbyyifang{P9}  & \revaddbyyifang{4 / 7} & \revaddbyyifang{5 / 6} & \revaddbyyifang{4 / 6} & \revaddbyyifang{4 / 6} & \revaddbyyifang{3 / 7} & \revaddbyyifang{5 / 6} & \revaddbyyifang{4 / 6} \\
\revaddbyyifang{P10} & \revaddbyyifang{4 / 4} & \revaddbyyifang{6 / 6} & \revaddbyyifang{5 / 5} & \revaddbyyifang{5 / 5} & \revaddbyyifang{3 / 5} & \revaddbyyifang{5 / 6} & \revaddbyyifang{3 / 4} \\
\midrule
\revaddbyyifang{Mean}
& \revaddbyyifang{4.75 / 5.88}
& \revaddbyyifang{5.00 / 6.25}
& \revaddbyyifang{4.50 / 5.88}
& \revaddbyyifang{4.25 / 6.00}
& \revaddbyyifang{4.38 / 6.12}
& \revaddbyyifang{4.12 / 6.12}
& \revaddbyyifang{3.75 / 5.75} \\
\bottomrule
\end{tabular}
\end{table*}

\begin{table*}[htbp]
\centering\small
\caption{\revaddbyyifang{Retrospective checks of the \caseliteraturesynthesis{} outputs generated for four participants. Each cell gives the number of papers or sentences that meet the row description, out of the total number examined. The ``Overall'' column sums the counts across the four reviews.}}
\label{tab:literature-output-checks}
\begin{tabularx}{\linewidth}{@{}>{\raggedright\arraybackslash\leavevmode}Xrrrrr@{}}
\toprule
\revaddbyyifang{\textbf{Measure}}
 & \revaddbyyifang{\textbf{P3}}
 & \revaddbyyifang{\textbf{P4}}
 & \revaddbyyifang{\textbf{P5}}
 & \revaddbyyifang{\textbf{P7}}
 & \revaddbyyifang{\textbf{Overall}}\\
\midrule[0.8pt]
\revaddbyyifang{
    Papers from the final outline that the generated review cites
    % Papers in the final outline cited in the review
}
 & \revaddbyyifang{3/3} & \revaddbyyifang{3/3} & \revaddbyyifang{7/7} & \revaddbyyifang{5/6} & \revaddbyyifang{18/19}\\
\addlinespace
% \revadd{Citation links passing the paper-and-page check}
%  & \revadd{21/21} & \revadd{11/12} & \revadd{36/37} & \revadd{9/10} & \revadd{77/80}\\
\midrule
\revaddbyyifang{Sentences supported in substance by the source}
 & \revaddbyyifang{7/11} & \revaddbyyifang{6/8} & \revaddbyyifang{10/17} & \revaddbyyifang{8/10} & \revaddbyyifang{31/46}\\
\revaddbyyifang{Sentences extending the source finding through inference}
 & \revaddbyyifang{4/11} & \revaddbyyifang{1/8} & \revaddbyyifang{7/17} & \revaddbyyifang{2/10} & \revaddbyyifang{14/46}\\
\revaddbyyifang{Sentences reporting a materially different finding from the source}
 & \revaddbyyifang{0/11} & \revaddbyyifang{1/8} & \revaddbyyifang{0/17} & \revaddbyyifang{0/10} & \revaddbyyifang{1/46}\\
\bottomrule
\end{tabularx}
\par\smallskip
\begin{minipage}{\linewidth}\footnotesize
% \revadd{
%     A citation link is a paper--page reference attached to a sentence. 
%     The citation check concerns the reference; the sentence check concerns the meaning of the prose. Each of the 46 substantive sentences appears in exactly one of the last three rows.
% }
\end{minipage}
\end{table*}

\revisedbyyifang{AC.2, R2.3, R3.4}{
In the \casenetworkanalysis task, interaction records were available for all four participants. 
We first define the unit of our correctness check, which we call a \emph{graph request}: a single request from a participant for the \textit{Agent} either to change the graph (\ie, an edit) or to answer a question about it (\ie, an analytical answer). 
Each \textit{graph request} has one outcome that can be checked as correct or incorrect against the graph in Gephi. 
For example, asking the \textit{Agent} to color nodes by semantic groups was one \emph{graph request} (a change to the graph); asking it to summarize additional statistics for a visual cluster the participant had brushed in Gephi was another (a question about the graph). 
For edits, we checked whether the requested change was applied to the graph. 
For analytical answers, we checked whether the reported values or labels described the selected nodes. 
% We recorded tasks that produced neither an edit nor an answer separately and excluded them from the output assessment.
% When a task produced an output but the graph record was insufficient to verify it independently, we marked the output as unverified. 
We counted each \emph{graph request} once and treated clarifications and retries as part of the same request. 
We used GPT-6.2 Astra as an LLM judge to assist with verification. The model compared each final edit or answer with the participant's request and, for numerical answers, recomputed values from the available graph data. The first author then checked these comparisons and calculations against the graph records and assigned the final labels. The LLM's judgments agreed with the first author's final labels for all 20 outputs.
% When the graph record was insufficient for independent verification, the output remained in the denominator, but ``no mismatch identified'' did not mean that the output had been verified as correct.
% % results: 
% Across the four participants' sessions, we identified 22 \emph{graph requests}. 
% Twenty produced an outcome. 
% The remaining two did not, because the participant made invalid requests: one asked to color nodes by an attribute that did not exist in the dataset, and the other followed a brush action that failed to select a visual cluster successfully.
% We therefore excluded these two from the correctness check, which covers the other 20.
Table~\ref{tab:network-output-checks} reports the evaluation results by participant. 
% Of the 22 tasks examined, 20 produced a graph edit or an analytical answer and were included in the output assessment. 
% We checked whether the edit made the requested change to the intended network or the answer reported the requested information about the intended node, selection, or network. 
}

% % example 
% \revised{AC.2, R3.3}{\textit{Distinguishing selection density from whole-graph density.} One of the mismatches in Table~\ref{tab:network-output-checks} concerned an answer about P12's brushed selection of 542 nodes.}

% \begin{tcolorbox}[
%     validation example,
%     title={\revadd{Selection density reported as whole-graph density}}
%     ]
% \revadd{\textbf{Agent answer.} The agent reported 0.0097 as the density of the whole graph.}\par\smallskip

% \revadd{\textbf{Independent check.} We recomputed directed density from the original Harvard graph, counting each distinct ordered pair of nodes once and excluding self-loops.}\par\smallskip
% \revadd{\texttt{pairs = \{(e["source"], e["target"]) for e in edges}}\par
% \revadd{\texttt{\hspace*{2em}if e["source"] != e["target"]\}}}\par
% \revadd{\texttt{n = len(nodes)}}\par
% \revadd{\texttt{print(n, len(pairs), round(len(pairs) / (n * (n - 1)), 5))}}\par
% \revadd{\texttt{\# 4397 22700 0.00117}}\par\smallskip

% \revadd{\textbf{Result.} The whole-graph density was 0.00117. The value 0.0097 appeared in the statistics for P12's selection; the error was attributing it to the whole graph.}
% \end{tcolorbox}

% \revadd{In a separate node-level check, the agent reported a degree of 118 and weighted connectivity of 34.70 for node \texttt{B01L3/502784}; recomputation from the edge records gave 118 and 34.703481, respectively. This verifies the values for that node, not whether it was the node P12 intended to inspect.}

\begin{table}[htbp]
\centering
\small
\caption{\revaddbyyifang{
Correctness check of \emph{graph requests} in the \casenetworkanalysis{} task, by participant. 
Percentages are based on the 20 requests that produced an outcome. 
% ``No mismatch identified'' means that we found no error, not that every outcome was independently verified.
% Network Analysis tasks by participant. Two tasks produced no edit or analytical answer because of input errors: one participant specified a field that could not be used to color nodes, and another did not provide a valid graph selection. Percentages are based on the 20 tasks that produced an output.
}}
\label{tab:network-output-checks}
\begin{tabular}{@{}lrrrr@{}}
\toprule
\revaddbyyifang{Participant} & \revaddbyyifang{\shortstack{Graph requests\\examined}} & \revaddbyyifang{\shortstack{Returned\\outputs}} & \revaddbyyifang{Correct} & \revaddbyyifang{Incorrect} \\
% \revadd{No mismatch identified} & \revadd{Mismatch identified} \\
\midrule
\revaddbyyifang{P2}  & \revaddbyyifang{5}  & \revaddbyyifang{5}  & \revaddbyyifang{5}  & \revaddbyyifang{0} \\
\revaddbyyifang{P8}  & \revaddbyyifang{5}  & \revaddbyyifang{5}  & \revaddbyyifang{5}  & \revaddbyyifang{0} \\
\revaddbyyifang{P11} & \revaddbyyifang{6}  & \revaddbyyifang{5}  & \revaddbyyifang{3}  & \revaddbyyifang{2} \\
\revaddbyyifang{P12} & \revaddbyyifang{6}  & \revaddbyyifang{5}  & \revaddbyyifang{3}  & \revaddbyyifang{2} \\
\midrule
\revaddbyyifang{\textbf{Total}} & \revaddbyyifang{\textbf{22}} & \revaddbyyifang{\textbf{20}} & \revaddbyyifang{\textbf{16 (80\%)}} & \revaddbyyifang{\textbf{4 (20\%)}} \\
\bottomrule
\end{tabular}
\end{table}

\revisedbyyifang{AC.2, R2.3}{Second, we provide examples in \caseliteraturesynthesis to illustrate how \textit{schema validation} and a separate evidence audit work between the \textit{Read Back} and \textit{Ground} steps (Sec.~\ref{subsec:bridgecli-implementation}). 
V1 is the \textit{Agent}'s initial draft. V2 is its revision based on feedback from schema validation in the first example and the evidence audit in the second. 
The source material (\eg, interaction logs) remains unchanged during the revisions. 
}
% V2 is the agent's revision after receiving feedback on the same source material. 

\begin{itemize}
    % example 1
    \item \revisedbyyifang{AC.2, R2.3}{\textit{Validating whether a synthesis preserves required claims.}
    Schema validation checks the generated paragraph against what the user highlighted, annotated, or tagged in the paper-reading application. 
    It flags required citations, qualifications, and counterevidence that the paragraph omits or misuses, to keep the paragraph consistent with the user's explicit marks.
    }
    \tcbset{validation example/.style={
      breakable, colback=gray!3, colframe=black!35,
      colbacktitle=gray!10, coltitle=black,
      boxrule=0.5pt, arc=2pt,
      left=6pt, right=6pt, top=5pt, bottom=5pt,
      fonttitle=\small\bfseries, fontupper=\small
    }}

    \begin{tcolorbox}[validation example,
        coltext=CHIRevisionByYifang,
        coltitle=CHIRevisionByYifang,
        title={\revaddbyyifang{Detecting a missing claim}},
      ]
        \textbf{Approved plan.} The plan generated by the \textit{Agent}  before synthesis required both a finding (from a generated claim \texttt{C001: ``a persistent overview reduced target-search time''}) and its qualification (\texttt{C002: ``the benefit was observed on large displays but not on small ones''}). \par\smallskip
        \textbf{V1 output.} It reported the finding without referencing \texttt{C002}.\par\smallskip
        \textbf{Schema validation results for V1.} 
        % \revadd{\textbf{Prose validator.} 
        \texttt{``Approved claims omitted from prose: C002.''}\par\smallskip
        \textbf{V2 output.} The \textit{Agent} retained the finding and added the missing qualification: \texttt{``the advantage conferred by the persistent overview was observed on large displays but failed to emerge on small displays.''} \par\smallskip
        \textbf{Schema validation results for V2.} The revised draft passed the second round of validation.
    \end{tcolorbox}

    % \begin{tcolorbox}[
    %     validation example,
    %     % coltext=CHIRevisionByYifang,
    %     % coltitle=CHIRevisionByYifang,
    %     title={\revadd{Counterevidence presented as agreement}}
    %     ]
    % \textbf{Source evidence.} Ranking cues shortened search time for familiar items in one study but lengthened it for unfamiliar items in the other. The evidence packet marked the second passage as counterevidence.\par\smallskip
    % \textbf{V1 output (claim).} \texttt{``Both studies found that ranking cues shortened search time, whether the items were familiar or unfamiliar.''}\par\smallskip
    % \textbf{Schema validation results of V1.} 
    % % \revadd{\textbf{Claim-plan validator.}} 
    % \texttt{``C001: contradictory evidence is being used as positive support.''} \par\smallskip
    % \textbf{V2 output (claim).} \texttt{``...Ranking cues shortened search time for familiar items but lengthened it for unfamiliar items...''}\par\smallskip
    % \textbf{Schema validation results of V2.} The revised plan passed with the same claim ID and evidence links. What changed was the claim itself: it now contrasted the two findings rather than treating them as agreement. 
    % The validator used the existing counterevidence label; it did not infer that label from the passages.
    % \end{tcolorbox}

    % example 2
    \item \revisedbyyifang{AC.2, R2.3}{\textit{Validating whether a sentence accurately represents the evidence.} In this example, the sentence passes the structural check because it cites the correct claim, while a separate model-based audit catches the error by comparing the wording with the source passage.
    % The next example distinguishes the structural prose check from a separate model-based audit of the sentence against its source.
    }
    \begin{tcolorbox}[
        validation example,
        coltext=CHIRevisionByYifang,
        coltitle=CHIRevisionByYifang,
        title={\revaddbyyifang{Detecting a misused and inaccurate claim}}
        ]
        \textbf{Source evidence from user interactions.} Nine of twelve analysts interviewed preferred linked views to separate views. The study did not measure task accuracy. The user added the following note to the PDF: \texttt{``Cite as preference evidence only; do not report an accuracy improvement.''}\par\smallskip
        \textbf{V1 output.} \texttt{``Nine of twelve analysts completed their tasks more accurately with linked views than with separate views.''} The sentence referenced the approved claim, \texttt{C001}, and passed the structural prose check.\par\smallskip
        \textbf{Evidence audit results for V1.} \texttt{``...The sentence must not assert accuracy gains...''}\par\smallskip
        \textbf{V2 output.} \texttt{``Nine of twelve analysts interviewed expressed a preference for linked views over separate views when working with their data.''}\par\smallskip
        % The claim ID and count were unchanged. 
        \textbf{Evidence audit results for V2.} The revised sentence matched the user's note: the interviews showed a preference, not a performance difference.
        V2 passed the structural check, and the repeated evidence audit found no issues.
    \end{tcolorbox}
\end{itemize}

\subsection[Result Analysis: Paired Usability Scores and Task Operations for \casenetworkanalysis]{\revaddbyyifang{Result Analysis: Paired Usability Scores and Task Operations for \casenetworkanalysis}}\label{app:network-paired-sus}

\revisedbyyifang{AC.13, R2.3}{Table~\ref{tab:network-paired-sus} reports paired System Usability Scale (SUS) scores for the four network-analysis participants. Two participants used \toolname{} first and two used the Baseline first. The columns identify conditions, not the presentation order. All four rated \toolname{} higher, with within-participant differences ranging from 12.5 to 65.0 SUS points.}

\begin{table}[htbp]
\centering
\caption{\revaddbyyifang{Paired SUS scores for \casenetworkanalysis (0--100). Change is the participant's score for \toolname{} minus their Baseline score, in SUS points.}}\label{tab:network-paired-sus}
\begin{tabular}{lrrr}
\toprule
\revaddbyyifang{Participant} & \revaddbyyifang{Baseline} & \revaddbyyifang{\toolname{}} & \revaddbyyifang{Change} \\
\midrule
\revaddbyyifang{P2} & \revaddbyyifang{30.0} & \revaddbyyifang{95.0} & \revaddbyyifang{$+65.0$} \\
\revaddbyyifang{P8} & \revaddbyyifang{87.5} & \revaddbyyifang{100.0} & \revaddbyyifang{$+12.5$} \\
\revaddbyyifang{P11} & \revaddbyyifang{25.0} & \revaddbyyifang{70.0} & \revaddbyyifang{$+45.0$} \\
\revaddbyyifang{P12} & \revaddbyyifang{47.5} & \revaddbyyifang{82.5} & \revaddbyyifang{$+35.0$} \\
\midrule
\revaddbyyifang{Mean} & \revaddbyyifang{47.50} & \revaddbyyifang{86.88} & \revaddbyyifang{$+39.38$} \\
\bottomrule
\end{tabular}
\end{table}

\revised{AC.13, R2.3}{\textit{Operations for a common network-analysis task.} Consider the task of selecting a region in Gephi, asking the \textit{Agent} to characterize it, and then comparing it with another selection. In both conditions, participants chose the regions and decided what to compare. In the Baseline, they could use their own coding agent alongside Gephi, with the same underlying model as \toolname{}. Without the Read Back integration, participants had to coordinate the two tools themselves: for the \textit{Agent} to analyze the first region, they had to make the relevant graph data available to it; to compare that region with a second one, they also had to indicate which nodes comprised the new selection. None of the four participants completed the requested comparison within the allotted time in the Baseline. In \toolname{}, participants could refer directly to the current selection because Read Back supplied the selected nodes and available graph state. A follow-up could likewise refer to a new selection without requiring participants to identify its nodes again. This difference concerns how the \textit{Agent} identified the regions under discussion; knowing which nodes were selected did not, by itself, establish what the participant wanted to learn about them.}

\subsection[Initial Comparison with a Simple State-Sharing Baseline]{\revisedbyyifang{AC.3, R3.2, R3.3, AC.8}{Initial Comparison with a Simple State-Sharing Baseline}}
\label{app:state-sharing-comparison}

\revisedbyyifang{}{We compared \toolname{} with a new baseline that provides state transfer only: the \textit{Agent} directly receives the raw interactions and artifact states (e.g., annotations, selections, and configuration history), without the inferred episodes and semantic observations. 
% The \toolname{} condition received the output of \textit{Ground}, computed from those records with the current implementation (Section~5.4). 
Within each workflow, both conditions used the same model (Claude Sonnet 4.6, temperature 0), system instruction, request, and output format.}
\revised{}{We ran each task under each condition ten times to assess the consistency of the results.}
% each ran once per case and was scored automatically

\revisedbyyifang{}{\caseliteraturesynthesis. 
We constructed a review of seven published studies of AI-assisted decision making. 
Across these papers, the reader had highlighted 17 passages, each reporting a subjective outcome (such as trust or confidence), an accuracy outcome, or both.
For each study, the reader chose one passage to retain for the subjective claim and one for the accuracy claim, and made and revised these choices over three rounds, recording 48 decisions in total. 
The reader then asked the \textit{Agent} to list every study whose retained passages report a subjective gain but no accuracy gain, citing the page of each passage, to support the related-work claim that AI support can raise users' trust or confidence without improving their accuracy. Four studies qualify: Alufaisan et al., Bansal et al., Liu et al., and Poursabzi-Sangdeh et al. 
An output was fully correct if it listed all and only these studies, with the correct pages.
The state-sharing baseline condition received the paper library and the full interaction history.
% the decision-index condition also received the reader's latest decisions; 
The \toolname{} condition received the evidence package that \toolname{} computes from the same library and history, with no other input; the package contains the same 17 highlighted passages with their text and pages and, in place of the raw history, the passage the reader currently retains for each claim. Neither condition received the full text of the papers.
Table~\ref{tab:state-sharing-literature} shows the results. 
In all ten runs with \toolname{}, the \textit{Agent} listed exactly the four qualifying studies.
In all ten runs with state sharing, the \textit{Agent} listed Alufaisan et al.\ and Bansal et al.\ but omitted Liu et al.\ and Poursabzi-Sangdeh et al.
In each of these two studies, the reader had moved one claim to another passage and then back; the \textit{Agent} applied the reader's decisions on one passage or claim to another, concluded that no passage was retained for that claim, and omitted the study.} 

\begin{table}[htbp]
\centering
\caption{\revisedbyyifang{}{
Comparison of \toolname{} and the state-sharing baseline on the \caseliteraturesynthesis{} task. 
Each output is scored on two independent criteria for study selection. 
\textit{All qualifying studies listed}: the output includes all four qualifying studies, whether or not it also lists others. 
\textit{No extra studies listed}: the output includes no non-qualifying study, whether or not any qualifying study is missing. 
\textit{Fully correct output}: the output meets both criteria, i.e., it lists exactly the four qualifying studies and cites the correct pages. 
Each cell shows the number of runs (out of ten) in which the output met that criterion.
% \textit{Fully correct output}: the output listed the four qualifying studies, each with the correct pages, and no other study. 
% \textit{All qualifying studies listed}: every qualifying study is cited in the output. 
% \textit{No extra studies listed}: every study in the output qualifies. Each column shows in how many of the ten runs the output met that criterion.
}}
\label{tab:state-sharing-literature}
\begin{tabular}{@{}lccc@{}}
\toprule
\revadd{Condition} & \revadd{\shortstack{Fully correct\\output}} & \revadd{\shortstack{All qualifying\\studies listed}} & \revadd{\shortstack{No extra\\studies listed}} \\
\midrule
\revadd{State sharing} & \revadd{0/10}  & \revadd{0/10}  & \revadd{10/10} \\
\revadd{\toolname{}}   & \revadd{10/10} & \revadd{10/10} & \revadd{10/10} \\
\bottomrule
\end{tabular}
\end{table}

\begin{table*}[htbp]
\centering
\caption{\revisedbyyifang{}{
Results on the \casenetworkanalysis{} session. 
% Each column shows in how many of the ten runs that part of the plan was correct.
Each plan is scored on four parts. 
\textit{Layout algorithm}: the plan selects ForceAtlas~2, the algorithm whose run produced the current node positions. 
\textit{Layout marked to be run}: the plan specifies running ForceAtlas~2 on the second network, rather than only configuring it. 
\textit{Layout settings}: the plan uses the ForceAtlas~2 settings in effect at the time of that run, not the settings edited afterwards or those of another layout. 
\textit{Color encoding}: the plan assigns each of the 12 categories the color it has in the researcher's palette, with no category omitted or assigned a different color. 
\textit{Fully correct plan}: all four parts are correct. 
Each cell shows the number of runs, out of ten, in which that part was correct.
}}
\label{tab:state-sharing-network}
\begin{tabular}{@{}lccccc@{}}
\toprule
& & \multicolumn{4}{c}{\revadd{Part of the plan correct}} \\
\cmidrule(l){3-6}
\revadd{Condition} & \revadd{\shortstack{Fully correct\\plan}} & \revadd{\shortstack{Layout\\algorithm}} & \revadd{\shortstack{Layout marked\\to be run}} & \revadd{\shortstack{Layout settings}} & \revadd{\shortstack{Color encoding}} \\
\midrule
\revadd{State sharing} & \revadd{0/10} & \revadd{0/10} & \revadd{0/10} & \revadd{0/10} & \revadd{10/10} \\
\revadd{\toolname{}}   & \revadd{10/10} & \revadd{10/10} & \revadd{10/10} & \revadd{10/10} & \revadd{10/10} \\
\bottomrule
\end{tabular}
\end{table*}

\revisedbyyifang{}{\casenetworkanalysis. We constructed a Gephi session on one university's network. The researcher first ran ForceAtlas~2, a force-directed layout that positions nodes by simulating attraction along edges and repulsion between nodes, to produce the current node positions. They then colored the nodes by a 12-category attribute using their own palette. Afterward, they adjusted ForceAtlas~2's settings without running it again and opened Yifan Hu, another force-directed layout in Gephi, which they had run earlier but did not run again. As a result, the final workspace displayed a layout and settings that had not produced the current graph. The researcher then asked the \textit{Agent} to apply the same layout and coloring to a second university's network. A correct plan reruns ForceAtlas~2 with the settings from the run that produced the graph and copies the colors of all 12 categories. 
The state-sharing condition received the Gephi event log, the final workspace configuration, and the CLI command history, whereas the \toolname{} condition received its configuration context, which \toolname{} computes from the same records: the layout run that moved the nodes, with the algorithm and the settings at the time of that run; the layout that was configured but not run; and the color mapping that was applied and verified.
Table~\ref{tab:state-sharing-network} shows the results. In all ten runs with state sharing, the \textit{Agent} correctly identified ForceAtlas~2 as the last layout that had been run, but it transferred Yifan Hu, the algorithm left open in the panel, with Yifan Hu's settings.}

\begin{table*}[tp]
\caption{\revised{AC.1}{Literature Synthesis episode: from a highlighted passage to its reuse in the generated review.}}
\label{tab:ac1-literature}
{\renewcommand{\arraystretch}{1.35}%
\begin{tabularx}{\linewidth}{
    >{\hsize=0.8\hsize\raggedright\arraybackslash\small\leavevmode}X
    >{\hsize=1.2\hsize\raggedright\arraybackslash\small\leavevmode}X
    >{\raggedright\arraybackslash\small\leavevmode}p{0.12\linewidth}
}
% \begin{tabularx}{\linewidth}{>{\raggedright\arraybackslash\small\leavevmode}X >{\raggedright\arraybackslash\small\leavevmode}X >{\raggedright\arraybackslash\small\leavevmode}p{0.15\linewidth}}
\toprule
\multicolumn{3}{l}{\small\revised{}{\textbf{Participant:} [P7]\quad\textbf{Output:} \texttt{G-7cd3313ff87b}\quad\textbf{User Input:} write a related work on exoskeletons and walking on terrain}}\\
\midrule
\revised{}{\textbf{Raw log} (file, lines: what happened)} & \revised{}{\textbf{Highlights}} & \revised{}{\textbf{Step}}\\
\midrule
\revised{}{\texttt{interaction-events.jsonl}, lines 129--139: the participant opened a paper in Zotero (P004, the identifier assigned by \toolname{}), viewed PDF pages 1--2, and highlighted one sentence on page~2.\newline
\texttt{interaction-events.jsonl}, line 222; chat turn~8: the participant typed \texttt{/literature-mark P004 cite} to mark P004 for citation.}
&
\revised{}{\emph{The participant highlighted a sentence in Zotero} (P004, page~2): ``\ldots the new enhanced RFT method for bipedal robotic locomotion on granular terrains and experimental evaluation considering foot shape and gait speed variations.''\newline
\emph{The participant selected a command in the conversational interface:} \texttt{/literature-mark P004 cite}}
&
\revised{}{\textbf{(a)}~Application activity (by the user)}\\
\midrule
\revised{}{\texttt{semantic-readback.json}: three observations about P004, derived from the highlight (line 139), the citation command (line 222), and the evidence assessment (line 229).\newline
\texttt{interaction-events.jsonl}, line 229: the \textit{Agent} assessed how P004 supports the review and classified it as \emph{contextual} evidence (confidence 0.74).\newline
Chat turn~12: the \textit{Agent} showed the \emph{Paper Evidence Review}, which lists each cited paper's evidence category and the reason for that classification. Of the six papers selected for citation, five were \emph{direct} evidence and one (P004) was \emph{contextual}.}
&
\revised{}{
\textit{Agent}\emph{'s interpretation:}\newline
\textbf{Descriptive} (LO-0013-D): ``Highlighted a passage on page 2 of P004.''\newline
\textbf{Explicit} (LO-0025-E): ``The reader marked P004 for citation.''\newline
\textbf{Inferred} (LO-0031-I): ``P004 is contextual evidence for a review on exoskeletons and walking on terrain.'' Reason: ``\ldots providing relevant terrain-interaction modeling context for exoskeleton terrain adaptation.''\newline
\emph{Categories:} direct evidence supports a claim in the review; contextual papers ``are used only for qualified background, comparison, limitations, or gap framing.''}
&
\revised{}{\textbf{(b)}~System's interpretation}\\
\midrule
\revised{}{\texttt{interaction-events.jsonl}, lines 232--236; chat turn~12: the participant accepted the synthesis plan (line 232), let the \textit{Agent} organize the review (233), viewed the proposed four-section structure (234--235), and chose \emph{Confirm and generate} from the conversational interface (236).\newline
\texttt{semantic-readback.json}: observations derived from lines 234 and 236.}
&
\revised{}{
\textit{Agent}\emph{'s interpretation after the user's confirmation:}\newline
\textbf{Inferred} (LO-0035-I): ``Proposed section 2, `Modeling Foot-Terrain Interaction', organizes P004.''\newline
\textbf{Explicit} (LO-0039-E): ``The reader chose `Confirm and generate' for the proposed structure.'' Scope: ``Confirms the organization as a whole, not each claim.''}
&
\revised{}{\textbf{(c)}~User's confirmation}\\
\midrule
\revised{}{\texttt{interaction-events.jsonl}, line 237: the review was generated; P004 is cited in Section~2 of the output file.\newline
\texttt{semantic-readback.json}: observation derived from line 237.\newline
\texttt{interaction-events.jsonl}, line 239; chat turn~14: the participant asked where the P004 highlight was used.}
&
\revised{}{
\textit{Agent}\emph{'s interpretation:}\newline
\textbf{Descriptive} (LO-0040-D): ``The generated section `Modeling Foot-Terrain Interaction' cites P004 p. 2 for evaluation across foot shape and gait speed.''\newline
\emph{Generated text:} ``experimental evaluation across variations in foot shape and gait speed [@P004, p. 2]''\newline
\textit{Agent}\emph{'s answer (turn~14):} ``The following comparison with earlier terrain-interaction frameworks is the agent's framing; the highlighted sentence does not state it.''}
&
\revised{}{\textbf{(d)}~Subsequent reuse}\\
\bottomrule
\end{tabularx}}
\par\vspace{3pt}
{\footnotesize\raggedright\revisedbyyifang{}{\texttt{LO-0040-D} identifies a Literature Synthesis observation; the suffix denotes its type: D (descriptive), what happened; E (explicit), what the participant explicitly stated or chose; and I (inferred), how the system interpreted the activity.
\texttt{interaction-events.jsonl} records each Zotero and command-line event, one event per line;
\texttt{semantic-readback.json} records each observation and the corresponding event line numbers.}\par}
\end{table*}

% ---------------------------------------------------------------------------
\begin{table*}[tp]
\caption{\revised{AC.1}{Network Analysis episode: an initial misinterpretation, its detection and repair, and reuse of the corrected edit.}}
\label{tab:ac1-network}
{\renewcommand{\arraystretch}{1.35}%
\begin{tabularx}{\linewidth}{
    >{\hsize=0.8\hsize\raggedright\arraybackslash\small\leavevmode}X
    >{\hsize=1.2\hsize\raggedright\arraybackslash\small\leavevmode}X
    >{\raggedright\arraybackslash\small\leavevmode}p{0.12\linewidth}
}
% \begin{tabularx}{\linewidth}{>{\raggedright\arraybackslash\small\leavevmode}X >{\raggedright\arraybackslash\small\leavevmode}X >{\raggedright\arraybackslash\small\leavevmode}p{0.15\linewidth}}
\toprule
\multicolumn{3}{l}{\small\revised{}{\textbf{Participant:} [P12]\quad\textbf{Session:} \texttt{gephi-20260906-121647-8ffe81e6}\quad\textbf{Task:} explore and visualize the University~A network}}\\
\midrule
\revised{}{\textbf{Raw log} (file, lines: what happened)} & \revised{}{\textbf{Highlights}} & \revised{}{\textbf{Step}}\\
\midrule
\revised{}{\texttt{raw-events.jsonl}, lines 1--6; chat turn~1: the participant opened the University~A network in Gephi (4,397 nodes, 23,883 edges).\newline
\texttt{raw-events.jsonl}, lines 12--22; chat turn~3: ForceAtlas~2 ran for 20 iterations and updated every node's position.}
&
\revised{}{\textit{Agent}\emph{'s interpretation:}} \newline
\revised{}{\textbf{Descriptive} (GO-0003-D): ``ForceAtlas 2 ran for 20 iterations and moved 4397 of 4397 nodes.''}
&
\revised{}{\textbf{(a)}~Application activity (by the user)}\\
\midrule
\revised{}{Chat turn~4: the participant asked the \textit{Agent} to color the nodes.\newline
\texttt{raw-events.jsonl}, lines 26--27: the \textit{Agent} read the Gephi state and replied with instructions; its response was recorded as \emph{guidance}, with no command sent to Gephi.\newline
\texttt{semantic-readback.json}: observations derived from lines 26 and 27.}
&
\revised{}{\emph{Participant's input in the conversational interface:} ``coloring the node based on their semantic\_group''. \textit{Agent}'s interpretation: \newline
\textbf{Explicit} (GO-0004-E): ``The user asked to color nodes by semantic\_group.''\newline
\textbf{Inferred} (GO-0005-I): ``Interpreted the request as asking how to color nodes by semantic\_group; returned instructions and made no edit.''\newline

\textit{Agent}\emph{'s reply in the conversational interface:}
``To color nodes by their \texttt{semantic\_group} attribute in Gephi, follow these steps: [steps 1--5 omitted] 6. Click Apply --- the canvas will update immediately.''\newline
% \emph{Agent's reply in the conversational interface} ended with: ``6. Click Apply.''\newline
\textbf{Authors' note:} This is a misinterpretation. The \textit{Agent} identified the right attribute but explained how to apply the coloring instead of applying it directly.}
% \textbf{Misinterpretation:} the attribute was right, but the agent treated the participant, not itself, as the one to apply it.}
&
\revised{}{\textbf{(b)}~System's interpretation (error)}\\
\midrule
\revised{}{\texttt{raw-events.jsonl}, lines 28--30: the participant zoomed and panned; no coloring command was sent, and the nodes kept a single color (line 29).\newline
Chat turn~5: the participant repeated the request.\newline
\texttt{raw-events.jsonl}, line 31: a snapshot of the graph was saved before the edit.\newline
\texttt{semantic-readback.json}: observations derived from lines 29, 31, and 32; GO-0005-I was marked \emph{superseded} by GO-0008-I.}
&
\revised{}{\textit{Agent}\emph{'s interpretation:}} \newline
\revised{}{\textbf{Descriptive} (GO-0006-D): ``Node appearance stayed unchanged after the instructions (1 color).''\newline
\emph{The participant restated the request in the conversational interface:} ``color the nodes based on the semantic\_group''\newline
\textbf{Explicit} (GO-0007-E): ``The user repeated the request with the same attribute.'' \newline
\textbf{Inferred} (GO-0008-I): ``Interpreted the repeated request as asking the agent to apply the coloring.''\newline
The error was \textbf{detected} because the graph did not change and \textbf{repaired} when the participant repeated the request. The correction changed who was expected to act, not which attribute was to be used.}
&
\revised{}{\textbf{(c)}~User's correction}\\
\midrule
\revised{}{\texttt{raw-events.jsonl}, lines 32--34: the \textit{Agent} sent the coloring command (\texttt{apply\_colors}, partition by \texttt{semantic\_group}); Gephi recolored 4,397 nodes with 12 colors, and a snapshot was saved after the edit.\newline
\texttt{raw-events.jsonl}, line 39; chat turns~6--7: the participant asked which group was largest and then asked about a node they had clicked.}
&
\revised{}{\textit{Agent}\emph{'s interpretation:}\newline}
\revised{}{\textbf{Descriptive} (GO-0009-D): ``Node colors changed from 1 to 12 distinct colors; all 4397 nodes match the semantic\_group mapping.''\newline
\textit{Agent}\emph{'s answer (turn~6):} ``Based on the verified coloring \ldots{} Social Sciences is the largest group (612 nodes).''\newline
\textit{Agent}\emph{'s answer (turn~7):} the clicked node is ``in the Physical Sciences group, shown in \#E15759 under the current semantic\_group coloring.''}
&
\revised{}{\textbf{(d)}~Subsequent reuse}\\
\bottomrule
\end{tabularx}}
\par\vspace{3pt}
{\footnotesize\raggedright\revisedbyyifang{}{\texttt{GO-0009-D} identifies a Network Analysis observation; the suffix denotes its type: D (descriptive), what happened; E (explicit), what the participant explicitly stated or chose; and I (inferred), how the system interpreted the activity.
\texttt{raw-events.jsonl} records each Gephi and command event, one event per line;
\texttt{semantic-readback.json} records each observation and the corresponding event line numbers.}\par}
\end{table*}

\end{document}